%% file: main.tex
\documentclass[acmtog]{acmart}
\usepackage{booktabs}
\usepackage{array}
\newcolumntype{L}[1]{>{\raggedright\arraybackslash}p{#1}}
\usepackage{graphicx}
\usepackage{xcolor}
\usepackage{tikz}
\usetikzlibrary{arrows.meta,positioning,fit,calc}
\usepackage{amsmath}

\IfFileExists{gen/final.tex}{\input{gen/final}}{}            
\IfFileExists{gen/teaser_caption.tex}{\input{gen/teaser_caption}}{\newcommand{\TeaserCaptionNew}{}}   

\newcommand{\eps}{\varepsilon}
\newcommand{\E}{\mathbb{E}}

\acmJournal{TOG}
\acmVolume{46}\acmNumber{4}\acmArticle{0}\acmYear{2027}\acmMonth{7}
\setcopyright{none}

\begin{document}

\title{ReCache-GPIS: Realization Caching for Fast GPU Path Tracing of Stochastic Geometry}

\author{Jose Aguerre}
\affiliation{%
  \institution{Universidad de la República}
  \city{Montevideo}
  \country{Uruguay}}
\email{jpaguerre@fing.edu.uy}

\begin{abstract}
Gaussian process implicit surfaces (GPIS) describe solids, rough surfaces and granular media with one random implicit function; their appearance is the average image over all realizations of that function. Existing renderers sample the function along every ray, conditioned on what the path has seen, and run on the CPU at minutes to hours per image. We observe that a single realization can be shared by all paths of a sample: every pixel stays an unbiased estimate of the ensemble average under the Global memory model, and the realization is paid once per sample instead of once per ray step. ReCache makes the shared realization cheap to trace. The static mean is stored once; only the noise is evaluated per sample, on adaptive tiles whose resolution follows the local length scale, restricted to the band where a surface can occur. Interval bounds of the cached realization give exact empty-space skipping, and a Lipschitz-guided root finder recovers the surface. On the tested scenes, our GPU renderer reaches \AbsWin{} lower error than validated GPU ports of the state of the art after two minutes of rendering, and its error keeps decreasing where the approximations of other methods plateau.
\end{abstract}

\ccsdesc[500]{Computing methodologies~Ray tracing}
\keywords{Gaussian process implicit surfaces, stochastic geometry, GPU path tracing, sparse convolution noise}

\begin{teaserfigure}
  \centering
  \IfFileExists{gen/teaser.tex}{\input{gen/teaser}}{}
  \caption{\TeaserCaptionNew}
  \label{fig:teaser}
\end{teaserfigure}

\maketitle
\typeout{COLW=\the\columnwidth}

\section{Introduction}

Gaussian process implicit surfaces (GPIS) model geometry as a random field $f=\mu+\eps$ whose zero level set is a random surface \cite{Williams2006,Sellan2022}. Each realization of the field is one deterministic surface, and the rendered image is the \emph{ensemble average} over realizations (Figure~\ref{fig:realiz}). This average unifies microfacet surfaces, participating media and macroscopic shape uncertainty in one model \cite{Seyb2024}: a single field can be a crisp solid in one place and a cloud of grains in another (Figure~\ref{fig:teaser}).

\begin{figure}[!htbp]
\centering
\IfFileExists{gen/fig_realiz.tex}{\input{gen/fig_realiz}}{}
\caption{\RealizCaption}
\label{fig:realiz}
\end{figure}

This generality is expensive. Every published GPIS renderer is a CPU path tracer that samples the random function \emph{along each ray}: a path draws values of $f$ step by step, conditioned on the values it has already seen, or evaluates a noise function at every marching step \cite{Seyb2024,Xu2025,Chen2026,Zhou2026}. The cost per ray is a long sequence of dependent samples, and the memory of past samples must be truncated for the cost to stay bounded, which changes the rendered ensemble. Realization-free approximations avoid sampling by turning the GPIS into an exponential medium \cite{Huang2026,Cui2026}, at the price of a bias that does not vanish with more samples.

We take the opposite direction and make realizations cheap. Under the Global memory model, the one in which every ray of a path sees one consistent surface, a path needs \emph{some} realization, and nothing requires different paths to use different ones. With a seeded sparse-convolution noise \cite{Xu2025} a realization is a function that can be evaluated anywhere, so one realization per sample can be traced by the paths of all pixels and cached in a structure built for ray queries. Our contributions are:
\begin{itemize}
\item \emph{Realization sharing}: one realization per sample for all paths, which renders the Global model without bias and amortizes the realization over the image (\S\ref{sec:sharing}).
\item \emph{A realization cache}: the mean is stored once, and only the noise is evaluated per sample, on adaptive tiles that follow its length scale within the band where a surface can occur (\S\ref{sec:cache}).
\item \emph{Exact per-realization tracing}: interval bounds of the cached realization skip empty space without missing crossings, and a Lipschitz-guided root finder locates the surface (\S\ref{sec:trace}).
\item Open-source GPU ports of four recent renderers \cite{ReCacheCode}, validated against the authors' code, and an equal-time study on nine scenes in which ReCache has the lowest error on every scene after two minutes (\S\ref{sec:results}).
\end{itemize}

\section{Background and related work}
\label{sec:related}

A GPIS is a Gaussian process $f\sim\mathcal{GP}(\mu,k)$, here with the non-stationary squared-exponential covariance \cite{Paciorek2003}
\begin{equation}
k(\mathbf{a},\mathbf{b}) = \sigma_a\sigma_b \sqrt{\tfrac{2\ell_a\ell_b}{\ell_a^2+\ell_b^2}}\exp\!\Big(-\tfrac{\|\mathbf{a}-\mathbf{b}\|^2}{\ell_a^2+\ell_b^2}\Big),
\label{eq:cov}
\end{equation}
with spatially varying standard deviation $\sigma(\mathbf{x})$ and length scale $\ell(\mathbf{x})$. The rendered image is the ensemble average $\E_f[I(f)]$ of the images of the surfaces $\{f=0\}$ (Figure~\ref{fig:realiz}). Seyb et al.~\shortcite{Seyb2024} estimate it by sampling a realization jointly with each path: function values are drawn in batches along each ray, conditioned on the values observed so far. Their \emph{memory models} define what a path remembers: \emph{Global} keeps every observed value, so a path sees one surface; \emph{Renewal} forgets at each scattering event and \emph{Renewal+} keeps the value and derivative at the last event. Conditioning makes the cost grow with the memory, so practical renderers use Renewal+. Zhou et al.~\shortcite{Zhou2026} replace the batches by adaptive steps with probabilistic bounds and an online Gaussian sampler.

A different line of work makes the realization a function rather than a process. Xu et al.~\shortcite{Xu2025} represent the noise as a sparse convolution \cite{Lagae2009}: impulses seeded by their grid cell, convolved with a Gaussian kernel, approximate Eq.~\eqref{eq:cov}, and two dyadic levels are blended for spatially varying $\ell$. A 3D realization is then defined by a seed and renders the Global model, but every marching step of every ray evaluates the noise. Chen et al.~\shortcite{Chen2026} use one-dimensional impulses along each ray, derive conservative bounds on them for large steps, and skip regions where $|\mu|>3\sigma$ with a sparse voxel octree; the 1D realizations of different rays are not one surface.

The statistics of the zero set follow from the field. A point is inside the solid with probability $\Phi(-\mu/\sigma)$, and Rice's formula \cite{Rice1944,Adler2007} gives the expected number of zero crossings per unit length of a ray; for the covariance of Eq.~\eqref{eq:cov}, with $\mu$, $\sigma$ and $\ell$ locally constant,
\begin{equation}
\rho(\mathbf{x}) = \frac{1}{\pi\,\ell(\mathbf{x})}\exp\!\Big(-\frac{\mu(\mathbf{x})^2}{2\sigma(\mathbf{x})^2}\Big).
\label{eq:rice}
\end{equation}
Crossings are thus confined to a band around the mean surface, whose density at $|\mu|=3\sigma$ has dropped to 1\% of its peak, and their density grows as the length scale shrinks. The same field is a rough surface where the band is thin and the slope deviation $\sigma/\ell$ of the noise is moderate, and a dense granular medium where the band is thick and $\ell$ small. A renderer with explicit realizations must resolve the field at the scale $\ell$.

Realization-free methods drop explicit realizations. Huang et al.~\shortcite{Huang2026} and Cui et al.~\shortcite{Cui2026} turn the GPIS into a participating medium whose extinction follows from the crossing density of Eq.~\eqref{eq:rice}. They are fast and free of geometric noise but assume independent scattering events, which misses correlated effects such as self-shadowing in concavities.

Microfacet models describe surface roughness below the pixel scale through a slope distribution and a masking function \cite{Walter2007,Heitz2014}, and volumetric path tracing describes media through free-flight sampling with exponential transmittance \cite{Novak2018}. Media whose scatterers are spatially correlated have non-exponential transmittance \cite{Jarabo2018,Bitterli2018}. The GPIS ensemble contains all of these regimes in one model \cite{Seyb2024}, and explicit realizations reproduce its correlation by construction. Sparse convolution belongs to the family of procedural noise functions \cite{Lagae2010} that can be evaluated anywhere from a seed, and restricting work to a band around an implicit interface is the idea of narrow-band level-set methods \cite{Adalsteinsson1995}.

Beyond these renderers, Shi et al.~\shortcite{Shi2026} importance-sample emitters conditioned on the state of a realization at a hit point. Outside rendering, stochastic geometry is used for reconstruction \cite{Miller2024,Zhang2024ManyWorlds}, and Holalkere et al.~\shortcite{Holalkere2025} draw whole posterior surfaces that are queried along rays, close in spirit to our sharing. On the GPU, deterministic implicit surfaces are traced with sphere tracing \cite{Hart1996} and voxel traversal \cite{Amanatides1987} over sparse grids \cite{Museth2013}; to our knowledge, no prior work renders the GPIS ensemble on the GPU. Table~\ref{tab:methods} places ReCache in this design space.

\begin{table}[!htbp]
\caption{How GPIS renderers obtain the random surface and what a ray pays for it, which memory model they render, and how they skip empty space.}
\label{tab:methods}
\centering\footnotesize\setlength{\tabcolsep}{3pt}
\begin{tabular}{@{}L{1.3cm}L{2.85cm}L{1.3cm}L{1.75cm}@{}}
\toprule
Method & Realization; cost per ray & Memory & Skipping \\
\midrule
Seyb 2024 & sampled point-wise in batches; a conditional solve per batch & Renewal, Renewal+ & none \\
Zhou 2026 & sampled point-wise online; a conditional sample per step & Renewal+ & probabilistic step bounds \\
Xu 2025 & 3D sparse convolution; noise evaluation per step & Global & none (fixed steps) \\
Chen 2026 & 1D sparse convolution per ray; noise evaluation per step & per-ray 1D & band octree, impulse bounds \\
Huang, Cui 2026 & none (exponential medium); medium lookups & independent events & majorants \\
\textbf{ReCache} & 3D sparse convolution, \emph{one per sample, shared}; cache lookups & Global & exact bounds of the realization \\
\bottomrule
\end{tabular}
\end{table}

\section{Method}
\label{sec:method}

\subsection{Sharing one realization per sample}
\label{sec:sharing}

Let $f_1,\dots,f_S$ be independent realizations, one per sample index $s$. Our estimator of pixel $p$ is
\begin{equation}
\hat I_p = \frac1S\sum_{s=1}^S L_p(\omega_{p,s}; f_s),
\label{eq:est}
\end{equation}
where $L_p(\cdot; f)$ is a path-traced estimate of pixel $p$ in the deterministic scene with surface $\{f=0\}$, and the path randomness $\omega_{p,s}$ is independent of $f_s$. Every ray of the path (camera ray, bounces, shadow rays) intersects the same $f_s$, so each path follows the Global model exactly and $\E[\hat I_p]=\E_f[I_p(f)]$. The variance of a pixel, $\frac1S(\mathrm{Var}_f[I_p(f)]+\E_f\mathrm{Var}_\omega[L_p])$, equals that of drawing a realization per pixel; only the covariance between pixels changes. The error therefore looks like a sequence of plausible surfaces instead of independent per-pixel noise (Figure~\ref{fig:share}).

Sharing changes the cost: the realization is evaluated once per sample for all $W\times H$ paths instead of at every step of every ray. It requires an unconditioned realization such as sparse convolution; for function-space samplers, conditioning one value on the values of all paths would be prohibitive.

\begin{figure}[!htbp]
\centering
\IfFileExists{gen/fig_share.tex}{\input{gen/fig_share}}{}
\caption{\ShareCaption}
\label{fig:share}
\end{figure}

\subsection{The realization cache}
\label{sec:cache}

\begin{figure}[!htbp]
\centering
\includegraphics[width=\columnwidth]{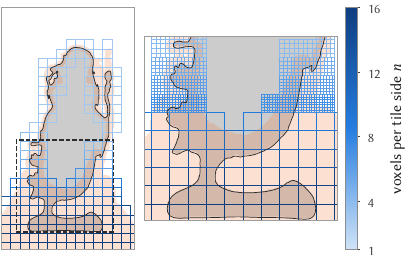}
\caption{The cache on a real field: a vertical slice through the Buddha's bronze medium (Figure~\ref{fig:teaser}). Gray: the solid region of the mean; orange: the active band; squares: cache tiles, coloured by their resolution. The band widens and the length scale shrinks from the crisp upper body to the granular feet, so the tiles refine from $n=\CacheNmin$ to $n=16$ voxels per side (right: zoom on the dashed box, with the voxels of the coarser tiles).}
\label{fig:cache}
\end{figure}

A realization is $f_s=\mu+\eps_s$. The mean is static: we store it once as a hardware-filtered 3D texture at its native resolution. Only the noise changes per sample, and it is band-limited at the local length scale, independently of how much detail the mean has. We therefore cache $\eps_s$ and its gradient on a grid tied to $\ell$ rather than to the resolution of $\mu$ (Figure~\ref{fig:cache}).

By Eq.~\eqref{eq:rice}, crossings are negligible where $|\mu|>3\sigma$. As in Chen et al.'s octree, we therefore restrict the cache to the band $|\mu(\mathbf{x})|<3\sigma(\mathbf{x})+m$, where the margin $m$ is two mean-grid cells times the largest $|\nabla\mu|$ in the band, so that interpolation near the band boundary stays conservative.

The band is covered by adaptive cubic tiles of side $T$. A tile stores $(n+1)^3$ noise corners with $n=\lceil T\kappa/\ell_{\min}\rceil$ voxels per side, clamped to $[1,16]$, where $\ell_{\min}$ is the smallest length scale in the tile; $T$ is chosen such that the finest tiles have $n=16$. The parameter $\kappa$ sets the number of voxels per length scale; trilinear interpolation of a field with correlation length $\ell$ has relative error $O(\kappa^{-2})$, and we use $\kappa=2$ (\S\ref{sec:ablation}). Where $\ell$ is large, a tile costs as few as eight corners.

At every corner we evaluate the 3D sparse-convolution noise of Xu et al., with the two-level blend and the cell seeding of Chen et al.'s implementation, and two corrections: the kernel is truncated at its support radius $3\ell/\sqrt2$ instead of the cell size of its level, which otherwise removes up to 30\% of the variance on the finer level, and the gradient uses the blend weights of the value. Corners are processed in blocks of 256; each block first generates the impulses of all cells that can reach it in shared memory and then accumulates them. Seeds and the order of random numbers are unchanged, so the result equals direct evaluation up to floating-point summation order.

After evaluation, each voxel computes the interval $[\min_c\eps_c+\mu_{lo},\ \max_c\eps_c+\mu_{hi}]$, where $c$ runs over its eight corners (exact for the trilinear interpolant) and $[\mu_{lo},\mu_{hi}]$ is a static bound of the mean in the voxel, precomputed from the mean texture. A voxel is flagged if the interval contains zero, and a tile if any of its voxels is.

\subsection{Tracing the cached realization}
\label{sec:trace}

\begin{figure}[!htbp]
\centering
\includegraphics[width=\columnwidth]{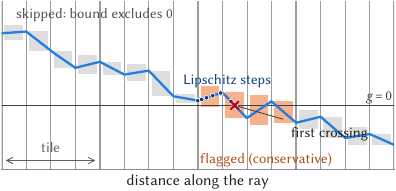}
\caption{Tracing a ray through the cache. Gray bars: interval bounds of the voxels, which exclude zero and are skipped; orange: flagged voxels, searched with Lipschitz-guided steps (dots) until the first crossing of $g=\mu+\tilde\eps$. The first flagged voxel contains no crossing: the bound is conservative. Thick lines: tile boundaries of the two-level DDA.}
\label{fig:trace}
\end{figure}

Every ray of the sample traverses the tile grid with a 3D Digital Differential Analyzer (DDA, \cite{Amanatides1987}), skips inactive and unflagged tiles, and traverses the voxels of flagged tiles with a second DDA at the tile's resolution (Figure~\ref{fig:trace}). The flags bound \emph{this} realization, so skipping is exact: no region that can contain the cached surface is skipped. This differs from bounds that must hold for every realization \cite{Chen2026} or hold with high probability \cite{Zhou2026}.

Inside a flagged voxel we search for the first sign change from positive to negative of $g(t)=\mu(\mathbf{o}+t\mathbf{d})+\tilde\eps(\mathbf{o}+t\mathbf{d})$, with $\tilde\eps$ the trilinear interpolant of the corners, using Lipschitz-guided steps $\Delta t=\max(|g(t)|/L,\,h_\mu)$ \cite{Hart1996}. The bound $L$ adds a per-tile bound of $|\nabla\mu|$ and a per-voxel bound of $|\nabla\tilde\eps|$ from the corner differences; $h_\mu$ is the mean-grid spacing, below which the mean is trilinear. A sign change is refined by eight bisection steps, and the normal is $\nabla\mu+\nabla\tilde\eps$ with the gradient interpolated from the cache. No noise is evaluated during traversal, and shadow rays and bounces intersect the same surface as the camera ray.

\subsection{A uniform variant}
\label{sec:uniform}

\emph{ReCacheU} caches the full field $f_s$ on one uniform grid over the band, with a cell size of $\min(\ell_{\min}/2.5,\,2h_\mu)$ that is coarsened to fit a budget of $5\cdot10^7$ cells, and traces it with the same flags and root finder. It needs no tiles and no mean texture, and its cache is cheaper per sample when a large band has a fine length scale, which makes it attractive for previews. When the budget coarsens the grid, the interpolated noise misses small-scale crossings and the image is biased by up to \UniBias{} (\S\ref{sec:perf}).

\subsection{Implementation}
\label{sec:impl}

The noise cache is sparse: it stores only the tiles of the band, each at its own resolution, whereas the mean is dense (below). The cache lives in flat GPU arrays that are allocated once when the scene is loaded. A dense grid of 32-bit tile indices, $-1$ outside the band, maps a position to a tile record that holds $n$, the offsets of the tile's corners and voxels in two pools, and the tile's bound of $|\nabla\mu|$; $T$ is enlarged by factors of $1.26$ until this grid has at most $4\cdot10^6$ entries. The corner pool stores $(\eps,\nabla\eps)$ as one \texttt{float4}, so the eight corners read by a voxel also carry the gradient for the normal, and the voxel pool stores the static mean interval and a one-byte flag. With the index of its tile, a corner costs 20 bytes, and the noise cache takes 2\,MB on the knob (0.1\,M corners), 0.9\,GB on Surf (45\,M) and 4.6\,GB on the storm dune (229\,M, 207\,M of them in the saltation layer). Only the band is stored, so this memory does not grow with the bounding box of a medium.

The dense mean texture takes 9--871\,MB per medium, and its gradient is the central difference of the texture at the mean-grid spacing. We also implemented a sparse mean that keeps $8^3$-cell bricks only where $|\mu|<4\sigma_{\max}$, found through a brick map, with a coarse texture of every eighth node elsewhere. On knob, dragon, cloud and statue it needs 3.0--13.9$\times$ less memory, but every lookup becomes a brick-map read, eight loads and a software interpolation instead of one hardware-filtered fetch: a sample costs 12--24\% more and the equal-time error rises by the same factor, while the images agree within 0.04\%. We therefore use the dense mean throughout. The sparse mean pays off when the dense one does not fit: the dragon mean at $2001\times1001\times1001$ nodes takes 8.0\,GB dense and 0.44\,GB sparse, and the two statue media at the full resolution of Xu et al. take 7.4\,GB and 1.7\,GB.

Each sample runs three steps per medium on one CUDA stream: the corner kernel, with one block of 256 threads per 256-corner chunk of a tile; a reset of the tile flags; and the flag kernel, with one thread per voxel. A single path-tracing kernel with one thread per pixel then traces all paths of the sample against the read-only cache. Kernel boundaries are the only synchronization: the cache needs no atomics, and each thread accumulates into its own pixel. The seed of the realization is a hash of the sample index, offset per medium, and the generator of each thread is seeded by a hash of the pixel and the sample index. The path randomness is thus independent of the realization, as Eq.~\eqref{eq:est} requires, and a rendering can be split by sample index over several GPUs and merged. The static part of the cache (band, tiles, gradient bounds with a safety factor of 1.25, and the mean interval of each voxel, sampled at the mean-grid spacing and widened by half the gradient bound times that spacing) is built once in 0.5--3.5\,s. Building the cache takes 5\% of the time per sample on the knob, 10--22\% on dragon, statue and cloud, 76\% on Buddha and 83--91\% on Surf and the dunes; the rest is path tracing.

\section{Results}
\label{sec:results}

All methods run in one CUDA path tracer on an NVIDIA RTX~4080 SUPER, with next-event estimation and multiple importance sampling \cite{Veach1995} at diffuse and rough-conductor vertices, and differ only in the GPIS intersection, normal and medium model. We ported Chen et al.'s octree-accelerated 1D sparse convolution marcher (\emph{Chen}), Seyb et al.'s function-space sampler with Renewal+ memory (\emph{Seyb}), Zhou et al.'s adaptive online sampler (\emph{Zhou}), and Huang et al.'s macrofacet medium (\emph{Macro}). Each port was validated against the authors' CPU code (Appendix~\ref{sec:validation}). We release ReCache, the four ports and the scenes as open source \cite{ReCacheCode}. \emph{March3D}, an uncached marcher of the same 3D realization, serves as the exact reference for the cache. As expected, our renderer is several orders of magnitude faster than the reference CPU renderers used in previous works.

We use nine scenes. \emph{Dragon} and \emph{cloud} come from Chen et al., \emph{knob} from Seyb et al. and \emph{statue} from Xu et al.; their fields are exported by Tungsten \cite{Tungsten}, and images use two scattering events as in those papers. Five scenes stress a field that changes regime and use four scattering events: in \emph{Buddha}, a scanned statue in two media (rough bronze and veined stone) turns from a crisp solid at the head into a cloud of grains at the feet; \emph{Surf} combines a sea surface whose roughness grows across the image, spray and mist; and three \emph{dunes} (\emph{storm}, \emph{dusk}, \emph{windward}) have a near-deterministic dune surface from which a granular plume rises, with a fine saltation layer inside the sand. References for the tables and image comparisons are converged renderings of our method with \RefSpp{} samples per pixel on a GPU cluster; their mean agrees with March3D within \MarchAgree{}. So that no method is scored against its own output, the error curves use independent references rendered with March3D on the same cluster (\MThreeSpp{} samples per pixel); the noise of each reference, measured from the spread of its independent chunks, is subtracted from every error.

\subsection{Ablation}
\label{sec:ablation}

Table~\ref{tab:ablate} removes one component of ReCache at a time and keeps the others. Without sharing, every path needs its own realization and no cache can be built; the uncached March3D is \MarchSlow{} slower per sample. Caching the full field instead of the noise (ReCacheU) ties the grid to the mean's resolution and to a memory budget. Uniform tiles at the finest scale multiply the corners by up to \UniCorners{} and exceed the GPU memory on the granular scenes; interval skipping saves \SkipGain{} of the tracing time; and the shared-memory noise evaluation reduces the cache time by \ShmGain{} on the scenes with large caches.

The components fall into two groups. Adaptive tiles, interval skipping and the shared-memory evaluation do not change the estimator. Skipping is exact, the shared-memory kernel computes the same realization, and the finest tile resolution adds no accuracy once $\kappa$ has converged. For these rows the error ratio follows the cost ratio, so the advantage of each component rests on the time it saves. The shared-memory evaluation matters only where the cache is a large part of the sample. Sharing and the split instead change the error beyond what their cost explains. March3D completes only a few samples in the same time, so its error is far higher. Without the split, the cost per sample changes little, or even drops on the granular scenes. Wherever the budget coarsens the grid below the length scale, as on cloud and statue, the error rises far beyond the cost: this is bias, which more samples do not remove. On Surf and the dusk dune, where the cache dominates the sample and ReCacheU is cheaper, ReCacheU is on par with ReCache at 30\,s. Its bias leaves it behind after two minutes (Table~\ref{tab:perf}).

\input{gen/tab_ablate}

The cache resolution is the only approximation the cache adds to the 3D realization. \KappaText{}

\subsection{Microsurface materials}
\label{sec:materials}

GPIS render each realization with a microsurface BSDF, and the choice of BSDF changes which part of the ensemble matters. Figure~\ref{fig:mat} renders the dragon with four microsurfaces, from diffuse to a smooth conductor. \MatText{}

The ranking of the other methods changes with the BSDF. On the diffuse dragon the realization-free medium of Huang et al. is the strongest competitor and matches the mean of the reference. On the conductors the reflected direction follows the normal of each realization, the mean of Macro drifts from the reference, most on the matte gold, and Chen's per-ray model takes over. All methods have a higher error on the conductors than on the diffuse dragon. ReCache keeps its advantage on every material because the camera ray, the bounces and the shadow rays of a path intersect the same surface, so the correlation between successive events is reproduced exactly, whatever the BSDF.

\begin{figure}[!htbp]
\centering
\IfFileExists{gen/fig_mat.tex}{\input{gen/fig_mat}}{}
\caption{\MatCaption}
\label{fig:mat}
\end{figure}

\subsection{Performance}
\label{sec:perf}

\begin{figure}[!htbp]
\centering
\includegraphics[width=\columnwidth]{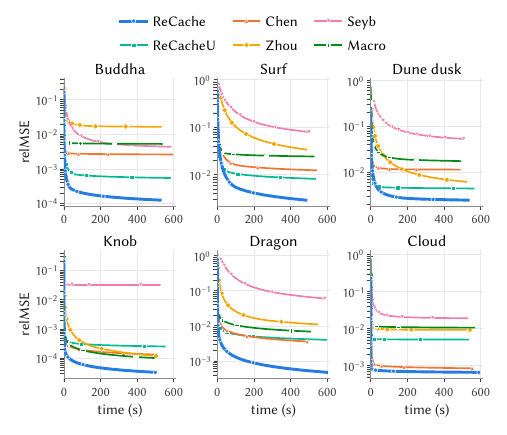}
\caption{\ConvCaption}
\label{fig:conv}
\end{figure}

\begin{figure}[!htbp]
\centering
\includegraphics[width=\columnwidth]{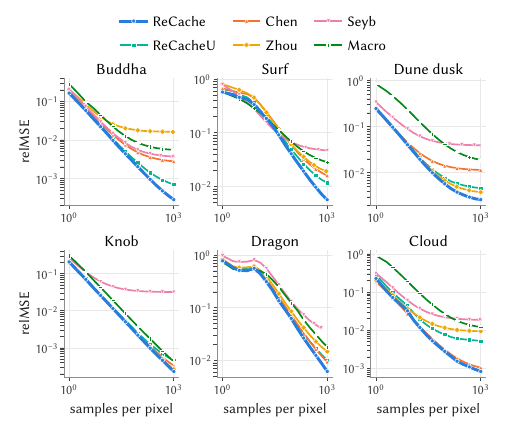}
\caption{\ConvSppCaption}
\label{fig:convspp}
\end{figure}

Tables~\ref{tab:cost} and~\ref{tab:perf} list the cost per sample and the error after \ConvSeconds\,s for all scenes, and Figures~\ref{fig:conv} and~\ref{fig:convspp} show the error over time and over samples on six of them against the March3D references. \PerfText{} Against March3D, the strongest published method has \MThreeWinA{} the error of ReCache after 120\,s and \MThreeWinB{} after ten minutes. Figures~\ref{fig:eq0} and~\ref{fig:eq1} compare all scenes at equal time.

The cost per sample explains part of this ranking. On the four scenes of the GPIS papers the band is thin and the cache takes less than a quarter of a sample (\S\ref{sec:impl}), so ReCache is 3--9$\times$ cheaper per sample than Chen, which evaluates the noise at every marching step. On the dunes the cache covers the whole band of fine sand, also where no ray arrives, and Chen is cheaper per sample; Macro, which builds no realization, is cheaper on Surf and the dunes. On these scenes ReCache leads because the error of the others is dominated by bias rather than by noise: Chen and Macro render Surf about 5\% brighter than the reference.

The curves of Figure~\ref{fig:conv} separate the two sources of error. The error of Zhou keeps falling on most scenes, and after ten minutes it overtakes Chen on the dusk dune and the knob, but its cost per sample keeps it far behind ReCache. Seyb is flat on the knob from the start, as its error there is the difference between Renewal+ and Global memory. On the knob, a thin rough surface that the macrofacet model describes well, Macro converges at the rate of ReCache with about three times its error. ReCacheU leads during the first seconds on Surf and the dusk dune, where its full-field grid is cheaper than the noise tiles, but falls behind within half a minute and approaches the bias of its coarsened grid. On the cloud, ReCache and Chen both flatten early: Chen at the bias of its 1D model, ReCache at the residual difference between its cache and the exact realization of March3D, the lowest error of any method on that scene.

\input{gen/tab_perf}

Figure~\ref{fig:conv} runs every method for ten minutes, and the ranking does not change. The ratios are smaller than against the converged ReCache references because March3D renders the truncated kernels of sparse convolution exactly, including the small discontinuities they leave in each realization, which the cache smooths (Section~\ref{sec:discussion}). This difference and the cache resolution are the level at which the error of ReCache eventually flattens, as on Cloud; on \MThreeUnres{} its error after ten minutes is still below the noise of the reference. Chen, Macro and ReCacheU flatten at the bias of their models within the first minute, and Zhou and Seyb end at errors that ReCache reaches within seconds.

\section{Discussion and limitations}
\label{sec:discussion}

\ShortText{}

\begin{figure}[!htbp]
\centering
\IfFileExists{gen/fig_short.tex}{\input{gen/fig_short}}{}
\caption{\ShortCaption}
\label{fig:short}
\end{figure}

The cache cost scales with the volume of the active band divided by $(\ell/\kappa)^3$. A fine length scale over a large band, such as the saltation layer of the storm dune, makes the cache \StormCacheShare{} of the time per sample. Building only the tiles that rays reach in the current sample would remove this cost where most of the band is occluded, and is the most direct extension of the method.

ReCache renders the Global model. On the scenes of the GPIS papers, the Global, Renewal+ and per-ray 1D models give means within a few percent of each other (Appendix~\ref{sec:validation}). They separate on fields that are steep relative to their length scale: on the rough side of Surf ($\sigma/\ell\approx0.6$), Seyb renders the water 10--15\% darker than March3D and ReCache, because a reflected ray that forgets the surface re-intersects a freshly sampled surface next to its origin. There, the Global model is the physically consistent one.

Sharing does not change the variance of a pixel, but its error is correlated across the image, which denoisers trained on independent noise do not expect. Conversely, a realization can be kept fixed across samples to render one instance of the uncertain geometry instead of the average: the cache is then built once and a sample costs only the traversal (\FrozenMs{} on the new scenes), within reach of interactive rates.

\section{Conclusion}

Sharing one sparse-convolution realization among all paths of a sample turns GPIS rendering from a per-ray stochastic process into ray tracing of an explicit, cached surface, without changing the ensemble average under the Global model. The cost of a realization is paid once per sample instead of once per ray step: a sample is \MarchSlow{} cheaper than with an uncached realization per path, and several orders of magnitude cheaper than in the CPU renderers. The cache follows the length scale instead of the mean and is restricted to the band where a surface can occur, so the same renderer handles near-deterministic solids, rough surfaces and granular media, and fields that pass from one regime to the other inside a single scene. After two minutes it has the lowest error on all nine scenes, with \AbsWin{} lower error than the strongest published method, and the lowest error for every microsurface BSDF we tested, from diffuse to a smooth conductor. \StrongText{} Its only approximation beyond the published sparse-convolution field is the resolution of the cache, which is a parameter rather than a property of the model.

The comparison also delimits where the method is not the best choice. A realization-free medium has no geometric noise and is ahead during the first \ShortCross{}\,s on Surf, and Chen's octree is ahead for up to the first minute on the dunes whose fine saltation layer makes the cache \StormCacheShare{} of the time per sample. Both cases point to the same cost: the cache is built for the whole band, also where no ray arrives.

Several directions follow. Building tiles on demand, only where rays of the current sample arrive, would remove the cost of occluded band and make the cache cost proportional to what is seen. A combination with realization-free models is natural: a macrofacet medium for the first samples or for length scales below a pixel, the cached realization where the geometry is resolved. Because each sample is an explicit surface, the method also opens GPIS to tools that need one: differentiable rendering of the field parameters through the cache, posterior surfaces conditioned on scans rendered with the same machinery, and temporally coherent animation by evolving the realization from frame to frame instead of resampling it. Finally, the truncated kernels of sparse convolution leave small discontinuities in each realization that an exact renderer shows as seams and that the cache smooths away; compactly supported smooth kernels would remove them for the cache and for every other sparse-convolution method alike.

Hardware ray tracing could also accelerate the traversal. A bounding volume hierarchy over the active tiles, built once per scene, would let the ray-tracing cores find the candidate voxels, with the per-sample flags and the root finder in the intersection program; on the scenes with thin bands, where path tracing dominates the sample, this replaces the two-level DDA. The same hierarchy could find the tiles that rays of a sample reach before the cache is built, which would combine with tiles on demand to reduce the cost where the cache dominates.

\bibliographystyle{ACM-Reference-Format}
\bibliography{refs}

\appendix
\section{Validation of the GPU ports}
\label{sec:validation}

Comparisons between GPIS renderers are only meaningful if each implementation renders the model it claims. We validated every port against the authors' CPU code in Tungsten: Chen et al.'s release, and Seyb et al.'s function-space, weight-space and 3D sparse-convolution media. The function-space and weight-space references are rendered at full resolution with 1{,}276--16{,}419 samples per pixel (up to 1{,}500 CPU-hours each), the others at half or one eighth resolution (seven CPU-hours each). Table~\ref{tab:valid} reports ratios of image means. The process uncovered issues in the reference implementations and in literal ports, all fixed before the timings:
(i) the online conditional sampler of Seyb and Zhou becomes singular when an interpolated hit point lies next to a previous sample, which produced normals from gradients six orders of magnitude too large (dragon $-12\%$ and $-24\%$); a relative nugget of $10^{-4}$ on the conditional variance fixes it;
(ii) shadow rays from a GPIS vertex must inherit the memory of the scattering event, as in Tungsten's transmittance query (knob $-8\%$ without);
(iii) Tungsten selects the phase function of a GPIS by the Gaussian process' identifier, so the knob is a red diffuse surface rather than the mirror listed first in the scene file;
(iv) a ray that starts inside the solid of a realization is absorbed in Tungsten's 3D path, and the cache must do the same;
(v) the knob scene samples Seyb's batches over the whole remaining segment, which under-resolves its length scale; our port reproduces Tungsten's result, and with a fine step it agrees with the Global methods to 0.2\%;
(vi) a hit requires a crossing from positive to negative, also where a ray enters the GPIS box inside a negative region;
(vii) Seyb and Zhou estimated the derivative at a hit as a finite difference over the final bracket of the crossing search, which the nugget noise of (i) turns into wrong normals on steep fields (a rough sea surface 7\% dark); sampling the derivative from the conditional process removes it.
One assumption of Chen et al.'s octree also had to be generalized: it bounds the mean in a voxel by its centre value $\pm$ half the voxel diagonal, which holds for signed-distance means only. The means of our new scenes are height fields or rise faster than a distance outside the band, and the original test skipped voxels that contain the surface (dark stripes on the dunes). We additionally keep every voxel whose mean, sampled on $5^3$ points, comes within $3\sigma$ of zero; on the scenes of the GPIS papers this keeps \ChenOctreeVox{} more voxels but does not change Chen's image means. 
After the fixes, all ports agree with their CPU counterparts within 1--2\%. Chen et al.'s 1D model renders the dragon 2--3\% darker than the function-space and Global models in their own code, a property of the model. The weight-space medium samples the Global model exactly for a stationary kernel, as on the knob; there ReCache, ReCacheU and March3D are 1.1--1.3\% brighter than Tungsten, the same offset as against Tungsten's 3D sparse convolution, so it comes from the export of the scene rather than from the field. For statue, the material outside the GPIS could not be matched exactly, so we compare methods only against each other there.

\input{gen/tab_valid}

\clearpage
\begin{figure*}[!htbp]
  \centering
  \IfFileExists{gen/fig_eq_0.tex}{\input{gen/fig_eq_0}}{}
  \caption{\EqCaptionA}
  \label{fig:eq0}
\end{figure*}
\begin{figure*}[!htbp]
  \centering
  \IfFileExists{gen/fig_eq_1.tex}{\input{gen/fig_eq_1}}{}
  \caption{\EqCaptionB}
  \label{fig:eq1}
\end{figure*}

\end{document}

%% file: gen/final.tex
\newcommand{\MarchSlow}{216--2{,}090$\times$}
\newcommand{\UniCorners}{3$\times$}
\newcommand{\SkipGain}{33--71\%}
\newcommand{\ShmGain}{22--26\%}
\newcommand{\KappaText}{On cloud, $\kappa=$ 1, 1.5, 2 and 3 cost 3.4, 3.8, 3.9 and 5.3\,ms per sample, with image means of 1.001, 1.000, 1.000 and 1.000 relative to the reference. On the dusk dune, $\kappa=$ 1, 1.5 and 2 cost 72.6, 151 and 242\,ms per sample, with image means of 0.992, 0.995 and 1.000 relative to the reference ($\kappa=3$ exceeds the GPU memory). The mean is converged at $\kappa\geq1.5$; we use $\kappa=2$. A band of $2\sigma$ or $4\sigma$ instead of $3\sigma$ changes the mean by at most 0.0\%.}

\newcommand{\AbsWin}{1.4--53$\times$}
\newcommand{\UniBias}{2\%}
\newcommand{\ConvSeconds}{120}

\newcommand{\PerfText}{After 120\,s ReCache has the lowest error on every scene; the strongest published method has 1.4--53$\times$ its error. On dune storm, dune dusk and dune windward, whose large bands of fine-grained sand make the cache the dominant cost (Section~\ref{sec:discussion}), Chen has the lower error during the first 56, 7 and 58\,s, respectively. Macro levels off at the bias of its exponential medium on every scene but the knob, since that medium misses the correlated shadowing inside the plumes and the grains, and Chen at the bias of its per-ray 1D model on most scenes (Figure~\ref{fig:conv}). Zhou and Seyb cost one to three orders of magnitude more per sample. At equal samples (Figure~\ref{fig:convspp}) all methods start close together: at 16 samples per pixel the strongest other method has 0.8--1.4$\times$ the error of ReCache, because sharing leaves the per-pixel variance unchanged. With more samples the other methods level off on most scenes, Zhou and Seyb at the difference between their Renewal+ model and the Global model of the reference; at 1000 samples per pixel the strongest of them has 1.1--9.9$\times$ the error of ReCache, the only method that keeps converging on every scene.}
\newcommand{\MThreeWinA}{1.3--14.1$\times$}
\newcommand{\MThreeWinB}{1.3--20.9$\times$}
\newcommand{\MThreeSpp}{353--5{,}870}
\newcommand{\MThreeUnres}{Buddha, Surf, Knob, Dragon}
\newcommand{\StrongText}{The strongest published method is not the same on every scene: after two minutes it is Chen on seven scenes and Macro on knob and statue, and after ten minutes Zhou overtakes Chen on dune dusk. ReCache has the lowest error on all of them. Each competitor is accurate where its approximation happens to match the scene, whereas ReCache has no model bias that depends on the scene: one method can be used throughout without knowing in advance which approximation suits a scene.}
\newcommand{\ConvSppCaption}{Error over samples per pixel on the scenes of Figure~\ref{fig:conv}, up to 1000 (both axes logarithmic). At few samples all methods are close to ReCache, whose per-pixel variance is unchanged by sharing; with more samples the others level off on most scenes at the bias of their model or approximation. Errors against the independent March3D references, minus their noise.}
\newcommand{\ConvCaption}{Ten minutes per method: error over time on Buddha, Surf, Dune dusk, Knob, Dragon and Cloud (relMSE on a log axis) against independent references rendered with March3D, minus their noise. Chen and Macro reach the bias of their models, and ReCacheU the bias of its coarser grid; ReCache converges to the level set by its cache resolution and by the kernel truncation that March3D renders exactly.}

\newcommand{\RefSpp}{6{,}978--1{,}063{,}527}
\newcommand{\MarchAgree}{1.3\%}
\newcommand{\FrozenMs}{8--41\,ms per sample at $1024\times512$}
\newcommand{\StormCacheShare}{83\%}
\newcommand{\ChenOctreeVox}{1--13\%}

\newcommand{\CacheNmin}{3}

\newcommand{\MatText}{ReCache has the lowest error on every material, with 4.3--8.5$\times$ lower error than the strongest other method (diffuse: Macro, matte: Chen, rough: Chen, mirror: Chen). Its cost per sample hardly depends on the BSDF (1{,}327--1{,}617 samples in 10\,s), since every bounce reuses the cache. The BSDF does change the memory models: with Renewal+ memory, Seyb renders the diffuse dragon within 0.2\% of the reference but the conductors 8--14\% darker, an effect of the memory model (\S\ref{sec:discussion}).}
\newcommand{\MatCaption}{Microsurface materials on the dragon of Chen et al. (two scattering events): converged references (top) and 10-s equal-time crops of the orange region (bottom) for the realization-free medium of Huang et al., Chen et al., and ReCache, with the relMSE of the crop.}
\newcommand{\EqCaptionA}{Equal-time comparison ($1024\times512$, four scattering events, cropped to 1.7:1) on four of the scenes in which one field changes regime (Dune windward is in the tables). Each scene is rendered for the time given under its name, chosen so that the differences are visible at print size. For each method: relMSE of the full image (top left) and of the two insets, samples per pixel (top right), and the reduction in relMSE over the realization-free medium of Huang et al. (bottom left). Each pair of insets has its own exposure, the same for all methods. References are converged renderings on a GPU cluster.}
\newcommand{\EqCaptionB}{Equal-time comparison (two scattering events) on the scenes of Chen et al. (dragon, cloud), Xu et al. (statue: one inset on the rhino, one on the statue) and Seyb et al. (knob, rendered at $512\times512$ and cropped). Each scene is rendered for the time given under its name. Labels as in Figure~\ref{fig:eq0}.}

\newcommand{\RealizCaption}{Realizations of a GPIS and their ensemble. Top: the mean is a sphere and the noise is small ($\sigma=0.035$, $\ell=0.08$); bottom: the mean is a box and the uncertainty is large and smooth ($\sigma=0.11$, $\ell=0.3$). Each realization is one deterministic surface drawn from the random field. The ensemble image (converged) is their average, a soft surface that no single realization has. The second row of each scene averages the first $N$ realizations, with the relMSE to the ensemble, which falls as $1/N$.}
\newcommand{\ShareCaption}{Independent realizations per path (left, the uncached March3D) and one realization shared by all paths of a sample (right, ReCache) on the dragon, after 1 and 16 samples per pixel. Both estimate the same ensemble average; with sharing, every sample is one plausible surface, so the error is coherent across the image rather than per-pixel noise, and the cost of the realization is paid once per sample.}
\newcommand{\ShortText}{A realization-free medium has no geometric noise. At very small budgets it can therefore have a lower error than any realization-based method: on Surf, Macro has 0.69$\times$ the error of ReCache after 0.25\,s and 0.89$\times$ after 4\,s (Figure~\ref{fig:short}). Macro also needs neither a cache nor a mean texture and has the lowest cost per sample on several scenes (Table~\ref{tab:cost}). Its error, however, is a bias: the exponential medium misses the correlation between scattering events, which in the granular plumes and the spray is visible as a too uniform, too bright or too dark medium (Figure~\ref{fig:eq0}). When a preview of a large, granular field is needed in a fraction of a second and an error of a few percent is acceptable, a realization-free model is the better choice; ReCache is preferable whenever the image must converge.}
\newcommand{\ShortCaption}{Very short budgets on Surf. Top: reference, with the crop marked. Below: crops of Macro (top row) and ReCache (bottom row) after 0.25, 1, 4 and 10\,s, with the relMSE of the full image and the samples per pixel reached. Without explicit realizations, Macro has no geometric noise and is ahead at the smallest budgets; with more time ReCache overtakes it, while Macro converges to the smoother, hazier appearance of its exponential medium.}
\newcommand{\ShortCross}{6}

%% file: gen/teaser_caption.tex
\newcommand{\TeaserCaptionNew}{ReCache renders Gaussian process implicit surfaces on the GPU by sharing one cached realization among all paths of a sample. Left: a scanned Buddha that is a crisp bronze and stone solid at the head and a cloud of grains at the feet, next to the dragon of Chen et al.; middle: a sea surface with spray and mist; right: sand blown off a dune. The images on the top are converged renderings; below, equal-time crops of the realization-free medium of \cite{Huang2026}, the per-ray 1D model of \cite{Chen2026} and ReCache.}

%% file: gen/teaser.tex
\definecolor{teaserorange}{rgb}{1.0,0.43137,0.0}
\begin{tikzpicture}[x=1pt,y=1pt,font=\sffamily\fontsize{7.4}{8.9}\selectfont]
\node[anchor=north west,inner sep=0] at (0.00pt,0pt) {\includegraphics[width=167.80pt,height=83.90pt]{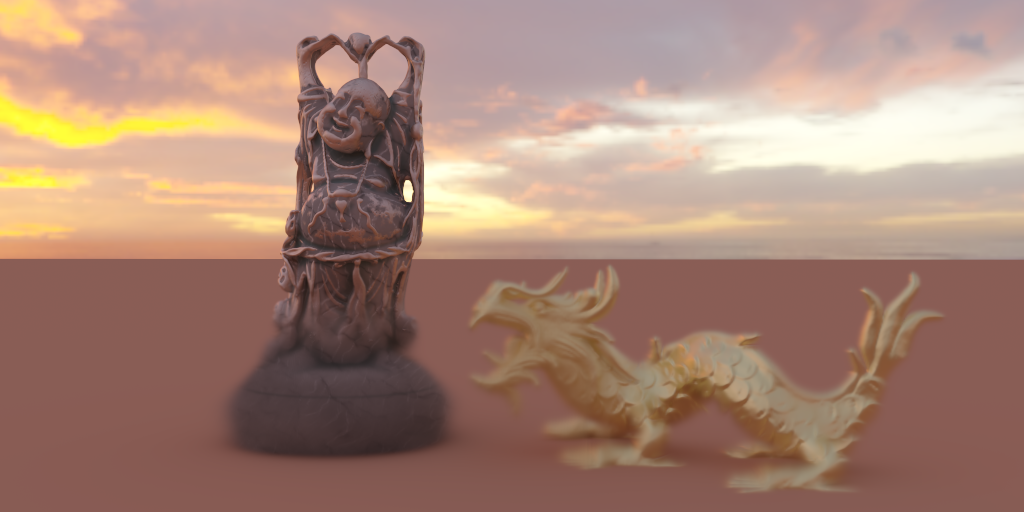}};
\draw[teaserorange,line width=1.2pt] (44.19pt,-50.09pt) rectangle (67.57pt,-73.47pt);
\node[anchor=north west,inner sep=0,text=black] at (4.00pt,-2.20pt) {Buddha, 10 s};
\node[anchor=north west,inner sep=0,text=black] at (3.96pt,-2.01pt) {Buddha, 10 s};
\node[anchor=north west,inner sep=0,text=black] at (3.85pt,-1.85pt) {Buddha, 10 s};
\node[anchor=north west,inner sep=0,text=black] at (3.69pt,-1.74pt) {Buddha, 10 s};
\node[anchor=north west,inner sep=0,text=black] at (3.50pt,-1.70pt) {Buddha, 10 s};
\node[anchor=north west,inner sep=0,text=black] at (3.31pt,-1.74pt) {Buddha, 10 s};
\node[anchor=north west,inner sep=0,text=black] at (3.15pt,-1.85pt) {Buddha, 10 s};
\node[anchor=north west,inner sep=0,text=black] at (3.04pt,-2.01pt) {Buddha, 10 s};
\node[anchor=north west,inner sep=0,text=black] at (3.00pt,-2.20pt) {Buddha, 10 s};
\node[anchor=north west,inner sep=0,text=black] at (3.04pt,-2.39pt) {Buddha, 10 s};
\node[anchor=north west,inner sep=0,text=black] at (3.15pt,-2.55pt) {Buddha, 10 s};
\node[anchor=north west,inner sep=0,text=black] at (3.31pt,-2.66pt) {Buddha, 10 s};
\node[anchor=north west,inner sep=0,text=black] at (3.50pt,-2.70pt) {Buddha, 10 s};
\node[anchor=north west,inner sep=0,text=black] at (3.69pt,-2.66pt) {Buddha, 10 s};
\node[anchor=north west,inner sep=0,text=black] at (3.85pt,-2.55pt) {Buddha, 10 s};
\node[anchor=north west,inner sep=0,text=black] at (3.96pt,-2.39pt) {Buddha, 10 s};
\node[anchor=north west,inner sep=0,text=white] at (3.50pt,-2.20pt) {Buddha, 10 s};
\node[anchor=north west,inner sep=0] at (0.00pt,-85.80pt) {\includegraphics[width=54.67pt,height=54.67pt]{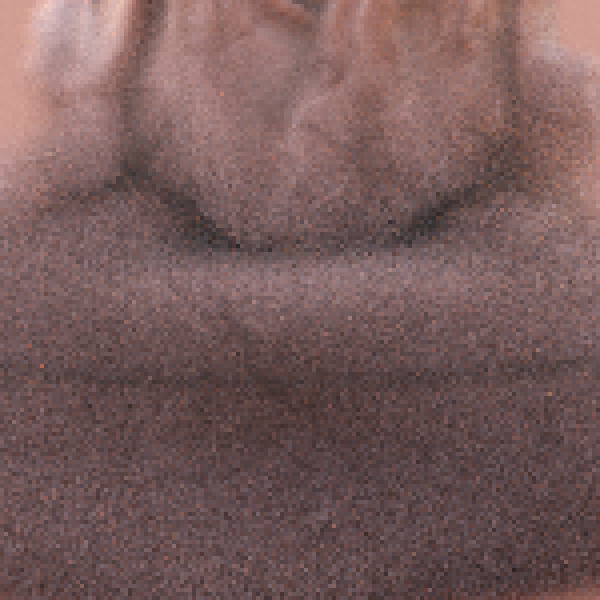}};
\draw[teaserorange,line width=1.2pt] (0.60pt,-86.40pt) rectangle (54.07pt,-139.87pt);
\node[anchor=north east,inner sep=0,text=black] at (52.77pt,-88.20pt) {Huang};
\node[anchor=north east,inner sep=0,text=black] at (52.73pt,-88.01pt) {Huang};
\node[anchor=north east,inner sep=0,text=black] at (52.62pt,-87.85pt) {Huang};
\node[anchor=north east,inner sep=0,text=black] at (52.46pt,-87.74pt) {Huang};
\node[anchor=north east,inner sep=0,text=black] at (52.27pt,-87.70pt) {Huang};
\node[anchor=north east,inner sep=0,text=black] at (52.08pt,-87.74pt) {Huang};
\node[anchor=north east,inner sep=0,text=black] at (51.91pt,-87.85pt) {Huang};
\node[anchor=north east,inner sep=0,text=black] at (51.80pt,-88.01pt) {Huang};
\node[anchor=north east,inner sep=0,text=black] at (51.77pt,-88.20pt) {Huang};
\node[anchor=north east,inner sep=0,text=black] at (51.80pt,-88.39pt) {Huang};
\node[anchor=north east,inner sep=0,text=black] at (51.91pt,-88.55pt) {Huang};
\node[anchor=north east,inner sep=0,text=black] at (52.08pt,-88.66pt) {Huang};
\node[anchor=north east,inner sep=0,text=black] at (52.27pt,-88.70pt) {Huang};
\node[anchor=north east,inner sep=0,text=black] at (52.46pt,-88.66pt) {Huang};
\node[anchor=north east,inner sep=0,text=black] at (52.62pt,-88.55pt) {Huang};
\node[anchor=north east,inner sep=0,text=black] at (52.73pt,-88.39pt) {Huang};
\node[anchor=north east,inner sep=0,text=white] at (52.27pt,-88.20pt) {Huang};
\node[anchor=south east,inner sep=0,text=black] at (52.57pt,-137.67pt) {5.3e-02};
\node[anchor=south east,inner sep=0,text=black] at (52.53pt,-137.48pt) {5.3e-02};
\node[anchor=south east,inner sep=0,text=black] at (52.42pt,-137.31pt) {5.3e-02};
\node[anchor=south east,inner sep=0,text=black] at (52.26pt,-137.20pt) {5.3e-02};
\node[anchor=south east,inner sep=0,text=black] at (52.07pt,-137.17pt) {5.3e-02};
\node[anchor=south east,inner sep=0,text=black] at (51.88pt,-137.20pt) {5.3e-02};
\node[anchor=south east,inner sep=0,text=black] at (51.71pt,-137.31pt) {5.3e-02};
\node[anchor=south east,inner sep=0,text=black] at (51.60pt,-137.48pt) {5.3e-02};
\node[anchor=south east,inner sep=0,text=black] at (51.57pt,-137.67pt) {5.3e-02};
\node[anchor=south east,inner sep=0,text=black] at (51.60pt,-137.86pt) {5.3e-02};
\node[anchor=south east,inner sep=0,text=black] at (51.71pt,-138.02pt) {5.3e-02};
\node[anchor=south east,inner sep=0,text=black] at (51.88pt,-138.13pt) {5.3e-02};
\node[anchor=south east,inner sep=0,text=black] at (52.07pt,-138.17pt) {5.3e-02};
\node[anchor=south east,inner sep=0,text=black] at (52.26pt,-138.13pt) {5.3e-02};
\node[anchor=south east,inner sep=0,text=black] at (52.42pt,-138.02pt) {5.3e-02};
\node[anchor=south east,inner sep=0,text=black] at (52.53pt,-137.86pt) {5.3e-02};
\node[anchor=south east,inner sep=0,text=white] at (52.07pt,-137.67pt) {5.3e-02};
\node[anchor=north west,inner sep=0] at (56.57pt,-85.80pt) {\includegraphics[width=54.67pt,height=54.67pt]{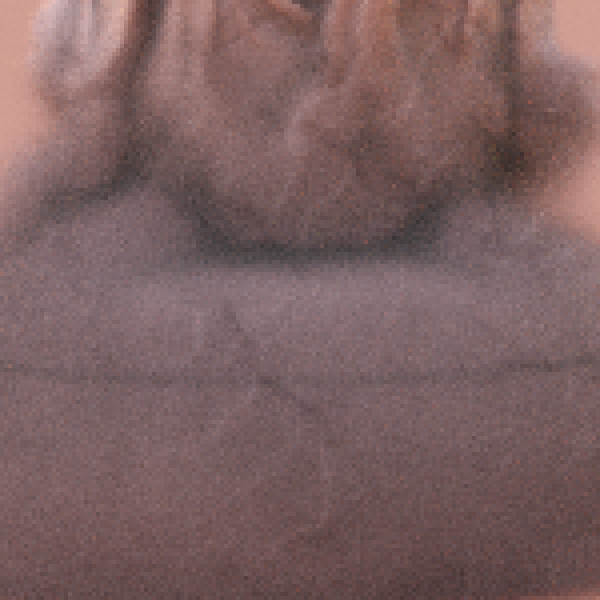}};
\draw[teaserorange,line width=1.2pt] (57.17pt,-86.40pt) rectangle (110.63pt,-139.87pt);
\node[anchor=north east,inner sep=0,text=black] at (109.33pt,-88.20pt) {Chen};
\node[anchor=north east,inner sep=0,text=black] at (109.30pt,-88.01pt) {Chen};
\node[anchor=north east,inner sep=0,text=black] at (109.19pt,-87.85pt) {Chen};
\node[anchor=north east,inner sep=0,text=black] at (109.02pt,-87.74pt) {Chen};
\node[anchor=north east,inner sep=0,text=black] at (108.83pt,-87.70pt) {Chen};
\node[anchor=north east,inner sep=0,text=black] at (108.64pt,-87.74pt) {Chen};
\node[anchor=north east,inner sep=0,text=black] at (108.48pt,-87.85pt) {Chen};
\node[anchor=north east,inner sep=0,text=black] at (108.37pt,-88.01pt) {Chen};
\node[anchor=north east,inner sep=0,text=black] at (108.33pt,-88.20pt) {Chen};
\node[anchor=north east,inner sep=0,text=black] at (108.37pt,-88.39pt) {Chen};
\node[anchor=north east,inner sep=0,text=black] at (108.48pt,-88.55pt) {Chen};
\node[anchor=north east,inner sep=0,text=black] at (108.64pt,-88.66pt) {Chen};
\node[anchor=north east,inner sep=0,text=black] at (108.83pt,-88.70pt) {Chen};
\node[anchor=north east,inner sep=0,text=black] at (109.02pt,-88.66pt) {Chen};
\node[anchor=north east,inner sep=0,text=black] at (109.19pt,-88.55pt) {Chen};
\node[anchor=north east,inner sep=0,text=black] at (109.30pt,-88.39pt) {Chen};
\node[anchor=north east,inner sep=0,text=white] at (108.83pt,-88.20pt) {Chen};
\node[anchor=south east,inner sep=0,text=black] at (109.13pt,-137.67pt) {1.7e-02};
\node[anchor=south east,inner sep=0,text=black] at (109.10pt,-137.48pt) {1.7e-02};
\node[anchor=south east,inner sep=0,text=black] at (108.99pt,-137.31pt) {1.7e-02};
\node[anchor=south east,inner sep=0,text=black] at (108.82pt,-137.20pt) {1.7e-02};
\node[anchor=south east,inner sep=0,text=black] at (108.63pt,-137.17pt) {1.7e-02};
\node[anchor=south east,inner sep=0,text=black] at (108.44pt,-137.20pt) {1.7e-02};
\node[anchor=south east,inner sep=0,text=black] at (108.28pt,-137.31pt) {1.7e-02};
\node[anchor=south east,inner sep=0,text=black] at (108.17pt,-137.48pt) {1.7e-02};
\node[anchor=south east,inner sep=0,text=black] at (108.13pt,-137.67pt) {1.7e-02};
\node[anchor=south east,inner sep=0,text=black] at (108.17pt,-137.86pt) {1.7e-02};
\node[anchor=south east,inner sep=0,text=black] at (108.28pt,-138.02pt) {1.7e-02};
\node[anchor=south east,inner sep=0,text=black] at (108.44pt,-138.13pt) {1.7e-02};
\node[anchor=south east,inner sep=0,text=black] at (108.63pt,-138.17pt) {1.7e-02};
\node[anchor=south east,inner sep=0,text=black] at (108.82pt,-138.13pt) {1.7e-02};
\node[anchor=south east,inner sep=0,text=black] at (108.99pt,-138.02pt) {1.7e-02};
\node[anchor=south east,inner sep=0,text=black] at (109.10pt,-137.86pt) {1.7e-02};
\node[anchor=south east,inner sep=0,text=white] at (108.63pt,-137.67pt) {1.7e-02};
\node[anchor=north west,inner sep=0] at (113.13pt,-85.80pt) {\includegraphics[width=54.67pt,height=54.67pt]{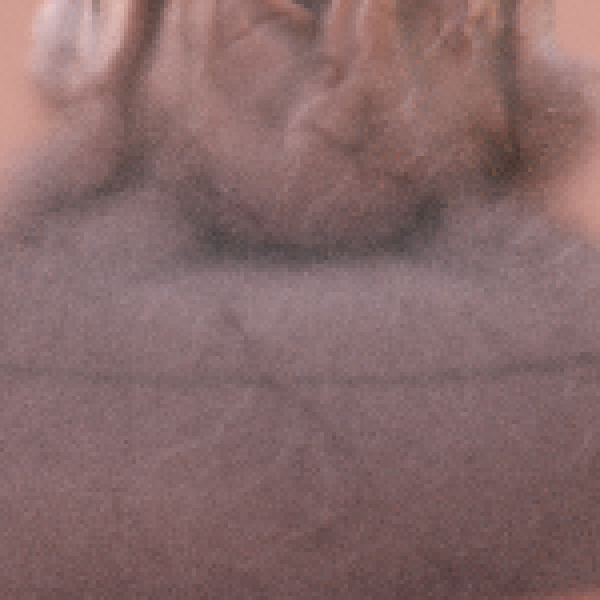}};
\draw[teaserorange,line width=1.2pt] (113.73pt,-86.40pt) rectangle (167.20pt,-139.87pt);
\node[anchor=north east,inner sep=0,text=black] at (165.90pt,-88.20pt) {ReCache};
\node[anchor=north east,inner sep=0,text=black] at (165.86pt,-88.01pt) {ReCache};
\node[anchor=north east,inner sep=0,text=black] at (165.75pt,-87.85pt) {ReCache};
\node[anchor=north east,inner sep=0,text=black] at (165.59pt,-87.74pt) {ReCache};
\node[anchor=north east,inner sep=0,text=black] at (165.40pt,-87.70pt) {ReCache};
\node[anchor=north east,inner sep=0,text=black] at (165.21pt,-87.74pt) {ReCache};
\node[anchor=north east,inner sep=0,text=black] at (165.05pt,-87.85pt) {ReCache};
\node[anchor=north east,inner sep=0,text=black] at (164.94pt,-88.01pt) {ReCache};
\node[anchor=north east,inner sep=0,text=black] at (164.90pt,-88.20pt) {ReCache};
\node[anchor=north east,inner sep=0,text=black] at (164.94pt,-88.39pt) {ReCache};
\node[anchor=north east,inner sep=0,text=black] at (165.05pt,-88.55pt) {ReCache};
\node[anchor=north east,inner sep=0,text=black] at (165.21pt,-88.66pt) {ReCache};
\node[anchor=north east,inner sep=0,text=black] at (165.40pt,-88.70pt) {ReCache};
\node[anchor=north east,inner sep=0,text=black] at (165.59pt,-88.66pt) {ReCache};
\node[anchor=north east,inner sep=0,text=black] at (165.75pt,-88.55pt) {ReCache};
\node[anchor=north east,inner sep=0,text=black] at (165.86pt,-88.39pt) {ReCache};
\node[anchor=north east,inner sep=0,text=white] at (165.40pt,-88.20pt) {ReCache};
\node[anchor=south east,inner sep=0,text=black] at (165.70pt,-137.67pt) {2.6e-03};
\node[anchor=south east,inner sep=0,text=black] at (165.66pt,-137.48pt) {2.6e-03};
\node[anchor=south east,inner sep=0,text=black] at (165.55pt,-137.31pt) {2.6e-03};
\node[anchor=south east,inner sep=0,text=black] at (165.39pt,-137.20pt) {2.6e-03};
\node[anchor=south east,inner sep=0,text=black] at (165.20pt,-137.17pt) {2.6e-03};
\node[anchor=south east,inner sep=0,text=black] at (165.01pt,-137.20pt) {2.6e-03};
\node[anchor=south east,inner sep=0,text=black] at (164.85pt,-137.31pt) {2.6e-03};
\node[anchor=south east,inner sep=0,text=black] at (164.74pt,-137.48pt) {2.6e-03};
\node[anchor=south east,inner sep=0,text=black] at (164.70pt,-137.67pt) {2.6e-03};
\node[anchor=south east,inner sep=0,text=black] at (164.74pt,-137.86pt) {2.6e-03};
\node[anchor=south east,inner sep=0,text=black] at (164.85pt,-138.02pt) {2.6e-03};
\node[anchor=south east,inner sep=0,text=black] at (165.01pt,-138.13pt) {2.6e-03};
\node[anchor=south east,inner sep=0,text=black] at (165.20pt,-138.17pt) {2.6e-03};
\node[anchor=south east,inner sep=0,text=black] at (165.39pt,-138.13pt) {2.6e-03};
\node[anchor=south east,inner sep=0,text=black] at (165.55pt,-138.02pt) {2.6e-03};
\node[anchor=south east,inner sep=0,text=black] at (165.66pt,-137.86pt) {2.6e-03};
\node[anchor=south east,inner sep=0,text=white] at (165.20pt,-137.67pt) {2.6e-03};
\node[anchor=north west,inner sep=0] at (171.20pt,0pt) {\includegraphics[width=167.80pt,height=83.90pt]{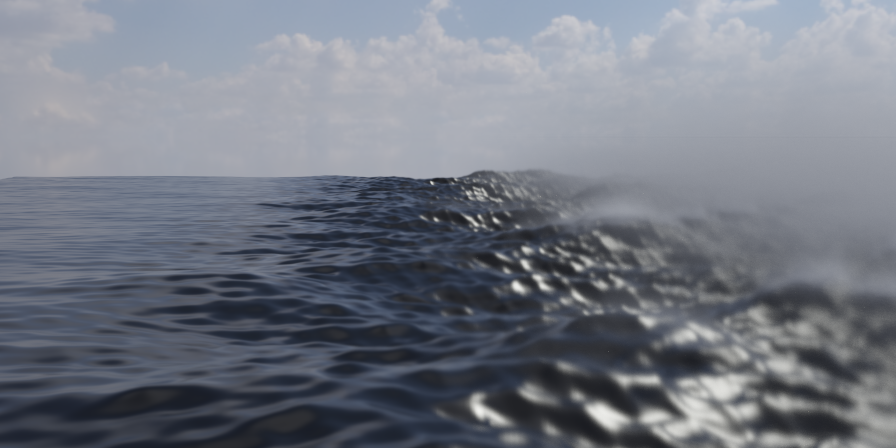}};
\draw[teaserorange,line width=1.2pt] (289.60pt,-38.24pt) rectangle (316.49pt,-65.13pt);
\node[anchor=north west,inner sep=0,text=black] at (175.20pt,-2.20pt) {Surf, 10 min};
\node[anchor=north west,inner sep=0,text=black] at (175.16pt,-2.01pt) {Surf, 10 min};
\node[anchor=north west,inner sep=0,text=black] at (175.05pt,-1.85pt) {Surf, 10 min};
\node[anchor=north west,inner sep=0,text=black] at (174.89pt,-1.74pt) {Surf, 10 min};
\node[anchor=north west,inner sep=0,text=black] at (174.70pt,-1.70pt) {Surf, 10 min};
\node[anchor=north west,inner sep=0,text=black] at (174.51pt,-1.74pt) {Surf, 10 min};
\node[anchor=north west,inner sep=0,text=black] at (174.35pt,-1.85pt) {Surf, 10 min};
\node[anchor=north west,inner sep=0,text=black] at (174.24pt,-2.01pt) {Surf, 10 min};
\node[anchor=north west,inner sep=0,text=black] at (174.20pt,-2.20pt) {Surf, 10 min};
\node[anchor=north west,inner sep=0,text=black] at (174.24pt,-2.39pt) {Surf, 10 min};
\node[anchor=north west,inner sep=0,text=black] at (174.35pt,-2.55pt) {Surf, 10 min};
\node[anchor=north west,inner sep=0,text=black] at (174.51pt,-2.66pt) {Surf, 10 min};
\node[anchor=north west,inner sep=0,text=black] at (174.70pt,-2.70pt) {Surf, 10 min};
\node[anchor=north west,inner sep=0,text=black] at (174.89pt,-2.66pt) {Surf, 10 min};
\node[anchor=north west,inner sep=0,text=black] at (175.05pt,-2.55pt) {Surf, 10 min};
\node[anchor=north west,inner sep=0,text=black] at (175.16pt,-2.39pt) {Surf, 10 min};
\node[anchor=north west,inner sep=0,text=white] at (174.70pt,-2.20pt) {Surf, 10 min};
\node[anchor=north west,inner sep=0] at (171.20pt,-85.80pt) {\includegraphics[width=54.67pt,height=54.67pt]{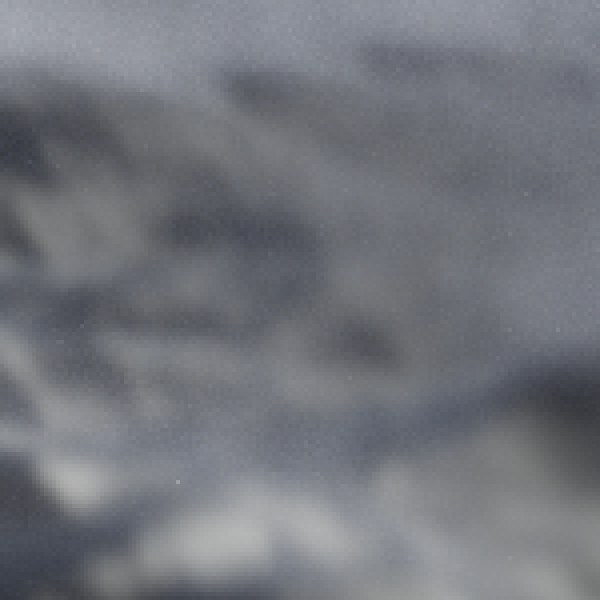}};
\draw[teaserorange,line width=1.2pt] (171.80pt,-86.40pt) rectangle (225.27pt,-139.87pt);
\node[anchor=north east,inner sep=0,text=black] at (223.97pt,-88.20pt) {Huang};
\node[anchor=north east,inner sep=0,text=black] at (223.93pt,-88.01pt) {Huang};
\node[anchor=north east,inner sep=0,text=black] at (223.82pt,-87.85pt) {Huang};
\node[anchor=north east,inner sep=0,text=black] at (223.66pt,-87.74pt) {Huang};
\node[anchor=north east,inner sep=0,text=black] at (223.47pt,-87.70pt) {Huang};
\node[anchor=north east,inner sep=0,text=black] at (223.28pt,-87.74pt) {Huang};
\node[anchor=north east,inner sep=0,text=black] at (223.11pt,-87.85pt) {Huang};
\node[anchor=north east,inner sep=0,text=black] at (223.00pt,-88.01pt) {Huang};
\node[anchor=north east,inner sep=0,text=black] at (222.97pt,-88.20pt) {Huang};
\node[anchor=north east,inner sep=0,text=black] at (223.00pt,-88.39pt) {Huang};
\node[anchor=north east,inner sep=0,text=black] at (223.11pt,-88.55pt) {Huang};
\node[anchor=north east,inner sep=0,text=black] at (223.28pt,-88.66pt) {Huang};
\node[anchor=north east,inner sep=0,text=black] at (223.47pt,-88.70pt) {Huang};
\node[anchor=north east,inner sep=0,text=black] at (223.66pt,-88.66pt) {Huang};
\node[anchor=north east,inner sep=0,text=black] at (223.82pt,-88.55pt) {Huang};
\node[anchor=north east,inner sep=0,text=black] at (223.93pt,-88.39pt) {Huang};
\node[anchor=north east,inner sep=0,text=white] at (223.47pt,-88.20pt) {Huang};
\node[anchor=south east,inner sep=0,text=black] at (223.77pt,-137.67pt) {5.8e-02};
\node[anchor=south east,inner sep=0,text=black] at (223.73pt,-137.48pt) {5.8e-02};
\node[anchor=south east,inner sep=0,text=black] at (223.62pt,-137.31pt) {5.8e-02};
\node[anchor=south east,inner sep=0,text=black] at (223.46pt,-137.20pt) {5.8e-02};
\node[anchor=south east,inner sep=0,text=black] at (223.27pt,-137.17pt) {5.8e-02};
\node[anchor=south east,inner sep=0,text=black] at (223.08pt,-137.20pt) {5.8e-02};
\node[anchor=south east,inner sep=0,text=black] at (222.91pt,-137.31pt) {5.8e-02};
\node[anchor=south east,inner sep=0,text=black] at (222.80pt,-137.48pt) {5.8e-02};
\node[anchor=south east,inner sep=0,text=black] at (222.77pt,-137.67pt) {5.8e-02};
\node[anchor=south east,inner sep=0,text=black] at (222.80pt,-137.86pt) {5.8e-02};
\node[anchor=south east,inner sep=0,text=black] at (222.91pt,-138.02pt) {5.8e-02};
\node[anchor=south east,inner sep=0,text=black] at (223.08pt,-138.13pt) {5.8e-02};
\node[anchor=south east,inner sep=0,text=black] at (223.27pt,-138.17pt) {5.8e-02};
\node[anchor=south east,inner sep=0,text=black] at (223.46pt,-138.13pt) {5.8e-02};
\node[anchor=south east,inner sep=0,text=black] at (223.62pt,-138.02pt) {5.8e-02};
\node[anchor=south east,inner sep=0,text=black] at (223.73pt,-137.86pt) {5.8e-02};
\node[anchor=south east,inner sep=0,text=white] at (223.27pt,-137.67pt) {5.8e-02};
\node[anchor=north west,inner sep=0] at (227.77pt,-85.80pt) {\includegraphics[width=54.67pt,height=54.67pt]{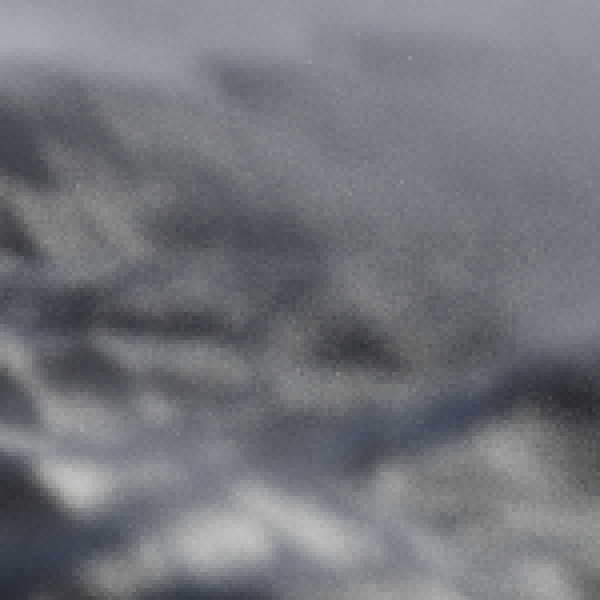}};
\draw[teaserorange,line width=1.2pt] (228.37pt,-86.40pt) rectangle (281.83pt,-139.87pt);
\node[anchor=north east,inner sep=0,text=black] at (280.53pt,-88.20pt) {Chen};
\node[anchor=north east,inner sep=0,text=black] at (280.50pt,-88.01pt) {Chen};
\node[anchor=north east,inner sep=0,text=black] at (280.39pt,-87.85pt) {Chen};
\node[anchor=north east,inner sep=0,text=black] at (280.22pt,-87.74pt) {Chen};
\node[anchor=north east,inner sep=0,text=black] at (280.03pt,-87.70pt) {Chen};
\node[anchor=north east,inner sep=0,text=black] at (279.84pt,-87.74pt) {Chen};
\node[anchor=north east,inner sep=0,text=black] at (279.68pt,-87.85pt) {Chen};
\node[anchor=north east,inner sep=0,text=black] at (279.57pt,-88.01pt) {Chen};
\node[anchor=north east,inner sep=0,text=black] at (279.53pt,-88.20pt) {Chen};
\node[anchor=north east,inner sep=0,text=black] at (279.57pt,-88.39pt) {Chen};
\node[anchor=north east,inner sep=0,text=black] at (279.68pt,-88.55pt) {Chen};
\node[anchor=north east,inner sep=0,text=black] at (279.84pt,-88.66pt) {Chen};
\node[anchor=north east,inner sep=0,text=black] at (280.03pt,-88.70pt) {Chen};
\node[anchor=north east,inner sep=0,text=black] at (280.22pt,-88.66pt) {Chen};
\node[anchor=north east,inner sep=0,text=black] at (280.39pt,-88.55pt) {Chen};
\node[anchor=north east,inner sep=0,text=black] at (280.50pt,-88.39pt) {Chen};
\node[anchor=north east,inner sep=0,text=white] at (280.03pt,-88.20pt) {Chen};
\node[anchor=south east,inner sep=0,text=black] at (280.33pt,-137.67pt) {1.9e-02};
\node[anchor=south east,inner sep=0,text=black] at (280.30pt,-137.48pt) {1.9e-02};
\node[anchor=south east,inner sep=0,text=black] at (280.19pt,-137.31pt) {1.9e-02};
\node[anchor=south east,inner sep=0,text=black] at (280.02pt,-137.20pt) {1.9e-02};
\node[anchor=south east,inner sep=0,text=black] at (279.83pt,-137.17pt) {1.9e-02};
\node[anchor=south east,inner sep=0,text=black] at (279.64pt,-137.20pt) {1.9e-02};
\node[anchor=south east,inner sep=0,text=black] at (279.48pt,-137.31pt) {1.9e-02};
\node[anchor=south east,inner sep=0,text=black] at (279.37pt,-137.48pt) {1.9e-02};
\node[anchor=south east,inner sep=0,text=black] at (279.33pt,-137.67pt) {1.9e-02};
\node[anchor=south east,inner sep=0,text=black] at (279.37pt,-137.86pt) {1.9e-02};
\node[anchor=south east,inner sep=0,text=black] at (279.48pt,-138.02pt) {1.9e-02};
\node[anchor=south east,inner sep=0,text=black] at (279.64pt,-138.13pt) {1.9e-02};
\node[anchor=south east,inner sep=0,text=black] at (279.83pt,-138.17pt) {1.9e-02};
\node[anchor=south east,inner sep=0,text=black] at (280.02pt,-138.13pt) {1.9e-02};
\node[anchor=south east,inner sep=0,text=black] at (280.19pt,-138.02pt) {1.9e-02};
\node[anchor=south east,inner sep=0,text=black] at (280.30pt,-137.86pt) {1.9e-02};
\node[anchor=south east,inner sep=0,text=white] at (279.83pt,-137.67pt) {1.9e-02};
\node[anchor=north west,inner sep=0] at (284.33pt,-85.80pt) {\includegraphics[width=54.67pt,height=54.67pt]{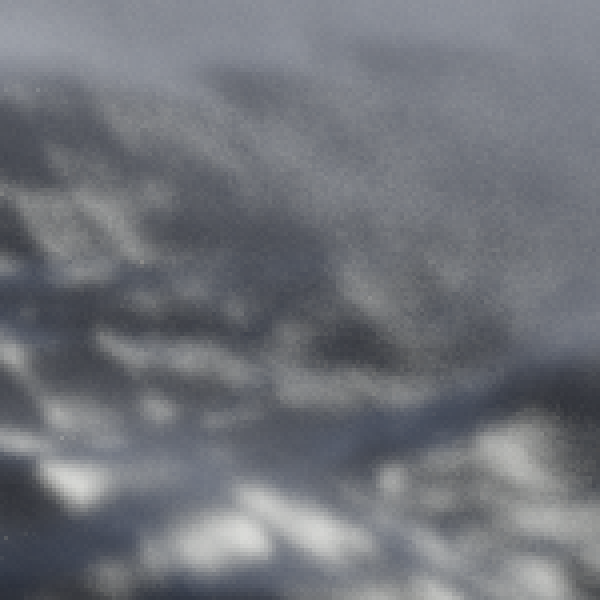}};
\draw[teaserorange,line width=1.2pt] (284.93pt,-86.40pt) rectangle (338.40pt,-139.87pt);
\node[anchor=north east,inner sep=0,text=black] at (337.10pt,-88.20pt) {ReCache};
\node[anchor=north east,inner sep=0,text=black] at (337.06pt,-88.01pt) {ReCache};
\node[anchor=north east,inner sep=0,text=black] at (336.95pt,-87.85pt) {ReCache};
\node[anchor=north east,inner sep=0,text=black] at (336.79pt,-87.74pt) {ReCache};
\node[anchor=north east,inner sep=0,text=black] at (336.60pt,-87.70pt) {ReCache};
\node[anchor=north east,inner sep=0,text=black] at (336.41pt,-87.74pt) {ReCache};
\node[anchor=north east,inner sep=0,text=black] at (336.25pt,-87.85pt) {ReCache};
\node[anchor=north east,inner sep=0,text=black] at (336.14pt,-88.01pt) {ReCache};
\node[anchor=north east,inner sep=0,text=black] at (336.10pt,-88.20pt) {ReCache};
\node[anchor=north east,inner sep=0,text=black] at (336.14pt,-88.39pt) {ReCache};
\node[anchor=north east,inner sep=0,text=black] at (336.25pt,-88.55pt) {ReCache};
\node[anchor=north east,inner sep=0,text=black] at (336.41pt,-88.66pt) {ReCache};
\node[anchor=north east,inner sep=0,text=black] at (336.60pt,-88.70pt) {ReCache};
\node[anchor=north east,inner sep=0,text=black] at (336.79pt,-88.66pt) {ReCache};
\node[anchor=north east,inner sep=0,text=black] at (336.95pt,-88.55pt) {ReCache};
\node[anchor=north east,inner sep=0,text=black] at (337.06pt,-88.39pt) {ReCache};
\node[anchor=north east,inner sep=0,text=white] at (336.60pt,-88.20pt) {ReCache};
\node[anchor=south east,inner sep=0,text=black] at (336.90pt,-137.67pt) {3.0e-03};
\node[anchor=south east,inner sep=0,text=black] at (336.86pt,-137.48pt) {3.0e-03};
\node[anchor=south east,inner sep=0,text=black] at (336.75pt,-137.31pt) {3.0e-03};
\node[anchor=south east,inner sep=0,text=black] at (336.59pt,-137.20pt) {3.0e-03};
\node[anchor=south east,inner sep=0,text=black] at (336.40pt,-137.17pt) {3.0e-03};
\node[anchor=south east,inner sep=0,text=black] at (336.21pt,-137.20pt) {3.0e-03};
\node[anchor=south east,inner sep=0,text=black] at (336.05pt,-137.31pt) {3.0e-03};
\node[anchor=south east,inner sep=0,text=black] at (335.94pt,-137.48pt) {3.0e-03};
\node[anchor=south east,inner sep=0,text=black] at (335.90pt,-137.67pt) {3.0e-03};
\node[anchor=south east,inner sep=0,text=black] at (335.94pt,-137.86pt) {3.0e-03};
\node[anchor=south east,inner sep=0,text=black] at (336.05pt,-138.02pt) {3.0e-03};
\node[anchor=south east,inner sep=0,text=black] at (336.21pt,-138.13pt) {3.0e-03};
\node[anchor=south east,inner sep=0,text=black] at (336.40pt,-138.17pt) {3.0e-03};
\node[anchor=south east,inner sep=0,text=black] at (336.59pt,-138.13pt) {3.0e-03};
\node[anchor=south east,inner sep=0,text=black] at (336.75pt,-138.02pt) {3.0e-03};
\node[anchor=south east,inner sep=0,text=black] at (336.86pt,-137.86pt) {3.0e-03};
\node[anchor=south east,inner sep=0,text=white] at (336.40pt,-137.67pt) {3.0e-03};
\node[anchor=north west,inner sep=0] at (342.40pt,0pt) {\includegraphics[width=167.80pt,height=83.90pt]{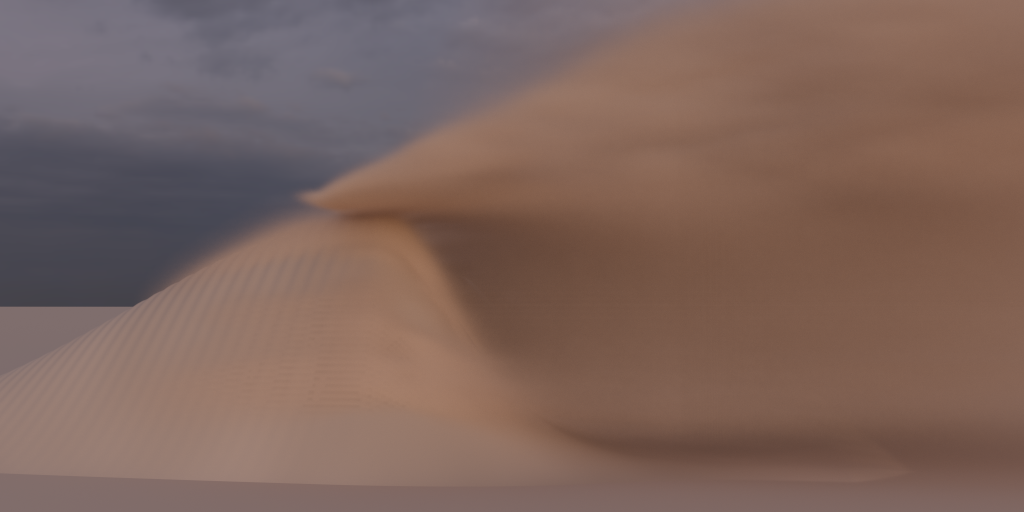}};
\draw[teaserorange,line width=1.2pt] (407.40pt,-31.08pt) rectangle (430.78pt,-54.46pt);
\node[anchor=north west,inner sep=0,text=black] at (346.40pt,-2.20pt) {Dune storm, 10 min};
\node[anchor=north west,inner sep=0,text=black] at (346.36pt,-2.01pt) {Dune storm, 10 min};
\node[anchor=north west,inner sep=0,text=black] at (346.25pt,-1.85pt) {Dune storm, 10 min};
\node[anchor=north west,inner sep=0,text=black] at (346.09pt,-1.74pt) {Dune storm, 10 min};
\node[anchor=north west,inner sep=0,text=black] at (345.90pt,-1.70pt) {Dune storm, 10 min};
\node[anchor=north west,inner sep=0,text=black] at (345.71pt,-1.74pt) {Dune storm, 10 min};
\node[anchor=north west,inner sep=0,text=black] at (345.55pt,-1.85pt) {Dune storm, 10 min};
\node[anchor=north west,inner sep=0,text=black] at (345.44pt,-2.01pt) {Dune storm, 10 min};
\node[anchor=north west,inner sep=0,text=black] at (345.40pt,-2.20pt) {Dune storm, 10 min};
\node[anchor=north west,inner sep=0,text=black] at (345.44pt,-2.39pt) {Dune storm, 10 min};
\node[anchor=north west,inner sep=0,text=black] at (345.55pt,-2.55pt) {Dune storm, 10 min};
\node[anchor=north west,inner sep=0,text=black] at (345.71pt,-2.66pt) {Dune storm, 10 min};
\node[anchor=north west,inner sep=0,text=black] at (345.90pt,-2.70pt) {Dune storm, 10 min};
\node[anchor=north west,inner sep=0,text=black] at (346.09pt,-2.66pt) {Dune storm, 10 min};
\node[anchor=north west,inner sep=0,text=black] at (346.25pt,-2.55pt) {Dune storm, 10 min};
\node[anchor=north west,inner sep=0,text=black] at (346.36pt,-2.39pt) {Dune storm, 10 min};
\node[anchor=north west,inner sep=0,text=white] at (345.90pt,-2.20pt) {Dune storm, 10 min};
\node[anchor=north west,inner sep=0] at (342.40pt,-85.80pt) {\includegraphics[width=54.67pt,height=54.67pt]{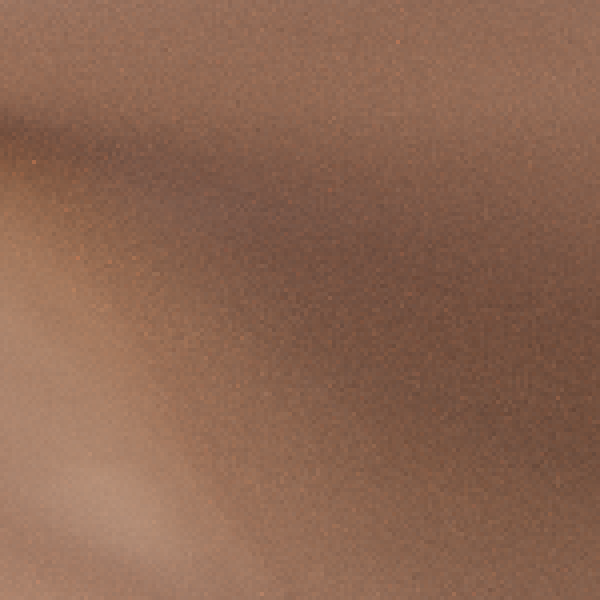}};
\draw[teaserorange,line width=1.2pt] (343.00pt,-86.40pt) rectangle (396.47pt,-139.87pt);
\node[anchor=north east,inner sep=0,text=black] at (395.17pt,-88.20pt) {Huang};
\node[anchor=north east,inner sep=0,text=black] at (395.13pt,-88.01pt) {Huang};
\node[anchor=north east,inner sep=0,text=black] at (395.02pt,-87.85pt) {Huang};
\node[anchor=north east,inner sep=0,text=black] at (394.86pt,-87.74pt) {Huang};
\node[anchor=north east,inner sep=0,text=black] at (394.67pt,-87.70pt) {Huang};
\node[anchor=north east,inner sep=0,text=black] at (394.48pt,-87.74pt) {Huang};
\node[anchor=north east,inner sep=0,text=black] at (394.31pt,-87.85pt) {Huang};
\node[anchor=north east,inner sep=0,text=black] at (394.20pt,-88.01pt) {Huang};
\node[anchor=north east,inner sep=0,text=black] at (394.17pt,-88.20pt) {Huang};
\node[anchor=north east,inner sep=0,text=black] at (394.20pt,-88.39pt) {Huang};
\node[anchor=north east,inner sep=0,text=black] at (394.31pt,-88.55pt) {Huang};
\node[anchor=north east,inner sep=0,text=black] at (394.48pt,-88.66pt) {Huang};
\node[anchor=north east,inner sep=0,text=black] at (394.67pt,-88.70pt) {Huang};
\node[anchor=north east,inner sep=0,text=black] at (394.86pt,-88.66pt) {Huang};
\node[anchor=north east,inner sep=0,text=black] at (395.02pt,-88.55pt) {Huang};
\node[anchor=north east,inner sep=0,text=black] at (395.13pt,-88.39pt) {Huang};
\node[anchor=north east,inner sep=0,text=white] at (394.67pt,-88.20pt) {Huang};
\node[anchor=south east,inner sep=0,text=black] at (394.97pt,-137.67pt) {6.4e-02};
\node[anchor=south east,inner sep=0,text=black] at (394.93pt,-137.48pt) {6.4e-02};
\node[anchor=south east,inner sep=0,text=black] at (394.82pt,-137.31pt) {6.4e-02};
\node[anchor=south east,inner sep=0,text=black] at (394.66pt,-137.20pt) {6.4e-02};
\node[anchor=south east,inner sep=0,text=black] at (394.47pt,-137.17pt) {6.4e-02};
\node[anchor=south east,inner sep=0,text=black] at (394.28pt,-137.20pt) {6.4e-02};
\node[anchor=south east,inner sep=0,text=black] at (394.11pt,-137.31pt) {6.4e-02};
\node[anchor=south east,inner sep=0,text=black] at (394.00pt,-137.48pt) {6.4e-02};
\node[anchor=south east,inner sep=0,text=black] at (393.97pt,-137.67pt) {6.4e-02};
\node[anchor=south east,inner sep=0,text=black] at (394.00pt,-137.86pt) {6.4e-02};
\node[anchor=south east,inner sep=0,text=black] at (394.11pt,-138.02pt) {6.4e-02};
\node[anchor=south east,inner sep=0,text=black] at (394.28pt,-138.13pt) {6.4e-02};
\node[anchor=south east,inner sep=0,text=black] at (394.47pt,-138.17pt) {6.4e-02};
\node[anchor=south east,inner sep=0,text=black] at (394.66pt,-138.13pt) {6.4e-02};
\node[anchor=south east,inner sep=0,text=black] at (394.82pt,-138.02pt) {6.4e-02};
\node[anchor=south east,inner sep=0,text=black] at (394.93pt,-137.86pt) {6.4e-02};
\node[anchor=south east,inner sep=0,text=white] at (394.47pt,-137.67pt) {6.4e-02};
\node[anchor=north west,inner sep=0] at (398.97pt,-85.80pt) {\includegraphics[width=54.67pt,height=54.67pt]{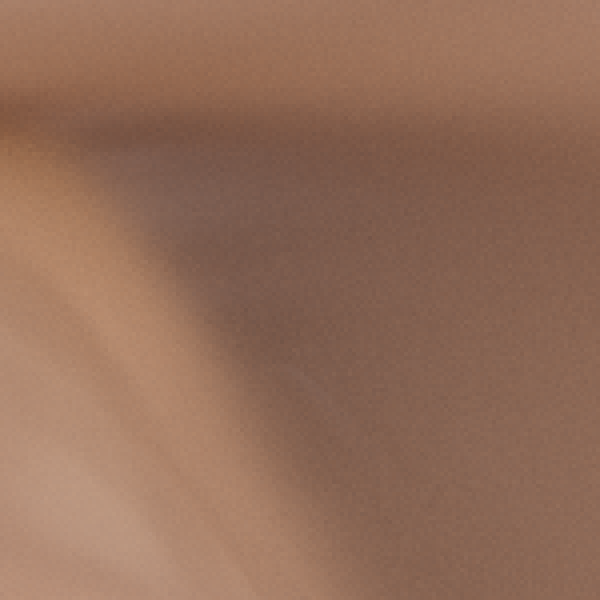}};
\draw[teaserorange,line width=1.2pt] (399.57pt,-86.40pt) rectangle (453.03pt,-139.87pt);
\node[anchor=north east,inner sep=0,text=black] at (451.73pt,-88.20pt) {Chen};
\node[anchor=north east,inner sep=0,text=black] at (451.70pt,-88.01pt) {Chen};
\node[anchor=north east,inner sep=0,text=black] at (451.59pt,-87.85pt) {Chen};
\node[anchor=north east,inner sep=0,text=black] at (451.42pt,-87.74pt) {Chen};
\node[anchor=north east,inner sep=0,text=black] at (451.23pt,-87.70pt) {Chen};
\node[anchor=north east,inner sep=0,text=black] at (451.04pt,-87.74pt) {Chen};
\node[anchor=north east,inner sep=0,text=black] at (450.88pt,-87.85pt) {Chen};
\node[anchor=north east,inner sep=0,text=black] at (450.77pt,-88.01pt) {Chen};
\node[anchor=north east,inner sep=0,text=black] at (450.73pt,-88.20pt) {Chen};
\node[anchor=north east,inner sep=0,text=black] at (450.77pt,-88.39pt) {Chen};
\node[anchor=north east,inner sep=0,text=black] at (450.88pt,-88.55pt) {Chen};
\node[anchor=north east,inner sep=0,text=black] at (451.04pt,-88.66pt) {Chen};
\node[anchor=north east,inner sep=0,text=black] at (451.23pt,-88.70pt) {Chen};
\node[anchor=north east,inner sep=0,text=black] at (451.42pt,-88.66pt) {Chen};
\node[anchor=north east,inner sep=0,text=black] at (451.59pt,-88.55pt) {Chen};
\node[anchor=north east,inner sep=0,text=black] at (451.70pt,-88.39pt) {Chen};
\node[anchor=north east,inner sep=0,text=white] at (451.23pt,-88.20pt) {Chen};
\node[anchor=south east,inner sep=0,text=black] at (451.53pt,-137.67pt) {1.1e-02};
\node[anchor=south east,inner sep=0,text=black] at (451.50pt,-137.48pt) {1.1e-02};
\node[anchor=south east,inner sep=0,text=black] at (451.39pt,-137.31pt) {1.1e-02};
\node[anchor=south east,inner sep=0,text=black] at (451.22pt,-137.20pt) {1.1e-02};
\node[anchor=south east,inner sep=0,text=black] at (451.03pt,-137.17pt) {1.1e-02};
\node[anchor=south east,inner sep=0,text=black] at (450.84pt,-137.20pt) {1.1e-02};
\node[anchor=south east,inner sep=0,text=black] at (450.68pt,-137.31pt) {1.1e-02};
\node[anchor=south east,inner sep=0,text=black] at (450.57pt,-137.48pt) {1.1e-02};
\node[anchor=south east,inner sep=0,text=black] at (450.53pt,-137.67pt) {1.1e-02};
\node[anchor=south east,inner sep=0,text=black] at (450.57pt,-137.86pt) {1.1e-02};
\node[anchor=south east,inner sep=0,text=black] at (450.68pt,-138.02pt) {1.1e-02};
\node[anchor=south east,inner sep=0,text=black] at (450.84pt,-138.13pt) {1.1e-02};
\node[anchor=south east,inner sep=0,text=black] at (451.03pt,-138.17pt) {1.1e-02};
\node[anchor=south east,inner sep=0,text=black] at (451.22pt,-138.13pt) {1.1e-02};
\node[anchor=south east,inner sep=0,text=black] at (451.39pt,-138.02pt) {1.1e-02};
\node[anchor=south east,inner sep=0,text=black] at (451.50pt,-137.86pt) {1.1e-02};
\node[anchor=south east,inner sep=0,text=white] at (451.03pt,-137.67pt) {1.1e-02};
\node[anchor=north west,inner sep=0] at (455.53pt,-85.80pt) {\includegraphics[width=54.67pt,height=54.67pt]{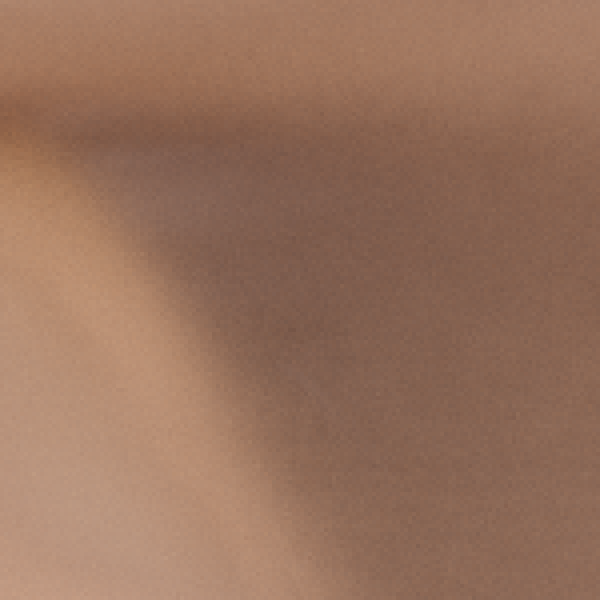}};
\draw[teaserorange,line width=1.2pt] (456.13pt,-86.40pt) rectangle (509.60pt,-139.87pt);
\node[anchor=north east,inner sep=0,text=black] at (508.30pt,-88.20pt) {ReCache};
\node[anchor=north east,inner sep=0,text=black] at (508.26pt,-88.01pt) {ReCache};
\node[anchor=north east,inner sep=0,text=black] at (508.15pt,-87.85pt) {ReCache};
\node[anchor=north east,inner sep=0,text=black] at (507.99pt,-87.74pt) {ReCache};
\node[anchor=north east,inner sep=0,text=black] at (507.80pt,-87.70pt) {ReCache};
\node[anchor=north east,inner sep=0,text=black] at (507.61pt,-87.74pt) {ReCache};
\node[anchor=north east,inner sep=0,text=black] at (507.45pt,-87.85pt) {ReCache};
\node[anchor=north east,inner sep=0,text=black] at (507.34pt,-88.01pt) {ReCache};
\node[anchor=north east,inner sep=0,text=black] at (507.30pt,-88.20pt) {ReCache};
\node[anchor=north east,inner sep=0,text=black] at (507.34pt,-88.39pt) {ReCache};
\node[anchor=north east,inner sep=0,text=black] at (507.45pt,-88.55pt) {ReCache};
\node[anchor=north east,inner sep=0,text=black] at (507.61pt,-88.66pt) {ReCache};
\node[anchor=north east,inner sep=0,text=black] at (507.80pt,-88.70pt) {ReCache};
\node[anchor=north east,inner sep=0,text=black] at (507.99pt,-88.66pt) {ReCache};
\node[anchor=north east,inner sep=0,text=black] at (508.15pt,-88.55pt) {ReCache};
\node[anchor=north east,inner sep=0,text=black] at (508.26pt,-88.39pt) {ReCache};
\node[anchor=north east,inner sep=0,text=white] at (507.80pt,-88.20pt) {ReCache};
\node[anchor=south east,inner sep=0,text=black] at (508.10pt,-137.67pt) {1.8e-03};
\node[anchor=south east,inner sep=0,text=black] at (508.06pt,-137.48pt) {1.8e-03};
\node[anchor=south east,inner sep=0,text=black] at (507.95pt,-137.31pt) {1.8e-03};
\node[anchor=south east,inner sep=0,text=black] at (507.79pt,-137.20pt) {1.8e-03};
\node[anchor=south east,inner sep=0,text=black] at (507.60pt,-137.17pt) {1.8e-03};
\node[anchor=south east,inner sep=0,text=black] at (507.41pt,-137.20pt) {1.8e-03};
\node[anchor=south east,inner sep=0,text=black] at (507.25pt,-137.31pt) {1.8e-03};
\node[anchor=south east,inner sep=0,text=black] at (507.14pt,-137.48pt) {1.8e-03};
\node[anchor=south east,inner sep=0,text=black] at (507.10pt,-137.67pt) {1.8e-03};
\node[anchor=south east,inner sep=0,text=black] at (507.14pt,-137.86pt) {1.8e-03};
\node[anchor=south east,inner sep=0,text=black] at (507.25pt,-138.02pt) {1.8e-03};
\node[anchor=south east,inner sep=0,text=black] at (507.41pt,-138.13pt) {1.8e-03};
\node[anchor=south east,inner sep=0,text=black] at (507.60pt,-138.17pt) {1.8e-03};
\node[anchor=south east,inner sep=0,text=black] at (507.79pt,-138.13pt) {1.8e-03};
\node[anchor=south east,inner sep=0,text=black] at (507.95pt,-138.02pt) {1.8e-03};
\node[anchor=south east,inner sep=0,text=black] at (508.06pt,-137.86pt) {1.8e-03};
\node[anchor=south east,inner sep=0,text=white] at (507.60pt,-137.67pt) {1.8e-03};
\end{tikzpicture}

%% file: gen/fig_share.tex
\begin{tikzpicture}[x=1pt,y=1pt]
\node[anchor=south,inner sep=0,text={rgb,255:red,20;green,20;blue,20},font=\sffamily\fontsize{7.5}{9.0}\selectfont] at (60.38pt,1.50pt) {independent per path};
\node[anchor=south,inner sep=0,text={rgb,255:red,20;green,20;blue,20},font=\sffamily\fontsize{7.5}{9.0}\selectfont] at (182.72pt,1.50pt) {shared per sample (ReCache)};
\node[anchor=north west,inner sep=0] at (0.00pt,0.00pt) {\includegraphics[width=120.75pt,height=60.38pt]{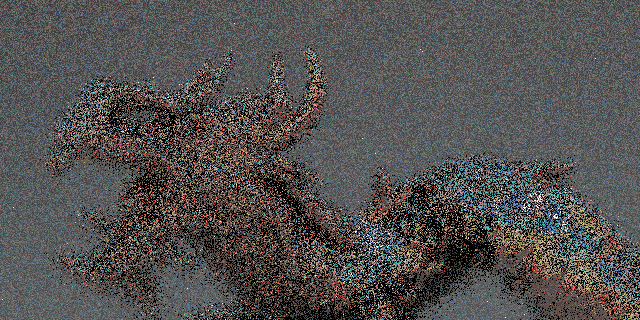}};
\node[anchor=north west,inner sep=0,text={rgb,255:red,0;green,0;blue,0},opacity=0.5,font=\sffamily\fontsize{6.8}{8.2}\selectfont] at (2.35pt,-2.00pt) {1 spp};
\node[anchor=north west,inner sep=0,text={rgb,255:red,0;green,0;blue,0},opacity=0.5,font=\sffamily\fontsize{6.8}{8.2}\selectfont] at (2.32pt,-1.87pt) {1 spp};
\node[anchor=north west,inner sep=0,text={rgb,255:red,0;green,0;blue,0},opacity=0.5,font=\sffamily\fontsize{6.8}{8.2}\selectfont] at (2.25pt,-1.75pt) {1 spp};
\node[anchor=north west,inner sep=0,text={rgb,255:red,0;green,0;blue,0},opacity=0.5,font=\sffamily\fontsize{6.8}{8.2}\selectfont] at (2.13pt,-1.68pt) {1 spp};
\node[anchor=north west,inner sep=0,text={rgb,255:red,0;green,0;blue,0},opacity=0.5,font=\sffamily\fontsize{6.8}{8.2}\selectfont] at (2.00pt,-1.65pt) {1 spp};
\node[anchor=north west,inner sep=0,text={rgb,255:red,0;green,0;blue,0},opacity=0.5,font=\sffamily\fontsize{6.8}{8.2}\selectfont] at (1.87pt,-1.68pt) {1 spp};
\node[anchor=north west,inner sep=0,text={rgb,255:red,0;green,0;blue,0},opacity=0.5,font=\sffamily\fontsize{6.8}{8.2}\selectfont] at (1.75pt,-1.75pt) {1 spp};
\node[anchor=north west,inner sep=0,text={rgb,255:red,0;green,0;blue,0},opacity=0.5,font=\sffamily\fontsize{6.8}{8.2}\selectfont] at (1.68pt,-1.87pt) {1 spp};
\node[anchor=north west,inner sep=0,text={rgb,255:red,0;green,0;blue,0},opacity=0.5,font=\sffamily\fontsize{6.8}{8.2}\selectfont] at (1.65pt,-2.00pt) {1 spp};
\node[anchor=north west,inner sep=0,text={rgb,255:red,0;green,0;blue,0},opacity=0.5,font=\sffamily\fontsize{6.8}{8.2}\selectfont] at (1.68pt,-2.13pt) {1 spp};
\node[anchor=north west,inner sep=0,text={rgb,255:red,0;green,0;blue,0},opacity=0.5,font=\sffamily\fontsize{6.8}{8.2}\selectfont] at (1.75pt,-2.25pt) {1 spp};
\node[anchor=north west,inner sep=0,text={rgb,255:red,0;green,0;blue,0},opacity=0.5,font=\sffamily\fontsize{6.8}{8.2}\selectfont] at (1.87pt,-2.32pt) {1 spp};
\node[anchor=north west,inner sep=0,text={rgb,255:red,0;green,0;blue,0},opacity=0.5,font=\sffamily\fontsize{6.8}{8.2}\selectfont] at (2.00pt,-2.35pt) {1 spp};
\node[anchor=north west,inner sep=0,text={rgb,255:red,0;green,0;blue,0},opacity=0.5,font=\sffamily\fontsize{6.8}{8.2}\selectfont] at (2.13pt,-2.32pt) {1 spp};
\node[anchor=north west,inner sep=0,text={rgb,255:red,0;green,0;blue,0},opacity=0.5,font=\sffamily\fontsize{6.8}{8.2}\selectfont] at (2.25pt,-2.25pt) {1 spp};
\node[anchor=north west,inner sep=0,text={rgb,255:red,0;green,0;blue,0},opacity=0.5,font=\sffamily\fontsize{6.8}{8.2}\selectfont] at (2.32pt,-2.13pt) {1 spp};
\node[anchor=north west,inner sep=0,text=white,font=\sffamily\fontsize{6.8}{8.2}\selectfont] at (2.00pt,-2.00pt) {1 spp};
\node[anchor=south east,inner sep=0,text={rgb,255:red,0;green,0;blue,0},opacity=0.5,font=\sffamily\fontsize{6.8}{8.2}\selectfont] at (119.10pt,-58.38pt) {relMSE 0.790};
\node[anchor=south east,inner sep=0,text={rgb,255:red,0;green,0;blue,0},opacity=0.5,font=\sffamily\fontsize{6.8}{8.2}\selectfont] at (119.07pt,-58.24pt) {relMSE 0.790};
\node[anchor=south east,inner sep=0,text={rgb,255:red,0;green,0;blue,0},opacity=0.5,font=\sffamily\fontsize{6.8}{8.2}\selectfont] at (119.00pt,-58.13pt) {relMSE 0.790};
\node[anchor=south east,inner sep=0,text={rgb,255:red,0;green,0;blue,0},opacity=0.5,font=\sffamily\fontsize{6.8}{8.2}\selectfont] at (118.88pt,-58.05pt) {relMSE 0.790};
\node[anchor=south east,inner sep=0,text={rgb,255:red,0;green,0;blue,0},opacity=0.5,font=\sffamily\fontsize{6.8}{8.2}\selectfont] at (118.75pt,-58.02pt) {relMSE 0.790};
\node[anchor=south east,inner sep=0,text={rgb,255:red,0;green,0;blue,0},opacity=0.5,font=\sffamily\fontsize{6.8}{8.2}\selectfont] at (118.62pt,-58.05pt) {relMSE 0.790};
\node[anchor=south east,inner sep=0,text={rgb,255:red,0;green,0;blue,0},opacity=0.5,font=\sffamily\fontsize{6.8}{8.2}\selectfont] at (118.50pt,-58.13pt) {relMSE 0.790};
\node[anchor=south east,inner sep=0,text={rgb,255:red,0;green,0;blue,0},opacity=0.5,font=\sffamily\fontsize{6.8}{8.2}\selectfont] at (118.43pt,-58.24pt) {relMSE 0.790};
\node[anchor=south east,inner sep=0,text={rgb,255:red,0;green,0;blue,0},opacity=0.5,font=\sffamily\fontsize{6.8}{8.2}\selectfont] at (118.40pt,-58.38pt) {relMSE 0.790};
\node[anchor=south east,inner sep=0,text={rgb,255:red,0;green,0;blue,0},opacity=0.5,font=\sffamily\fontsize{6.8}{8.2}\selectfont] at (118.43pt,-58.51pt) {relMSE 0.790};
\node[anchor=south east,inner sep=0,text={rgb,255:red,0;green,0;blue,0},opacity=0.5,font=\sffamily\fontsize{6.8}{8.2}\selectfont] at (118.50pt,-58.62pt) {relMSE 0.790};
\node[anchor=south east,inner sep=0,text={rgb,255:red,0;green,0;blue,0},opacity=0.5,font=\sffamily\fontsize{6.8}{8.2}\selectfont] at (118.62pt,-58.70pt) {relMSE 0.790};
\node[anchor=south east,inner sep=0,text={rgb,255:red,0;green,0;blue,0},opacity=0.5,font=\sffamily\fontsize{6.8}{8.2}\selectfont] at (118.75pt,-58.73pt) {relMSE 0.790};
\node[anchor=south east,inner sep=0,text={rgb,255:red,0;green,0;blue,0},opacity=0.5,font=\sffamily\fontsize{6.8}{8.2}\selectfont] at (118.88pt,-58.70pt) {relMSE 0.790};
\node[anchor=south east,inner sep=0,text={rgb,255:red,0;green,0;blue,0},opacity=0.5,font=\sffamily\fontsize{6.8}{8.2}\selectfont] at (119.00pt,-58.62pt) {relMSE 0.790};
\node[anchor=south east,inner sep=0,text={rgb,255:red,0;green,0;blue,0},opacity=0.5,font=\sffamily\fontsize{6.8}{8.2}\selectfont] at (119.07pt,-58.51pt) {relMSE 0.790};
\node[anchor=south east,inner sep=0,text=white,font=\sffamily\fontsize{6.8}{8.2}\selectfont] at (118.75pt,-58.38pt) {relMSE 0.790};
\node[anchor=north west,inner sep=0] at (122.35pt,0.00pt) {\includegraphics[width=120.75pt,height=60.38pt]{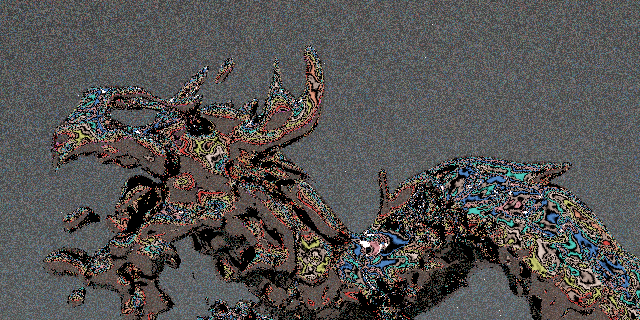}};
\node[anchor=north west,inner sep=0,text={rgb,255:red,0;green,0;blue,0},opacity=0.5,font=\sffamily\fontsize{6.8}{8.2}\selectfont] at (124.70pt,-2.00pt) {1 spp};
\node[anchor=north west,inner sep=0,text={rgb,255:red,0;green,0;blue,0},opacity=0.5,font=\sffamily\fontsize{6.8}{8.2}\selectfont] at (124.67pt,-1.87pt) {1 spp};
\node[anchor=north west,inner sep=0,text={rgb,255:red,0;green,0;blue,0},opacity=0.5,font=\sffamily\fontsize{6.8}{8.2}\selectfont] at (124.60pt,-1.75pt) {1 spp};
\node[anchor=north west,inner sep=0,text={rgb,255:red,0;green,0;blue,0},opacity=0.5,font=\sffamily\fontsize{6.8}{8.2}\selectfont] at (124.48pt,-1.68pt) {1 spp};
\node[anchor=north west,inner sep=0,text={rgb,255:red,0;green,0;blue,0},opacity=0.5,font=\sffamily\fontsize{6.8}{8.2}\selectfont] at (124.35pt,-1.65pt) {1 spp};
\node[anchor=north west,inner sep=0,text={rgb,255:red,0;green,0;blue,0},opacity=0.5,font=\sffamily\fontsize{6.8}{8.2}\selectfont] at (124.22pt,-1.68pt) {1 spp};
\node[anchor=north west,inner sep=0,text={rgb,255:red,0;green,0;blue,0},opacity=0.5,font=\sffamily\fontsize{6.8}{8.2}\selectfont] at (124.10pt,-1.75pt) {1 spp};
\node[anchor=north west,inner sep=0,text={rgb,255:red,0;green,0;blue,0},opacity=0.5,font=\sffamily\fontsize{6.8}{8.2}\selectfont] at (124.03pt,-1.87pt) {1 spp};
\node[anchor=north west,inner sep=0,text={rgb,255:red,0;green,0;blue,0},opacity=0.5,font=\sffamily\fontsize{6.8}{8.2}\selectfont] at (124.00pt,-2.00pt) {1 spp};
\node[anchor=north west,inner sep=0,text={rgb,255:red,0;green,0;blue,0},opacity=0.5,font=\sffamily\fontsize{6.8}{8.2}\selectfont] at (124.03pt,-2.13pt) {1 spp};
\node[anchor=north west,inner sep=0,text={rgb,255:red,0;green,0;blue,0},opacity=0.5,font=\sffamily\fontsize{6.8}{8.2}\selectfont] at (124.10pt,-2.25pt) {1 spp};
\node[anchor=north west,inner sep=0,text={rgb,255:red,0;green,0;blue,0},opacity=0.5,font=\sffamily\fontsize{6.8}{8.2}\selectfont] at (124.22pt,-2.32pt) {1 spp};
\node[anchor=north west,inner sep=0,text={rgb,255:red,0;green,0;blue,0},opacity=0.5,font=\sffamily\fontsize{6.8}{8.2}\selectfont] at (124.35pt,-2.35pt) {1 spp};
\node[anchor=north west,inner sep=0,text={rgb,255:red,0;green,0;blue,0},opacity=0.5,font=\sffamily\fontsize{6.8}{8.2}\selectfont] at (124.48pt,-2.32pt) {1 spp};
\node[anchor=north west,inner sep=0,text={rgb,255:red,0;green,0;blue,0},opacity=0.5,font=\sffamily\fontsize{6.8}{8.2}\selectfont] at (124.60pt,-2.25pt) {1 spp};
\node[anchor=north west,inner sep=0,text={rgb,255:red,0;green,0;blue,0},opacity=0.5,font=\sffamily\fontsize{6.8}{8.2}\selectfont] at (124.67pt,-2.13pt) {1 spp};
\node[anchor=north west,inner sep=0,text=white,font=\sffamily\fontsize{6.8}{8.2}\selectfont] at (124.35pt,-2.00pt) {1 spp};
\node[anchor=south east,inner sep=0,text={rgb,255:red,0;green,0;blue,0},opacity=0.5,font=\sffamily\fontsize{6.8}{8.2}\selectfont] at (241.45pt,-58.38pt) {relMSE 0.776};
\node[anchor=south east,inner sep=0,text={rgb,255:red,0;green,0;blue,0},opacity=0.5,font=\sffamily\fontsize{6.8}{8.2}\selectfont] at (241.42pt,-58.24pt) {relMSE 0.776};
\node[anchor=south east,inner sep=0,text={rgb,255:red,0;green,0;blue,0},opacity=0.5,font=\sffamily\fontsize{6.8}{8.2}\selectfont] at (241.35pt,-58.13pt) {relMSE 0.776};
\node[anchor=south east,inner sep=0,text={rgb,255:red,0;green,0;blue,0},opacity=0.5,font=\sffamily\fontsize{6.8}{8.2}\selectfont] at (241.23pt,-58.05pt) {relMSE 0.776};
\node[anchor=south east,inner sep=0,text={rgb,255:red,0;green,0;blue,0},opacity=0.5,font=\sffamily\fontsize{6.8}{8.2}\selectfont] at (241.10pt,-58.02pt) {relMSE 0.776};
\node[anchor=south east,inner sep=0,text={rgb,255:red,0;green,0;blue,0},opacity=0.5,font=\sffamily\fontsize{6.8}{8.2}\selectfont] at (240.97pt,-58.05pt) {relMSE 0.776};
\node[anchor=south east,inner sep=0,text={rgb,255:red,0;green,0;blue,0},opacity=0.5,font=\sffamily\fontsize{6.8}{8.2}\selectfont] at (240.85pt,-58.13pt) {relMSE 0.776};
\node[anchor=south east,inner sep=0,text={rgb,255:red,0;green,0;blue,0},opacity=0.5,font=\sffamily\fontsize{6.8}{8.2}\selectfont] at (240.78pt,-58.24pt) {relMSE 0.776};
\node[anchor=south east,inner sep=0,text={rgb,255:red,0;green,0;blue,0},opacity=0.5,font=\sffamily\fontsize{6.8}{8.2}\selectfont] at (240.75pt,-58.38pt) {relMSE 0.776};
\node[anchor=south east,inner sep=0,text={rgb,255:red,0;green,0;blue,0},opacity=0.5,font=\sffamily\fontsize{6.8}{8.2}\selectfont] at (240.78pt,-58.51pt) {relMSE 0.776};
\node[anchor=south east,inner sep=0,text={rgb,255:red,0;green,0;blue,0},opacity=0.5,font=\sffamily\fontsize{6.8}{8.2}\selectfont] at (240.85pt,-58.62pt) {relMSE 0.776};
\node[anchor=south east,inner sep=0,text={rgb,255:red,0;green,0;blue,0},opacity=0.5,font=\sffamily\fontsize{6.8}{8.2}\selectfont] at (240.97pt,-58.70pt) {relMSE 0.776};
\node[anchor=south east,inner sep=0,text={rgb,255:red,0;green,0;blue,0},opacity=0.5,font=\sffamily\fontsize{6.8}{8.2}\selectfont] at (241.10pt,-58.73pt) {relMSE 0.776};
\node[anchor=south east,inner sep=0,text={rgb,255:red,0;green,0;blue,0},opacity=0.5,font=\sffamily\fontsize{6.8}{8.2}\selectfont] at (241.23pt,-58.70pt) {relMSE 0.776};
\node[anchor=south east,inner sep=0,text={rgb,255:red,0;green,0;blue,0},opacity=0.5,font=\sffamily\fontsize{6.8}{8.2}\selectfont] at (241.35pt,-58.62pt) {relMSE 0.776};
\node[anchor=south east,inner sep=0,text={rgb,255:red,0;green,0;blue,0},opacity=0.5,font=\sffamily\fontsize{6.8}{8.2}\selectfont] at (241.42pt,-58.51pt) {relMSE 0.776};
\node[anchor=south east,inner sep=0,text=white,font=\sffamily\fontsize{6.8}{8.2}\selectfont] at (241.10pt,-58.38pt) {relMSE 0.776};
\node[anchor=north west,inner sep=0] at (0.00pt,-61.98pt) {\includegraphics[width=120.75pt,height=60.38pt]{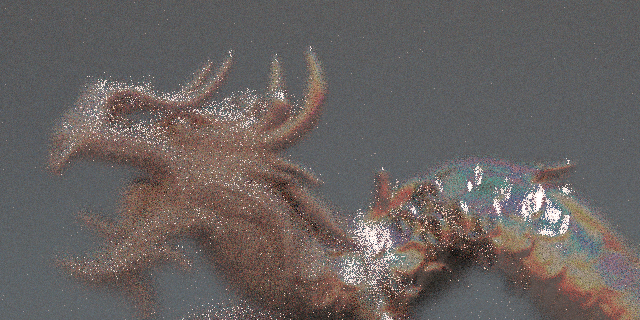}};
\node[anchor=north west,inner sep=0,text={rgb,255:red,0;green,0;blue,0},opacity=0.5,font=\sffamily\fontsize{6.8}{8.2}\selectfont] at (2.35pt,-63.98pt) {16 spp};
\node[anchor=north west,inner sep=0,text={rgb,255:red,0;green,0;blue,0},opacity=0.5,font=\sffamily\fontsize{6.8}{8.2}\selectfont] at (2.32pt,-63.84pt) {16 spp};
\node[anchor=north west,inner sep=0,text={rgb,255:red,0;green,0;blue,0},opacity=0.5,font=\sffamily\fontsize{6.8}{8.2}\selectfont] at (2.25pt,-63.73pt) {16 spp};
\node[anchor=north west,inner sep=0,text={rgb,255:red,0;green,0;blue,0},opacity=0.5,font=\sffamily\fontsize{6.8}{8.2}\selectfont] at (2.13pt,-63.65pt) {16 spp};
\node[anchor=north west,inner sep=0,text={rgb,255:red,0;green,0;blue,0},opacity=0.5,font=\sffamily\fontsize{6.8}{8.2}\selectfont] at (2.00pt,-63.62pt) {16 spp};
\node[anchor=north west,inner sep=0,text={rgb,255:red,0;green,0;blue,0},opacity=0.5,font=\sffamily\fontsize{6.8}{8.2}\selectfont] at (1.87pt,-63.65pt) {16 spp};
\node[anchor=north west,inner sep=0,text={rgb,255:red,0;green,0;blue,0},opacity=0.5,font=\sffamily\fontsize{6.8}{8.2}\selectfont] at (1.75pt,-63.73pt) {16 spp};
\node[anchor=north west,inner sep=0,text={rgb,255:red,0;green,0;blue,0},opacity=0.5,font=\sffamily\fontsize{6.8}{8.2}\selectfont] at (1.68pt,-63.84pt) {16 spp};
\node[anchor=north west,inner sep=0,text={rgb,255:red,0;green,0;blue,0},opacity=0.5,font=\sffamily\fontsize{6.8}{8.2}\selectfont] at (1.65pt,-63.98pt) {16 spp};
\node[anchor=north west,inner sep=0,text={rgb,255:red,0;green,0;blue,0},opacity=0.5,font=\sffamily\fontsize{6.8}{8.2}\selectfont] at (1.68pt,-64.11pt) {16 spp};
\node[anchor=north west,inner sep=0,text={rgb,255:red,0;green,0;blue,0},opacity=0.5,font=\sffamily\fontsize{6.8}{8.2}\selectfont] at (1.75pt,-64.22pt) {16 spp};
\node[anchor=north west,inner sep=0,text={rgb,255:red,0;green,0;blue,0},opacity=0.5,font=\sffamily\fontsize{6.8}{8.2}\selectfont] at (1.87pt,-64.30pt) {16 spp};
\node[anchor=north west,inner sep=0,text={rgb,255:red,0;green,0;blue,0},opacity=0.5,font=\sffamily\fontsize{6.8}{8.2}\selectfont] at (2.00pt,-64.33pt) {16 spp};
\node[anchor=north west,inner sep=0,text={rgb,255:red,0;green,0;blue,0},opacity=0.5,font=\sffamily\fontsize{6.8}{8.2}\selectfont] at (2.13pt,-64.30pt) {16 spp};
\node[anchor=north west,inner sep=0,text={rgb,255:red,0;green,0;blue,0},opacity=0.5,font=\sffamily\fontsize{6.8}{8.2}\selectfont] at (2.25pt,-64.22pt) {16 spp};
\node[anchor=north west,inner sep=0,text={rgb,255:red,0;green,0;blue,0},opacity=0.5,font=\sffamily\fontsize{6.8}{8.2}\selectfont] at (2.32pt,-64.11pt) {16 spp};
\node[anchor=north west,inner sep=0,text=white,font=\sffamily\fontsize{6.8}{8.2}\selectfont] at (2.00pt,-63.98pt) {16 spp};
\node[anchor=south east,inner sep=0,text={rgb,255:red,0;green,0;blue,0},opacity=0.5,font=\sffamily\fontsize{6.8}{8.2}\selectfont] at (119.10pt,-120.35pt) {relMSE 0.348};
\node[anchor=south east,inner sep=0,text={rgb,255:red,0;green,0;blue,0},opacity=0.5,font=\sffamily\fontsize{6.8}{8.2}\selectfont] at (119.07pt,-120.22pt) {relMSE 0.348};
\node[anchor=south east,inner sep=0,text={rgb,255:red,0;green,0;blue,0},opacity=0.5,font=\sffamily\fontsize{6.8}{8.2}\selectfont] at (119.00pt,-120.10pt) {relMSE 0.348};
\node[anchor=south east,inner sep=0,text={rgb,255:red,0;green,0;blue,0},opacity=0.5,font=\sffamily\fontsize{6.8}{8.2}\selectfont] at (118.88pt,-120.03pt) {relMSE 0.348};
\node[anchor=south east,inner sep=0,text={rgb,255:red,0;green,0;blue,0},opacity=0.5,font=\sffamily\fontsize{6.8}{8.2}\selectfont] at (118.75pt,-120.00pt) {relMSE 0.348};
\node[anchor=south east,inner sep=0,text={rgb,255:red,0;green,0;blue,0},opacity=0.5,font=\sffamily\fontsize{6.8}{8.2}\selectfont] at (118.62pt,-120.03pt) {relMSE 0.348};
\node[anchor=south east,inner sep=0,text={rgb,255:red,0;green,0;blue,0},opacity=0.5,font=\sffamily\fontsize{6.8}{8.2}\selectfont] at (118.50pt,-120.10pt) {relMSE 0.348};
\node[anchor=south east,inner sep=0,text={rgb,255:red,0;green,0;blue,0},opacity=0.5,font=\sffamily\fontsize{6.8}{8.2}\selectfont] at (118.43pt,-120.22pt) {relMSE 0.348};
\node[anchor=south east,inner sep=0,text={rgb,255:red,0;green,0;blue,0},opacity=0.5,font=\sffamily\fontsize{6.8}{8.2}\selectfont] at (118.40pt,-120.35pt) {relMSE 0.348};
\node[anchor=south east,inner sep=0,text={rgb,255:red,0;green,0;blue,0},opacity=0.5,font=\sffamily\fontsize{6.8}{8.2}\selectfont] at (118.43pt,-120.48pt) {relMSE 0.348};
\node[anchor=south east,inner sep=0,text={rgb,255:red,0;green,0;blue,0},opacity=0.5,font=\sffamily\fontsize{6.8}{8.2}\selectfont] at (118.50pt,-120.60pt) {relMSE 0.348};
\node[anchor=south east,inner sep=0,text={rgb,255:red,0;green,0;blue,0},opacity=0.5,font=\sffamily\fontsize{6.8}{8.2}\selectfont] at (118.62pt,-120.67pt) {relMSE 0.348};
\node[anchor=south east,inner sep=0,text={rgb,255:red,0;green,0;blue,0},opacity=0.5,font=\sffamily\fontsize{6.8}{8.2}\selectfont] at (118.75pt,-120.70pt) {relMSE 0.348};
\node[anchor=south east,inner sep=0,text={rgb,255:red,0;green,0;blue,0},opacity=0.5,font=\sffamily\fontsize{6.8}{8.2}\selectfont] at (118.88pt,-120.67pt) {relMSE 0.348};
\node[anchor=south east,inner sep=0,text={rgb,255:red,0;green,0;blue,0},opacity=0.5,font=\sffamily\fontsize{6.8}{8.2}\selectfont] at (119.00pt,-120.60pt) {relMSE 0.348};
\node[anchor=south east,inner sep=0,text={rgb,255:red,0;green,0;blue,0},opacity=0.5,font=\sffamily\fontsize{6.8}{8.2}\selectfont] at (119.07pt,-120.48pt) {relMSE 0.348};
\node[anchor=south east,inner sep=0,text=white,font=\sffamily\fontsize{6.8}{8.2}\selectfont] at (118.75pt,-120.35pt) {relMSE 0.348};
\node[anchor=north west,inner sep=0] at (122.35pt,-61.98pt) {\includegraphics[width=120.75pt,height=60.38pt]{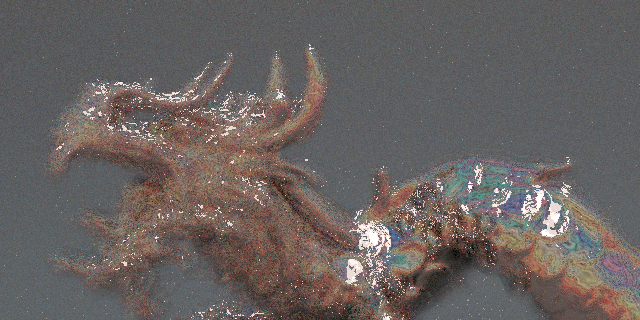}};
\node[anchor=north west,inner sep=0,text={rgb,255:red,0;green,0;blue,0},opacity=0.5,font=\sffamily\fontsize{6.8}{8.2}\selectfont] at (124.70pt,-63.98pt) {16 spp};
\node[anchor=north west,inner sep=0,text={rgb,255:red,0;green,0;blue,0},opacity=0.5,font=\sffamily\fontsize{6.8}{8.2}\selectfont] at (124.67pt,-63.84pt) {16 spp};
\node[anchor=north west,inner sep=0,text={rgb,255:red,0;green,0;blue,0},opacity=0.5,font=\sffamily\fontsize{6.8}{8.2}\selectfont] at (124.60pt,-63.73pt) {16 spp};
\node[anchor=north west,inner sep=0,text={rgb,255:red,0;green,0;blue,0},opacity=0.5,font=\sffamily\fontsize{6.8}{8.2}\selectfont] at (124.48pt,-63.65pt) {16 spp};
\node[anchor=north west,inner sep=0,text={rgb,255:red,0;green,0;blue,0},opacity=0.5,font=\sffamily\fontsize{6.8}{8.2}\selectfont] at (124.35pt,-63.62pt) {16 spp};
\node[anchor=north west,inner sep=0,text={rgb,255:red,0;green,0;blue,0},opacity=0.5,font=\sffamily\fontsize{6.8}{8.2}\selectfont] at (124.22pt,-63.65pt) {16 spp};
\node[anchor=north west,inner sep=0,text={rgb,255:red,0;green,0;blue,0},opacity=0.5,font=\sffamily\fontsize{6.8}{8.2}\selectfont] at (124.10pt,-63.73pt) {16 spp};
\node[anchor=north west,inner sep=0,text={rgb,255:red,0;green,0;blue,0},opacity=0.5,font=\sffamily\fontsize{6.8}{8.2}\selectfont] at (124.03pt,-63.84pt) {16 spp};
\node[anchor=north west,inner sep=0,text={rgb,255:red,0;green,0;blue,0},opacity=0.5,font=\sffamily\fontsize{6.8}{8.2}\selectfont] at (124.00pt,-63.98pt) {16 spp};
\node[anchor=north west,inner sep=0,text={rgb,255:red,0;green,0;blue,0},opacity=0.5,font=\sffamily\fontsize{6.8}{8.2}\selectfont] at (124.03pt,-64.11pt) {16 spp};
\node[anchor=north west,inner sep=0,text={rgb,255:red,0;green,0;blue,0},opacity=0.5,font=\sffamily\fontsize{6.8}{8.2}\selectfont] at (124.10pt,-64.22pt) {16 spp};
\node[anchor=north west,inner sep=0,text={rgb,255:red,0;green,0;blue,0},opacity=0.5,font=\sffamily\fontsize{6.8}{8.2}\selectfont] at (124.22pt,-64.30pt) {16 spp};
\node[anchor=north west,inner sep=0,text={rgb,255:red,0;green,0;blue,0},opacity=0.5,font=\sffamily\fontsize{6.8}{8.2}\selectfont] at (124.35pt,-64.33pt) {16 spp};
\node[anchor=north west,inner sep=0,text={rgb,255:red,0;green,0;blue,0},opacity=0.5,font=\sffamily\fontsize{6.8}{8.2}\selectfont] at (124.48pt,-64.30pt) {16 spp};
\node[anchor=north west,inner sep=0,text={rgb,255:red,0;green,0;blue,0},opacity=0.5,font=\sffamily\fontsize{6.8}{8.2}\selectfont] at (124.60pt,-64.22pt) {16 spp};
\node[anchor=north west,inner sep=0,text={rgb,255:red,0;green,0;blue,0},opacity=0.5,font=\sffamily\fontsize{6.8}{8.2}\selectfont] at (124.67pt,-64.11pt) {16 spp};
\node[anchor=north west,inner sep=0,text=white,font=\sffamily\fontsize{6.8}{8.2}\selectfont] at (124.35pt,-63.98pt) {16 spp};
\node[anchor=south east,inner sep=0,text={rgb,255:red,0;green,0;blue,0},opacity=0.5,font=\sffamily\fontsize{6.8}{8.2}\selectfont] at (241.45pt,-120.35pt) {relMSE 0.307};
\node[anchor=south east,inner sep=0,text={rgb,255:red,0;green,0;blue,0},opacity=0.5,font=\sffamily\fontsize{6.8}{8.2}\selectfont] at (241.42pt,-120.22pt) {relMSE 0.307};
\node[anchor=south east,inner sep=0,text={rgb,255:red,0;green,0;blue,0},opacity=0.5,font=\sffamily\fontsize{6.8}{8.2}\selectfont] at (241.35pt,-120.10pt) {relMSE 0.307};
\node[anchor=south east,inner sep=0,text={rgb,255:red,0;green,0;blue,0},opacity=0.5,font=\sffamily\fontsize{6.8}{8.2}\selectfont] at (241.23pt,-120.03pt) {relMSE 0.307};
\node[anchor=south east,inner sep=0,text={rgb,255:red,0;green,0;blue,0},opacity=0.5,font=\sffamily\fontsize{6.8}{8.2}\selectfont] at (241.10pt,-120.00pt) {relMSE 0.307};
\node[anchor=south east,inner sep=0,text={rgb,255:red,0;green,0;blue,0},opacity=0.5,font=\sffamily\fontsize{6.8}{8.2}\selectfont] at (240.97pt,-120.03pt) {relMSE 0.307};
\node[anchor=south east,inner sep=0,text={rgb,255:red,0;green,0;blue,0},opacity=0.5,font=\sffamily\fontsize{6.8}{8.2}\selectfont] at (240.85pt,-120.10pt) {relMSE 0.307};
\node[anchor=south east,inner sep=0,text={rgb,255:red,0;green,0;blue,0},opacity=0.5,font=\sffamily\fontsize{6.8}{8.2}\selectfont] at (240.78pt,-120.22pt) {relMSE 0.307};
\node[anchor=south east,inner sep=0,text={rgb,255:red,0;green,0;blue,0},opacity=0.5,font=\sffamily\fontsize{6.8}{8.2}\selectfont] at (240.75pt,-120.35pt) {relMSE 0.307};
\node[anchor=south east,inner sep=0,text={rgb,255:red,0;green,0;blue,0},opacity=0.5,font=\sffamily\fontsize{6.8}{8.2}\selectfont] at (240.78pt,-120.48pt) {relMSE 0.307};
\node[anchor=south east,inner sep=0,text={rgb,255:red,0;green,0;blue,0},opacity=0.5,font=\sffamily\fontsize{6.8}{8.2}\selectfont] at (240.85pt,-120.60pt) {relMSE 0.307};
\node[anchor=south east,inner sep=0,text={rgb,255:red,0;green,0;blue,0},opacity=0.5,font=\sffamily\fontsize{6.8}{8.2}\selectfont] at (240.97pt,-120.67pt) {relMSE 0.307};
\node[anchor=south east,inner sep=0,text={rgb,255:red,0;green,0;blue,0},opacity=0.5,font=\sffamily\fontsize{6.8}{8.2}\selectfont] at (241.10pt,-120.70pt) {relMSE 0.307};
\node[anchor=south east,inner sep=0,text={rgb,255:red,0;green,0;blue,0},opacity=0.5,font=\sffamily\fontsize{6.8}{8.2}\selectfont] at (241.23pt,-120.67pt) {relMSE 0.307};
\node[anchor=south east,inner sep=0,text={rgb,255:red,0;green,0;blue,0},opacity=0.5,font=\sffamily\fontsize{6.8}{8.2}\selectfont] at (241.35pt,-120.60pt) {relMSE 0.307};
\node[anchor=south east,inner sep=0,text={rgb,255:red,0;green,0;blue,0},opacity=0.5,font=\sffamily\fontsize{6.8}{8.2}\selectfont] at (241.42pt,-120.48pt) {relMSE 0.307};
\node[anchor=south east,inner sep=0,text=white,font=\sffamily\fontsize{6.8}{8.2}\selectfont] at (241.10pt,-120.35pt) {relMSE 0.307};
\end{tikzpicture}

%% file: gen/tab_ablate.tex
\begin{table}[!htbp]
\caption{Ablation: each row removes one component of ReCache and keeps the others (30-s renderings). Top: relMSE of ReCache and the error of each variant relative to it (higher is worse); bottom: cost per sample in ms. Without sharing no cache can be built (March3D); without the mean/noise split the full field is cached on a uniform grid (ReCacheU). mem.: out of GPU memory.}
\label{tab:ablate}
\centering\footnotesize\setlength{\tabcolsep}{3.0pt}
\begin{tabular}{@{}lrrrrrr@{}}
\toprule
 & Dragon & Cloud & Statue & Buddha & Surf & Dusk \\
\midrule
ReCache relMSE & 1.2e-03 & 2.7e-05 & 6.7e-03 & 1.9e-04 & 1.1e-02 & 2.5e-03 \\
w/o sharing & 474 & 361 & 31.8 & 469 & 56.7 & 98.3 \\
w/o split & 4.2 & 91.8 & 36.1 & 3.6 & 1.3 & 0.8 \\
w/o adaptive & 1.3 & 1.4 & 2.6 & 1.8 & 1.5 & mem. \\
w/o skipping & 1.4 & 1.4 & 1.8 & 1.5 & 1.4 & 1.3 \\
w/o shared mem. & 1.0 & 1.0 & 1.0 & 1.3 & 1.2 & 1.3 \\
\midrule
ReCache, ms & 6.2 & 3.9 & 8.6 & 32.7 & 91.2 & 242 \\
w/o sharing, ms & 12{,}967 & 1{,}467 & 5{,}933 & 26{,}650 & 21{,}200 & 52{,}300 \\
w/o split, ms & 6.2 & 8.7 & 10.2 & 56.5 & 51.3 & 66.7 \\
w/o adaptive, ms & 7.2 & 4.1 & 10.2 & 59.3 & 134 & mem. \\
w/o skipping, ms & 9.0 & 5.9 & 16.3 & 50.8 & 126 & 319 \\
w/o shared mem., ms & 6.3 & 4.0 & 8.7 & 41.3 & 113 & 303 \\
\bottomrule
\end{tabular}
\end{table}

%% file: gen/tab_perf.tex
\begin{table}[!htbp]
\caption{Cost per sample in ms. Scenes of the GPIS papers (top) use two scattering events, the others four.}
\label{tab:cost}
\centering\footnotesize\setlength{\tabcolsep}{3.2pt}
\begin{tabular}{@{}lrrrrrr@{}}
\toprule
Scene & ReCache & ReC.U & Chen & Zhou & Seyb & Macro \\
\midrule
Knob & 3.3 & 2.9 & 10.3 & 148 & 63.1 & 12.4 \\
Dragon & 6.2 & 6.3 & 24.6 & 258 & 2{,}063 & 12.9 \\
Cloud & 3.9 & 8.6 & 27.7 & 159 & 1{,}159 & 4.7 \\
Statue & 8.6 & 10.2 & 75.9 & 479 & 2{,}661 & 39.8 \\
\midrule
Buddha & 32.8 & 56.2 & 36.8 & 1{,}195 & 2{,}552 & 41.4 \\
Surf & 91.1 & 51.4 & 104 & 2{,}090 & 8{,}353 & 40.5 \\
Storm & 430 & 117 & 291 & 7{,}224 & 15{,}212 & 182 \\
Dusk & 241 & 66.7 & 180 & 4{,}389 & 16{,}862 & 180 \\
Windward & 239 & 67.7 & 61.7 & 1{,}945 & 8{,}540 & 150 \\
\bottomrule
\end{tabular}
\end{table}
\begin{table}[!htbp]
\caption{Equal-time error after 120\,s: the relMSE of ReCache, and the relMSE of every other method relative to it (higher is worse; bold: the strongest published method).}
\label{tab:perf}
\centering\footnotesize\setlength{\tabcolsep}{3.2pt}
\begin{tabular}{@{}lrrrrrr@{}}
\toprule
Scene & ReCache & ReC.U & Chen & Zhou & Seyb & Macro \\
\midrule
Knob & 5.8e-06 & 44.7 & 32.7 & 53.1 & 5{,}503 & \textbf{27.0} \\
Dragon & 3.0e-04 & 13.6 & \textbf{15.4} & 76.5 & 648 & 25.7 \\
Cloud & 8.1e-06 & 288 & \textbf{35.4} & 764 & 2{,}153 & 882 \\
Statue & 1.6e-03 & 144 & 20.7 & 114 & 264 & \textbf{20.3} \\
\midrule
Buddha & 5.0e-05 & 8.5 & \textbf{53.3} & 346 & 157 & 102 \\
Surf & 2.8e-03 & 3.1 & \textbf{5.1} & 32.8 & 69.2 & 8.4 \\
Storm & 3.6e-03 & 1.0 & \textbf{1.4} & 17.4 & 40.6 & 8.3 \\
Dusk & 6.3e-04 & 2.5 & \textbf{6.5} & 22.0 & 159 & 18.6 \\
Windward & 1.0e-03 & 2.2 & \textbf{1.8} & 10.9 & 65.9 & 5.2 \\
\bottomrule
\end{tabular}
\end{table}

%% file: gen/tab_valid.tex
\begin{table}[!htbp]
\caption{Validation of the GPU ports against the CPU code of the authors in Tungsten. Ratio of image means GPU\,/\,CPU after firefly clamping, for the current ten-minute renders (March3D: the cluster references). Function-space (Seyb, Renewal+) and weight-space (WS, Global model) references at full resolution, Chen (1D) at half and 3D Global at one eighth resolution. The function-space, weight-space and Global 3D media are the reference models; the 1D model of Chen et al. is shown for its own port. Dashes: not compared, since the competitor ports render other models than the Global references and March3D serves only as the reference of the cache.}
\label{tab:valid}
\centering\footnotesize
\setlength{\tabcolsep}{2.5pt}
\begin{tabular}{llrrrrrrr}
\toprule
Scene & CPU model & Chen & Seyb & Zhou & Macro & ReCacheU & ReCache & March3D \\
\midrule
Dragon & Chen (1D) & 1.021 & 1.031 & 1.033 & 1.033 & 1.030 & 1.029 & -- \\
Dragon & Seyb (R+) & 0.996 & 1.003 & 1.005 & 1.005 & 1.002 & 1.001 & -- \\
Dragon & 3D Global & -- & -- & -- & -- & 1.017 & 1.018 & 1.005 \\
Cloud & Chen (1D) & 1.012 & 1.009 & 1.024 & 1.027 & 1.021 & 1.012 & -- \\
Cloud & Seyb (R+) & 0.998 & 0.996 & 1.010 & 1.013 & 1.008 & 0.998 & -- \\
Cloud & 3D Global & -- & -- & -- & -- & 1.016 & 1.006 & 1.000 \\
Knob & Seyb (R+) & 0.992 & 0.980 & 0.994 & 0.994 & 0.995 & 0.994 & -- \\
Knob & Global (WS) & -- & -- & -- & -- & 1.013 & 1.012 & 1.011 \\
Knob & 3D Global & -- & -- & -- & -- & 1.014 & 1.013 & 1.012 \\
\bottomrule
\end{tabular}
\end{table}

%% file: gen/fig_eq_0.tex
\definecolor{eqorange}{rgb}{1.0,0.43137,0.0}\definecolor{eqgreen}{rgb}{0.0,0.78432,0.39217}
\begin{tikzpicture}[x=1pt,y=1pt]
\node[anchor=south,inner sep=0,text={rgb,255:red,20;green,20;blue,20},font=\sffamily\fontsize{6.95}{8}\selectfont] at (62.73pt,1.0pt) {Reference};
\node[anchor=south,inner sep=0,text={rgb,255:red,20;green,20;blue,20},font=\sffamily\fontsize{6.95}{8}\selectfont] at (190.97pt,1.0pt) {[Huang et al.]};
\node[anchor=south,inner sep=0,text={rgb,255:red,20;green,20;blue,20},font=\sffamily\fontsize{6.95}{8}\selectfont] at (319.23pt,1.0pt) {[Chen et al.]};
\node[anchor=south,inner sep=0,text={rgb,255:red,20;green,20;blue,20},font=\sffamily\fontsize{6.95}{8}\selectfont] at (447.48pt,1.0pt) {ReCache};
\node[anchor=north west,inner sep=0] at (0.00pt,0.00pt) {\includegraphics[width=125.45pt,height=73.83pt]{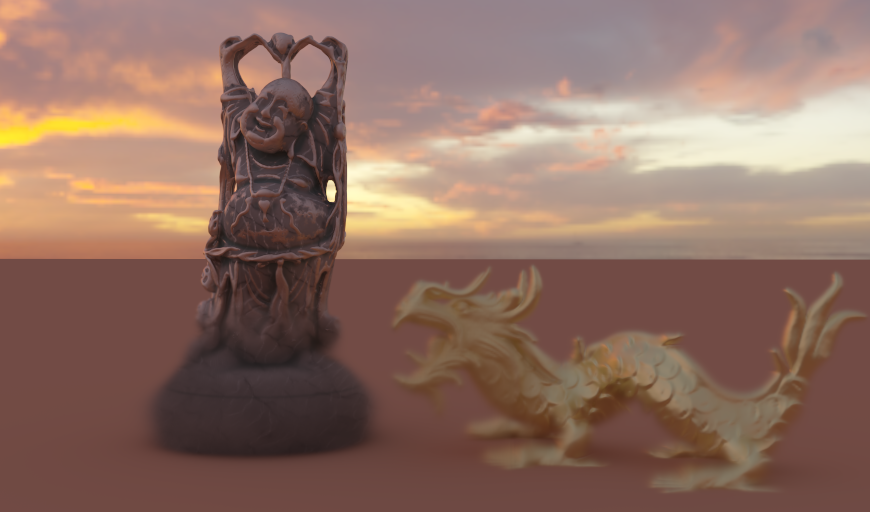}};
\draw[eqorange,line width=0.5pt] (32.44pt,-19.47pt) rectangle (43.98pt,-31.00pt);
\draw[eqgreen,line width=0.5pt] (28.84pt,-43.69pt) rectangle (40.37pt,-55.22pt);
\node[anchor=north west,inner sep=0,text=white,font=\sffamily\fontsize{6.5}{7}\selectfont] at (1.70pt,-0.30pt) {relMSE};
\node[anchor=south west,inner sep=0,text=white,font=\sffamily\fontsize{6.5}{7}\selectfont] at (1.70pt,-72.62pt) {Error reduction};
\node[anchor=south west,inner sep=0,text=white,font=\sffamily\fontsize{6.95}{7}\selectfont] at (1.70pt,-65.33pt) {Buddha, 10 s};
\node[anchor=north west,inner sep=0] at (0.00pt,-74.53pt) {\includegraphics[width=62.02pt,height=62.02pt]{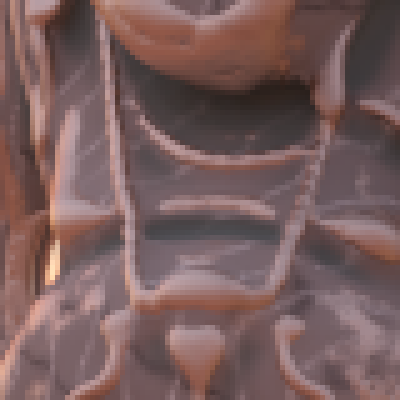}};
\draw[eqorange,line width=0.79pt] (0.40pt,-74.93pt) rectangle (61.62pt,-136.15pt);
\node[anchor=north west,inner sep=0] at (63.42pt,-74.53pt) {\includegraphics[width=62.02pt,height=62.02pt]{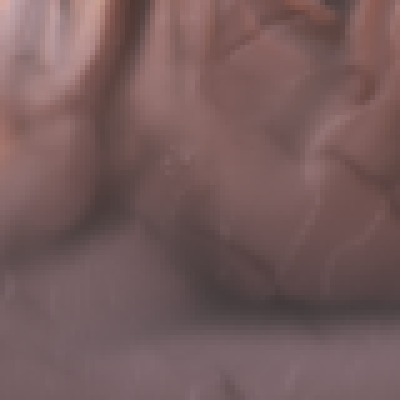}};
\draw[eqgreen,line width=0.79pt] (63.82pt,-74.93pt) rectangle (125.05pt,-136.15pt);
\node[anchor=north west,inner sep=0] at (128.25pt,0.00pt) {\includegraphics[width=125.45pt,height=73.83pt]{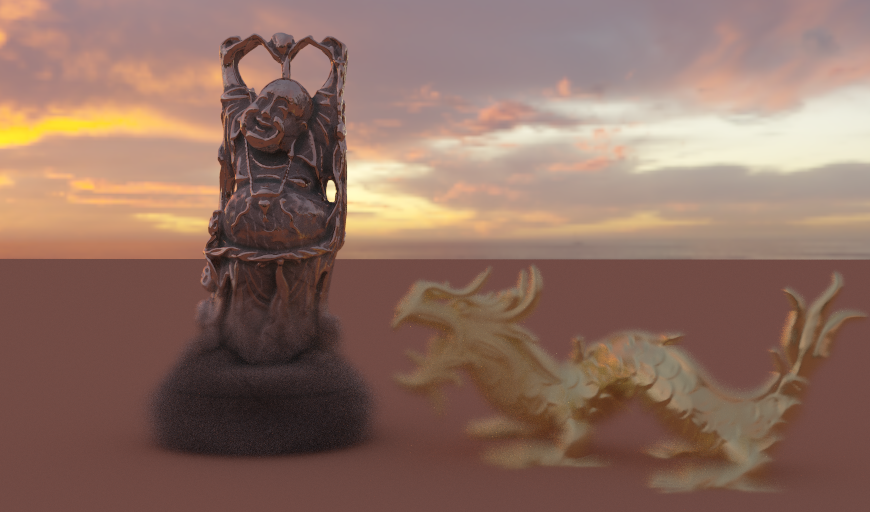}};
\draw[eqorange,line width=0.5pt] (160.69pt,-19.47pt) rectangle (172.23pt,-31.00pt);
\draw[eqgreen,line width=0.5pt] (157.09pt,-43.69pt) rectangle (168.62pt,-55.22pt);
\node[anchor=north west,inner sep=0,text=white,font=\sffamily\fontsize{6.5}{7}\selectfont] at (129.95pt,-0.30pt) {0.007};
\node[anchor=north east,inner sep=0,text=white,font=\sffamily\fontsize{6.5}{7}\selectfont] at (252.00pt,-0.30pt) {241 spp};
\node[anchor=south west,inner sep=0,text=white,font=\sffamily\fontsize{6.5}{7}\selectfont] at (129.95pt,-72.62pt) {$\times$1.0};
\node[anchor=north west,inner sep=0] at (128.25pt,-74.53pt) {\includegraphics[width=62.02pt,height=62.02pt]{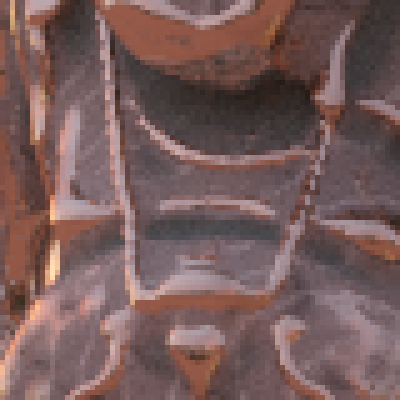}};
\draw[eqorange,line width=0.79pt] (128.65pt,-74.93pt) rectangle (189.88pt,-136.15pt);
\node[anchor=north west,inner sep=0,text=white,font=\sffamily\fontsize{6.5}{7}\selectfont] at (129.95pt,-74.83pt) {0.029};
\node[anchor=south west,inner sep=0,text=white,font=\sffamily\fontsize{6.5}{7}\selectfont] at (129.95pt,-135.35pt) {$\times$1.0};
\node[anchor=north west,inner sep=0] at (191.68pt,-74.53pt) {\includegraphics[width=62.02pt,height=62.02pt]{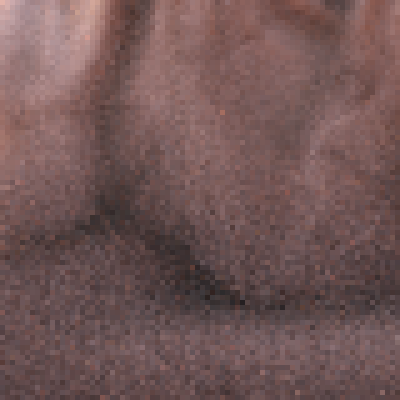}};
\draw[eqgreen,line width=0.79pt] (192.08pt,-74.93pt) rectangle (253.30pt,-136.15pt);
\node[anchor=north west,inner sep=0,text=white,font=\sffamily\fontsize{6.5}{7}\selectfont] at (193.38pt,-74.83pt) {0.029};
\node[anchor=south west,inner sep=0,text=white,font=\sffamily\fontsize{6.5}{7}\selectfont] at (193.38pt,-135.35pt) {$\times$1.0};
\node[anchor=north west,inner sep=0] at (256.50pt,0.00pt) {\includegraphics[width=125.45pt,height=73.83pt]{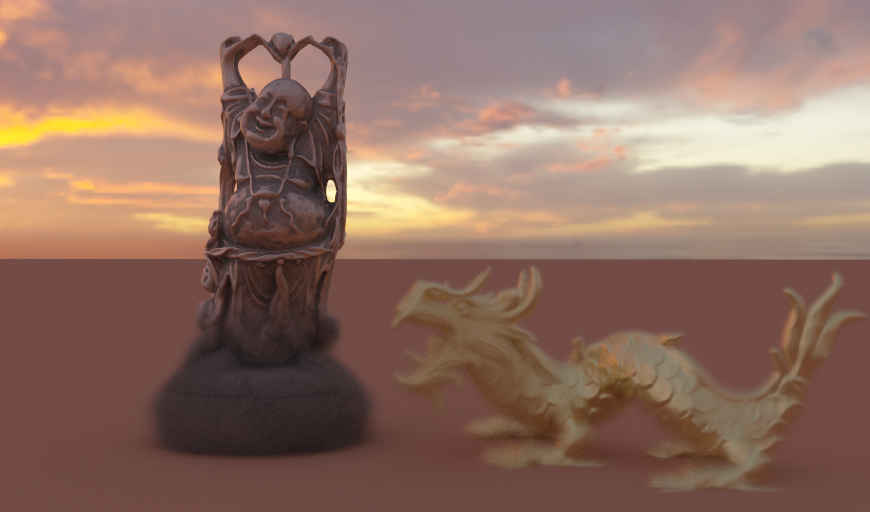}};
\draw[eqorange,line width=0.5pt] (288.94pt,-19.47pt) rectangle (300.48pt,-31.00pt);
\draw[eqgreen,line width=0.5pt] (285.34pt,-43.69pt) rectangle (296.87pt,-55.22pt);
\node[anchor=north west,inner sep=0,text=white,font=\sffamily\fontsize{6.5}{7}\selectfont] at (258.20pt,-0.30pt) {0.004};
\node[anchor=north east,inner sep=0,text=white,font=\sffamily\fontsize{6.5}{7}\selectfont] at (380.25pt,-0.30pt) {273 spp};
\node[anchor=south west,inner sep=0,text=white,font=\sffamily\fontsize{6.5}{7}\selectfont] at (258.20pt,-72.62pt) {$\times$1.9};
\node[anchor=north west,inner sep=0] at (256.50pt,-74.53pt) {\includegraphics[width=62.02pt,height=62.02pt]{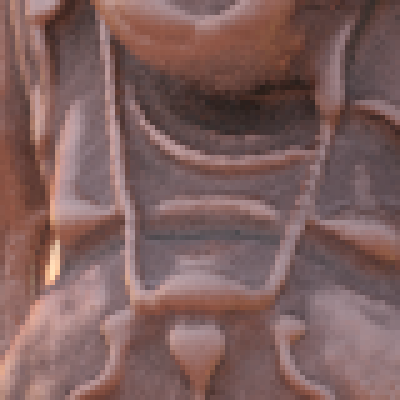}};
\draw[eqorange,line width=0.79pt] (256.90pt,-74.93pt) rectangle (318.12pt,-136.15pt);
\node[anchor=north west,inner sep=0,text=white,font=\sffamily\fontsize{6.5}{7}\selectfont] at (258.20pt,-74.83pt) {0.051};
\node[anchor=south west,inner sep=0,text=white,font=\sffamily\fontsize{6.5}{7}\selectfont] at (258.20pt,-135.35pt) {$\times$0.6};
\node[anchor=north west,inner sep=0] at (319.93pt,-74.53pt) {\includegraphics[width=62.02pt,height=62.02pt]{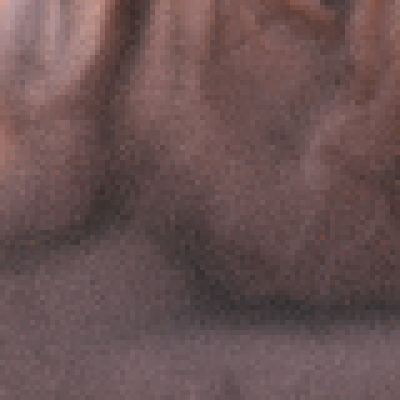}};
\draw[eqgreen,line width=0.79pt] (320.32pt,-74.93pt) rectangle (381.55pt,-136.15pt);
\node[anchor=north west,inner sep=0,text=white,font=\sffamily\fontsize{6.5}{7}\selectfont] at (321.62pt,-74.83pt) {0.025};
\node[anchor=south west,inner sep=0,text=white,font=\sffamily\fontsize{6.5}{7}\selectfont] at (321.62pt,-135.35pt) {$\times$1.2};
\node[anchor=north west,inner sep=0] at (384.75pt,0.00pt) {\includegraphics[width=125.45pt,height=73.83pt]{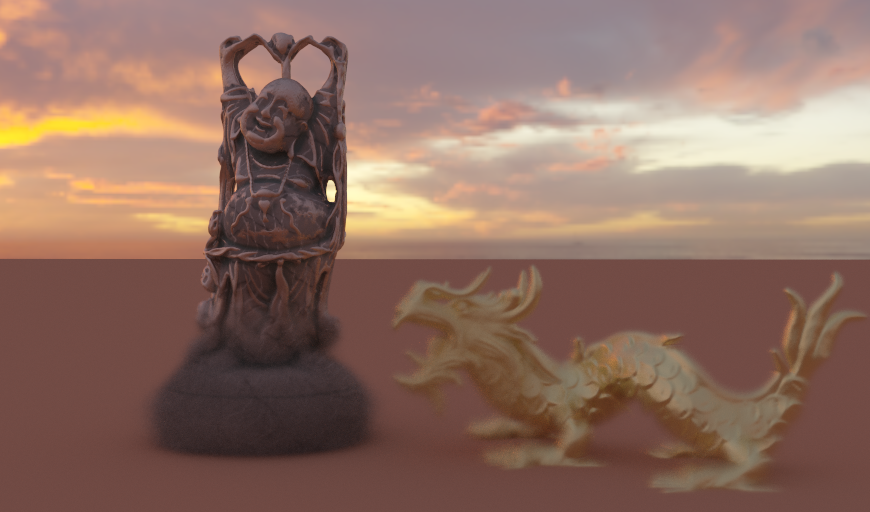}};
\draw[eqorange,line width=0.5pt] (417.19pt,-19.47pt) rectangle (428.73pt,-31.00pt);
\draw[eqgreen,line width=0.5pt] (413.59pt,-43.69pt) rectangle (425.12pt,-55.22pt);
\node[anchor=north west,inner sep=0,text=white,font=\sffamily\fontsize{6.5}{7}\selectfont] at (386.45pt,-0.30pt) {6.4e-04};
\node[anchor=north east,inner sep=0,text=white,font=\sffamily\fontsize{6.5}{7}\selectfont] at (508.50pt,-0.30pt) {310 spp};
\node[anchor=south west,inner sep=0,text=white,font=\sffamily\fontsize{6.5}{7}\selectfont] at (386.45pt,-72.62pt) {$\times$11.3};
\node[anchor=north west,inner sep=0] at (384.75pt,-74.53pt) {\includegraphics[width=62.02pt,height=62.02pt]{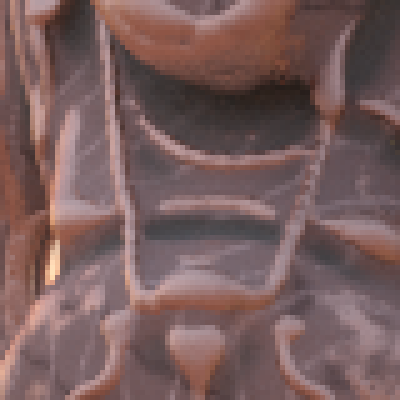}};
\draw[eqorange,line width=0.79pt] (385.15pt,-74.93pt) rectangle (446.38pt,-136.15pt);
\node[anchor=north west,inner sep=0,text=white,font=\sffamily\fontsize{6.5}{7}\selectfont] at (386.45pt,-74.83pt) {0.001};
\node[anchor=south west,inner sep=0,text=white,font=\sffamily\fontsize{6.5}{7}\selectfont] at (386.45pt,-135.35pt) {$\times$21.4};
\node[anchor=north west,inner sep=0] at (448.18pt,-74.53pt) {\includegraphics[width=62.02pt,height=62.02pt]{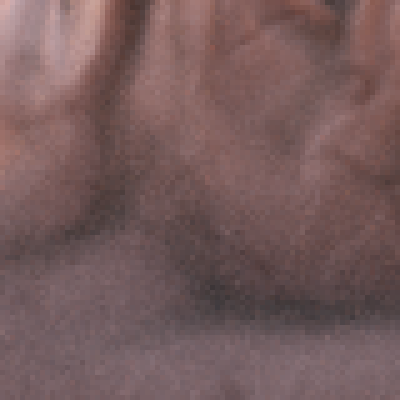}};
\draw[eqgreen,line width=0.79pt] (448.57pt,-74.93pt) rectangle (509.80pt,-136.15pt);
\node[anchor=north west,inner sep=0,text=white,font=\sffamily\fontsize{6.5}{7}\selectfont] at (449.88pt,-74.83pt) {0.003};
\node[anchor=south west,inner sep=0,text=white,font=\sffamily\fontsize{6.5}{7}\selectfont] at (449.88pt,-135.35pt) {$\times$10.9};
\node[anchor=north west,inner sep=0] at (0.00pt,-140.75pt) {\includegraphics[width=125.45pt,height=73.83pt]{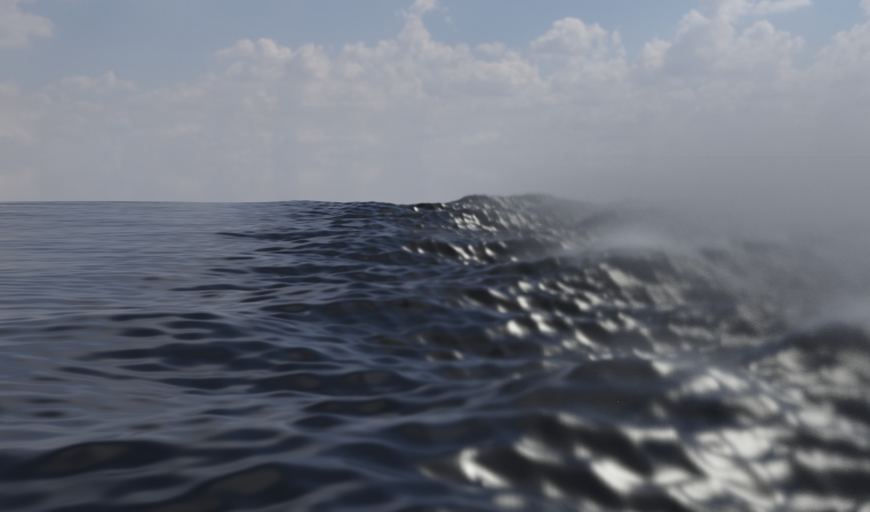}};
\draw[eqorange,line width=0.5pt] (104.64pt,-200.40pt) rectangle (116.18pt,-211.94pt);
\draw[eqgreen,line width=0.5pt] (75.47pt,-180.13pt) rectangle (87.01pt,-191.67pt);
\node[anchor=north west,inner sep=0,text=white,font=\sffamily\fontsize{6.5}{7}\selectfont] at (1.70pt,-141.05pt) {relMSE};
\node[anchor=south west,inner sep=0,text=white,font=\sffamily\fontsize{6.5}{7}\selectfont] at (1.70pt,-213.38pt) {Error reduction};
\node[anchor=south west,inner sep=0,text=white,font=\sffamily\fontsize{6.95}{7}\selectfont] at (1.70pt,-206.07pt) {Surf, 10 min};
\node[anchor=north west,inner sep=0] at (0.00pt,-215.27pt) {\includegraphics[width=62.02pt,height=62.02pt]{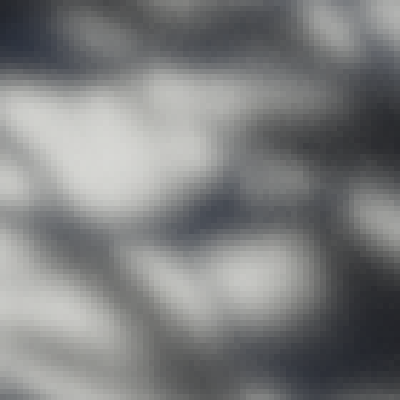}};
\draw[eqorange,line width=0.79pt] (0.40pt,-215.67pt) rectangle (61.62pt,-276.90pt);
\node[anchor=north west,inner sep=0] at (63.42pt,-215.27pt) {\includegraphics[width=62.02pt,height=62.02pt]{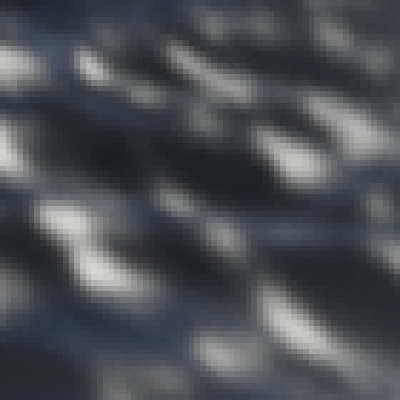}};
\draw[eqgreen,line width=0.79pt] (63.82pt,-215.67pt) rectangle (125.05pt,-276.90pt);
\node[anchor=north west,inner sep=0] at (128.25pt,-140.75pt) {\includegraphics[width=125.45pt,height=73.83pt]{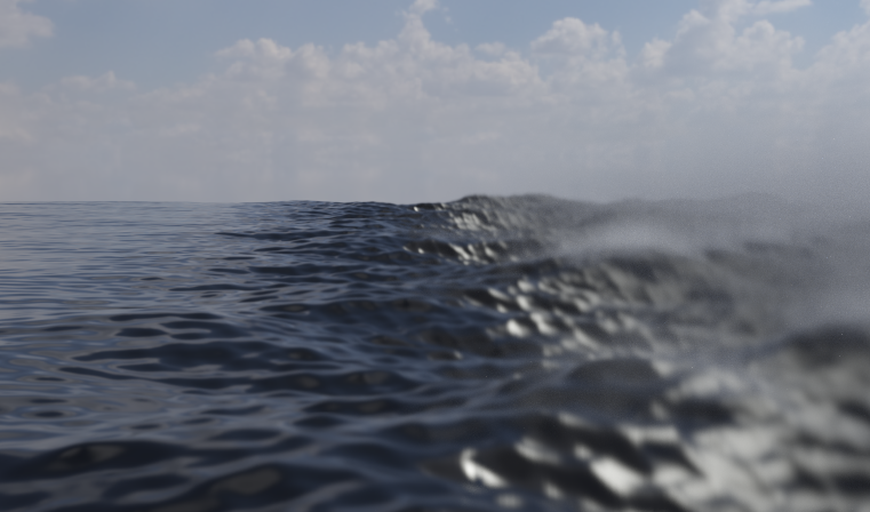}};
\draw[eqorange,line width=0.5pt] (232.89pt,-200.40pt) rectangle (244.43pt,-211.94pt);
\draw[eqgreen,line width=0.5pt] (203.72pt,-180.13pt) rectangle (215.26pt,-191.67pt);
\node[anchor=north west,inner sep=0,text=white,font=\sffamily\fontsize{6.5}{7}\selectfont] at (129.95pt,-141.05pt) {0.022};
\node[anchor=north east,inner sep=0,text=white,font=\sffamily\fontsize{6.5}{7}\selectfont] at (252.00pt,-141.05pt) {14{,}787 spp};
\node[anchor=south west,inner sep=0,text=white,font=\sffamily\fontsize{6.5}{7}\selectfont] at (129.95pt,-213.38pt) {$\times$1.0};
\node[anchor=north west,inner sep=0] at (128.25pt,-215.27pt) {\includegraphics[width=62.02pt,height=62.02pt]{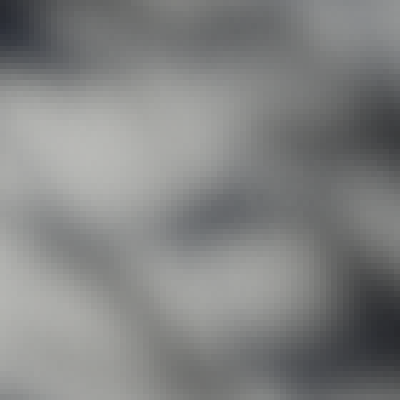}};
\draw[eqorange,line width=0.79pt] (128.65pt,-215.67pt) rectangle (189.88pt,-276.90pt);
\node[anchor=north west,inner sep=0,text=white,font=\sffamily\fontsize{6.5}{7}\selectfont] at (129.95pt,-215.57pt) {0.148};
\node[anchor=south west,inner sep=0,text=white,font=\sffamily\fontsize{6.5}{7}\selectfont] at (129.95pt,-276.10pt) {$\times$1.0};
\node[anchor=north west,inner sep=0] at (191.68pt,-215.27pt) {\includegraphics[width=62.02pt,height=62.02pt]{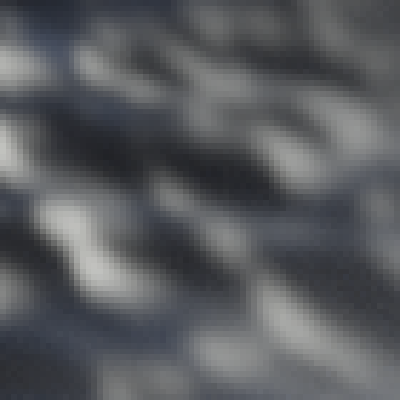}};
\draw[eqgreen,line width=0.79pt] (192.08pt,-215.67pt) rectangle (253.30pt,-276.90pt);
\node[anchor=north west,inner sep=0,text=white,font=\sffamily\fontsize{6.5}{7}\selectfont] at (193.38pt,-215.57pt) {0.104};
\node[anchor=south west,inner sep=0,text=white,font=\sffamily\fontsize{6.5}{7}\selectfont] at (193.38pt,-276.10pt) {$\times$1.0};
\node[anchor=north west,inner sep=0] at (256.50pt,-140.75pt) {\includegraphics[width=125.45pt,height=73.83pt]{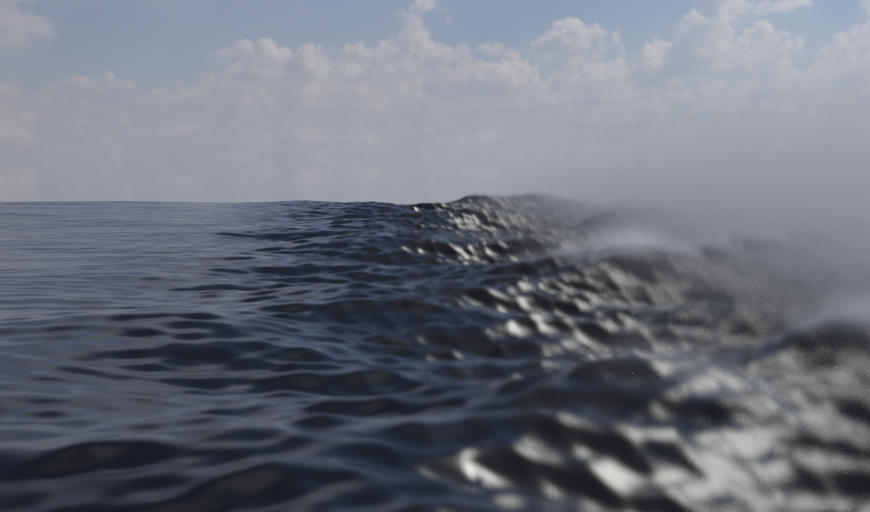}};
\draw[eqorange,line width=0.5pt] (361.14pt,-200.40pt) rectangle (372.68pt,-211.94pt);
\draw[eqgreen,line width=0.5pt] (331.97pt,-180.13pt) rectangle (343.51pt,-191.67pt);
\node[anchor=north west,inner sep=0,text=white,font=\sffamily\fontsize{6.5}{7}\selectfont] at (258.20pt,-141.05pt) {0.011};
\node[anchor=north east,inner sep=0,text=white,font=\sffamily\fontsize{6.5}{7}\selectfont] at (380.25pt,-141.05pt) {5{,}906 spp};
\node[anchor=south west,inner sep=0,text=white,font=\sffamily\fontsize{6.5}{7}\selectfont] at (258.20pt,-213.38pt) {$\times$2.0};
\node[anchor=north west,inner sep=0] at (256.50pt,-215.27pt) {\includegraphics[width=62.02pt,height=62.02pt]{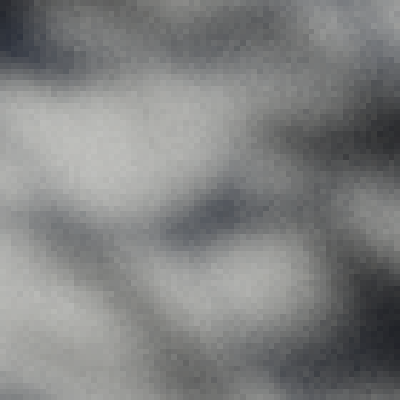}};
\draw[eqorange,line width=0.79pt] (256.90pt,-215.67pt) rectangle (318.12pt,-276.90pt);
\node[anchor=north west,inner sep=0,text=white,font=\sffamily\fontsize{6.5}{7}\selectfont] at (258.20pt,-215.57pt) {0.090};
\node[anchor=south west,inner sep=0,text=white,font=\sffamily\fontsize{6.5}{7}\selectfont] at (258.20pt,-276.10pt) {$\times$1.7};
\node[anchor=north west,inner sep=0] at (319.93pt,-215.27pt) {\includegraphics[width=62.02pt,height=62.02pt]{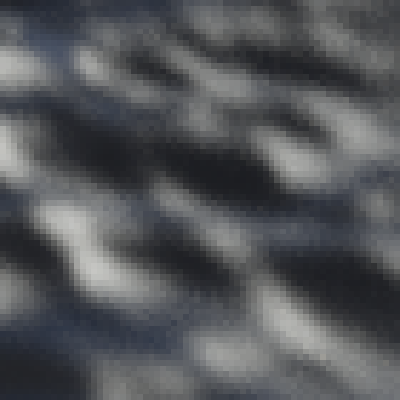}};
\draw[eqgreen,line width=0.79pt] (320.32pt,-215.67pt) rectangle (381.55pt,-276.90pt);
\node[anchor=north west,inner sep=0,text=white,font=\sffamily\fontsize{6.5}{7}\selectfont] at (321.62pt,-215.57pt) {0.061};
\node[anchor=south west,inner sep=0,text=white,font=\sffamily\fontsize{6.5}{7}\selectfont] at (321.62pt,-276.10pt) {$\times$1.7};
\node[anchor=north west,inner sep=0] at (384.75pt,-140.75pt) {\includegraphics[width=125.45pt,height=73.83pt]{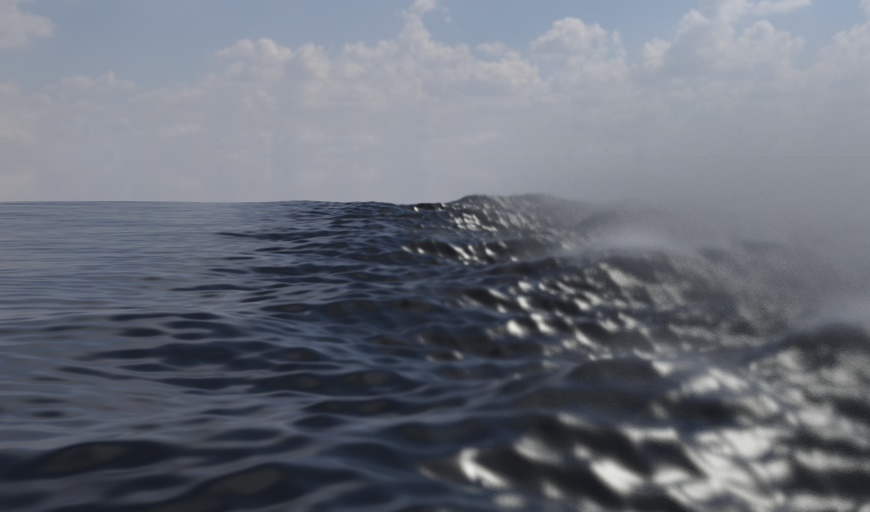}};
\draw[eqorange,line width=0.5pt] (489.39pt,-200.40pt) rectangle (500.93pt,-211.94pt);
\draw[eqgreen,line width=0.5pt] (460.22pt,-180.13pt) rectangle (471.76pt,-191.67pt);
\node[anchor=north west,inner sep=0,text=white,font=\sffamily\fontsize{6.5}{7}\selectfont] at (386.45pt,-141.05pt) {6.6e-04};
\node[anchor=north east,inner sep=0,text=white,font=\sffamily\fontsize{6.5}{7}\selectfont] at (508.50pt,-141.05pt) {6{,}576 spp};
\node[anchor=south west,inner sep=0,text=white,font=\sffamily\fontsize{6.5}{7}\selectfont] at (386.45pt,-213.38pt) {$\times$32.7};
\node[anchor=north west,inner sep=0] at (384.75pt,-215.27pt) {\includegraphics[width=62.02pt,height=62.02pt]{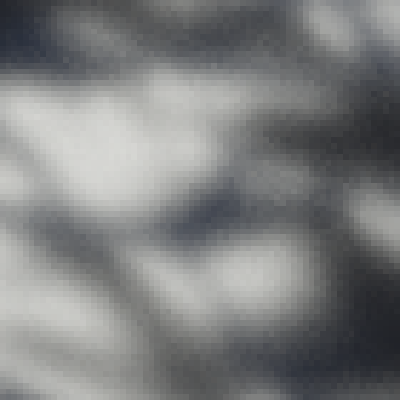}};
\draw[eqorange,line width=0.79pt] (385.15pt,-215.67pt) rectangle (446.38pt,-276.90pt);
\node[anchor=north west,inner sep=0,text=white,font=\sffamily\fontsize{6.5}{7}\selectfont] at (386.45pt,-215.57pt) {0.003};
\node[anchor=south west,inner sep=0,text=white,font=\sffamily\fontsize{6.5}{7}\selectfont] at (386.45pt,-276.10pt) {$\times$46.2};
\node[anchor=north west,inner sep=0] at (448.18pt,-215.27pt) {\includegraphics[width=62.02pt,height=62.02pt]{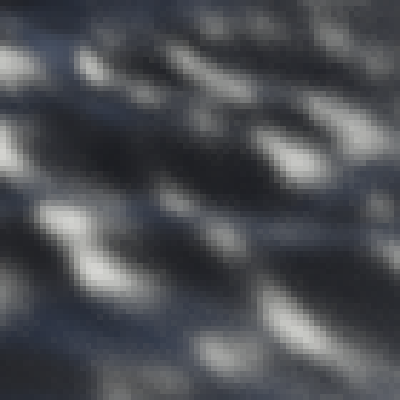}};
\draw[eqgreen,line width=0.79pt] (448.57pt,-215.67pt) rectangle (509.80pt,-276.90pt);
\node[anchor=north west,inner sep=0,text=white,font=\sffamily\fontsize{6.5}{7}\selectfont] at (449.88pt,-215.57pt) {0.003};
\node[anchor=south west,inner sep=0,text=white,font=\sffamily\fontsize{6.5}{7}\selectfont] at (449.88pt,-276.10pt) {$\times$41.2};
\node[anchor=north west,inner sep=0] at (0.00pt,-281.50pt) {\includegraphics[width=125.45pt,height=73.83pt]{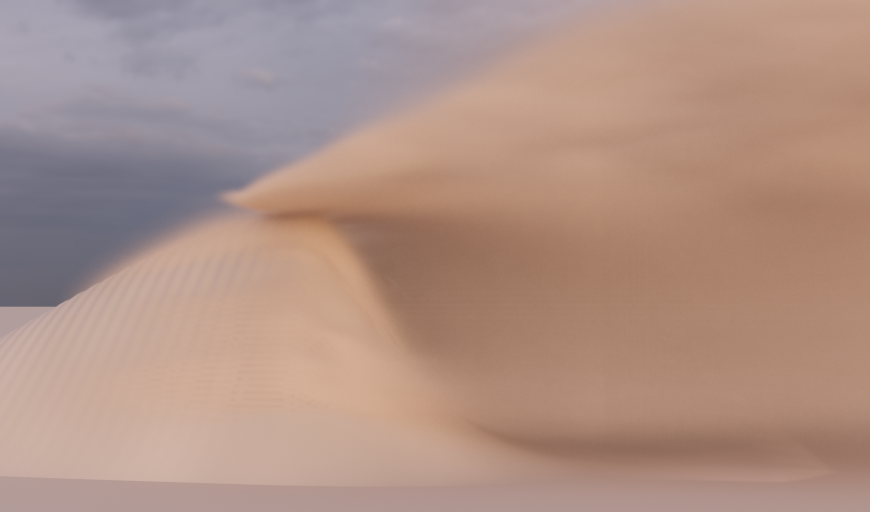}};
\draw[eqorange,line width=0.5pt] (54.79pt,-294.33pt) rectangle (66.33pt,-305.87pt);
\draw[eqgreen,line width=0.5pt] (37.35pt,-308.75pt) rectangle (48.88pt,-320.29pt);
\node[anchor=north west,inner sep=0,text=white,font=\sffamily\fontsize{6.5}{7}\selectfont] at (1.70pt,-281.80pt) {relMSE};
\node[anchor=south west,inner sep=0,text=white,font=\sffamily\fontsize{6.5}{7}\selectfont] at (1.70pt,-354.12pt) {Error reduction};
\node[anchor=south west,inner sep=0,text=white,font=\sffamily\fontsize{6.95}{7}\selectfont] at (1.70pt,-346.82pt) {Dune storm, 10 min};
\node[anchor=north west,inner sep=0] at (0.00pt,-356.02pt) {\includegraphics[width=62.02pt,height=62.02pt]{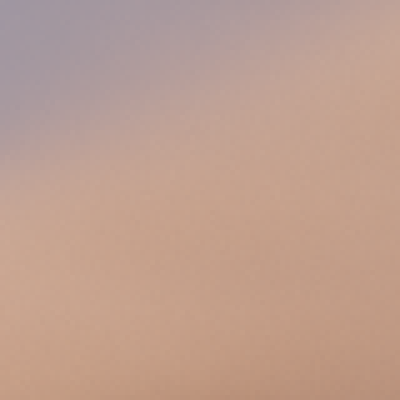}};
\draw[eqorange,line width=0.79pt] (0.40pt,-356.42pt) rectangle (61.62pt,-417.65pt);
\node[anchor=north west,inner sep=0] at (63.42pt,-356.02pt) {\includegraphics[width=62.02pt,height=62.02pt]{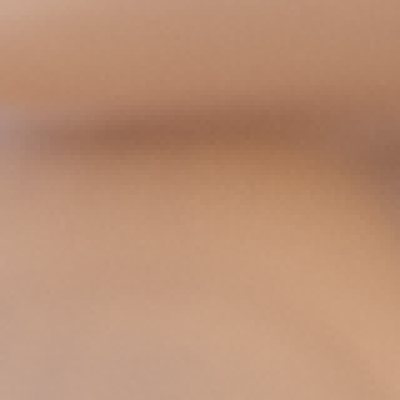}};
\draw[eqgreen,line width=0.79pt] (63.82pt,-356.42pt) rectangle (125.05pt,-417.65pt);
\node[anchor=north west,inner sep=0] at (128.25pt,-281.50pt) {\includegraphics[width=125.45pt,height=73.83pt]{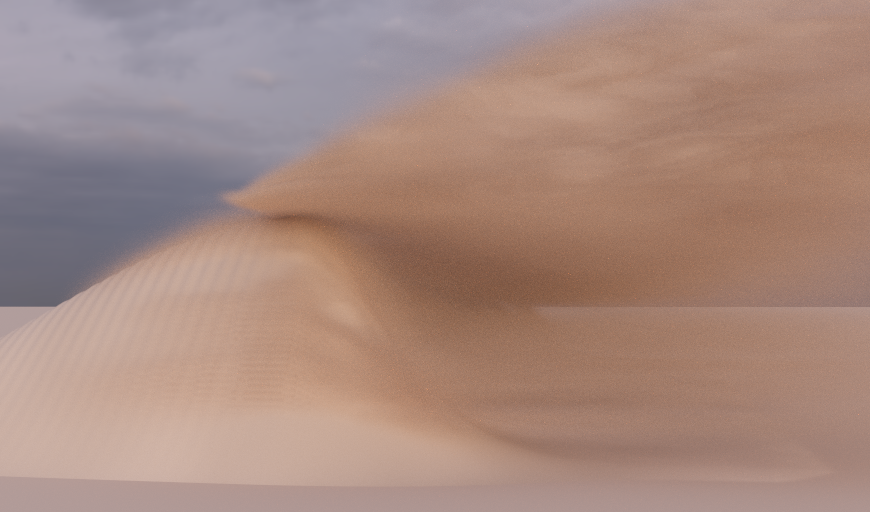}};
\draw[eqorange,line width=0.5pt] (183.04pt,-294.33pt) rectangle (194.58pt,-305.87pt);
\draw[eqgreen,line width=0.5pt] (165.60pt,-308.75pt) rectangle (177.13pt,-320.29pt);
\node[anchor=north west,inner sep=0,text=white,font=\sffamily\fontsize{6.5}{7}\selectfont] at (129.95pt,-281.80pt) {0.035};
\node[anchor=north east,inner sep=0,text=white,font=\sffamily\fontsize{6.5}{7}\selectfont] at (252.00pt,-281.80pt) {3{,}370 spp};
\node[anchor=south west,inner sep=0,text=white,font=\sffamily\fontsize{6.5}{7}\selectfont] at (129.95pt,-354.12pt) {$\times$1.0};
\node[anchor=north west,inner sep=0] at (128.25pt,-356.02pt) {\includegraphics[width=62.02pt,height=62.02pt]{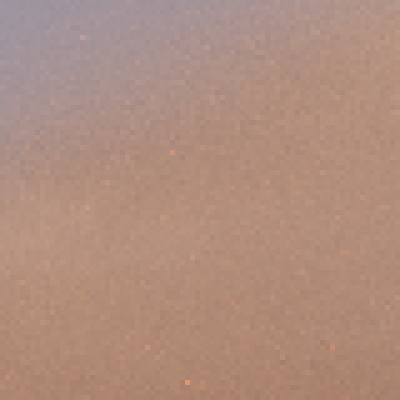}};
\draw[eqorange,line width=0.79pt] (128.65pt,-356.42pt) rectangle (189.88pt,-417.65pt);
\node[anchor=north west,inner sep=0,text=white,font=\sffamily\fontsize{6.5}{7}\selectfont] at (129.95pt,-356.32pt) {0.080};
\node[anchor=south west,inner sep=0,text=white,font=\sffamily\fontsize{6.5}{7}\selectfont] at (129.95pt,-416.85pt) {$\times$1.0};
\node[anchor=north west,inner sep=0] at (191.68pt,-356.02pt) {\includegraphics[width=62.02pt,height=62.02pt]{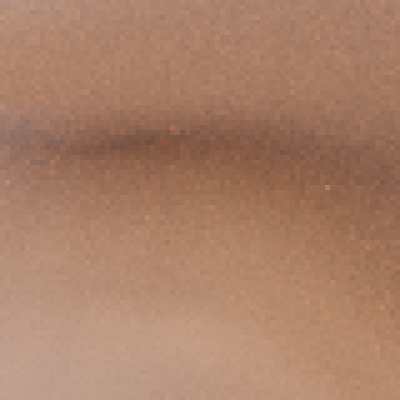}};
\draw[eqgreen,line width=0.79pt] (192.08pt,-356.42pt) rectangle (253.30pt,-417.65pt);
\node[anchor=north west,inner sep=0,text=white,font=\sffamily\fontsize{6.5}{7}\selectfont] at (193.38pt,-356.32pt) {0.075};
\node[anchor=south west,inner sep=0,text=white,font=\sffamily\fontsize{6.5}{7}\selectfont] at (193.38pt,-416.85pt) {$\times$1.0};
\node[anchor=north west,inner sep=0] at (256.50pt,-281.50pt) {\includegraphics[width=125.45pt,height=73.83pt]{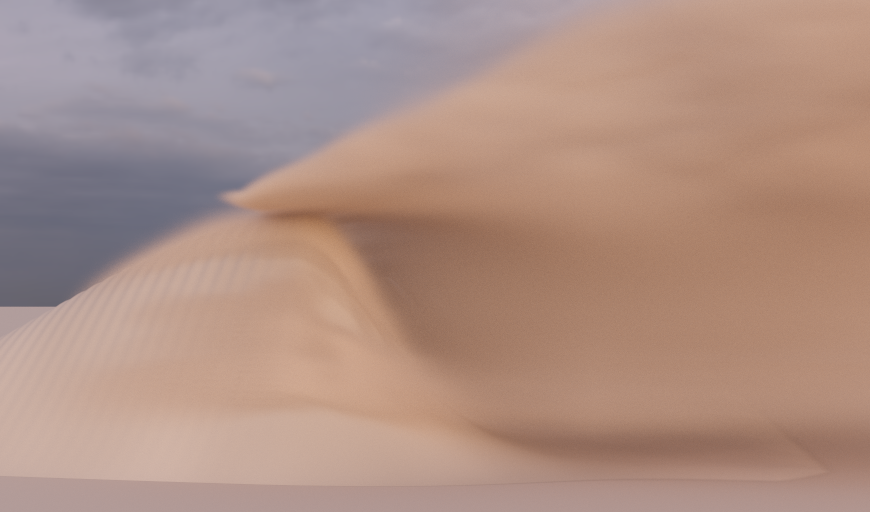}};
\draw[eqorange,line width=0.5pt] (311.29pt,-294.33pt) rectangle (322.83pt,-305.87pt);
\draw[eqgreen,line width=0.5pt] (293.85pt,-308.75pt) rectangle (305.38pt,-320.29pt);
\node[anchor=north west,inner sep=0,text=white,font=\sffamily\fontsize{6.5}{7}\selectfont] at (258.20pt,-281.80pt) {0.004};
\node[anchor=north east,inner sep=0,text=white,font=\sffamily\fontsize{6.5}{7}\selectfont] at (380.25pt,-281.80pt) {2{,}081 spp};
\node[anchor=south west,inner sep=0,text=white,font=\sffamily\fontsize{6.5}{7}\selectfont] at (258.20pt,-354.12pt) {$\times$9.6};
\node[anchor=north west,inner sep=0] at (256.50pt,-356.02pt) {\includegraphics[width=62.02pt,height=62.02pt]{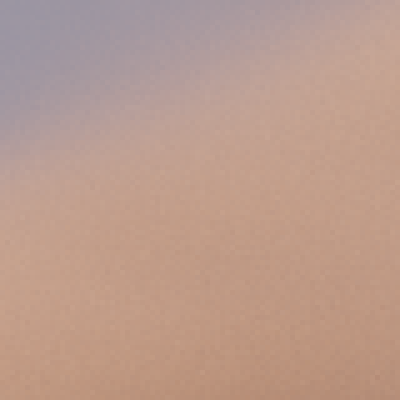}};
\draw[eqorange,line width=0.79pt] (256.90pt,-356.42pt) rectangle (318.12pt,-417.65pt);
\node[anchor=north west,inner sep=0,text=white,font=\sffamily\fontsize{6.5}{7}\selectfont] at (258.20pt,-356.32pt) {0.005};
\node[anchor=south west,inner sep=0,text=white,font=\sffamily\fontsize{6.5}{7}\selectfont] at (258.20pt,-416.85pt) {$\times$17.2};
\node[anchor=north west,inner sep=0] at (319.93pt,-356.02pt) {\includegraphics[width=62.02pt,height=62.02pt]{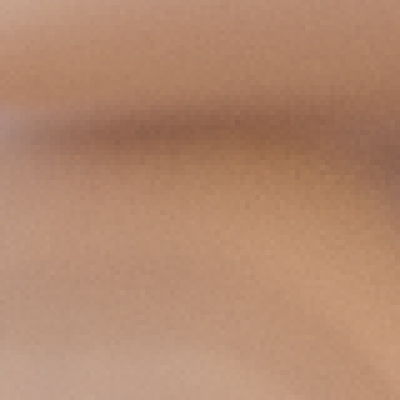}};
\draw[eqgreen,line width=0.79pt] (320.32pt,-356.42pt) rectangle (381.55pt,-417.65pt);
\node[anchor=north west,inner sep=0,text=white,font=\sffamily\fontsize{6.5}{7}\selectfont] at (321.62pt,-356.32pt) {0.018};
\node[anchor=south west,inner sep=0,text=white,font=\sffamily\fontsize{6.5}{7}\selectfont] at (321.62pt,-416.85pt) {$\times$4.1};
\node[anchor=north west,inner sep=0] at (384.75pt,-281.50pt) {\includegraphics[width=125.45pt,height=73.83pt]{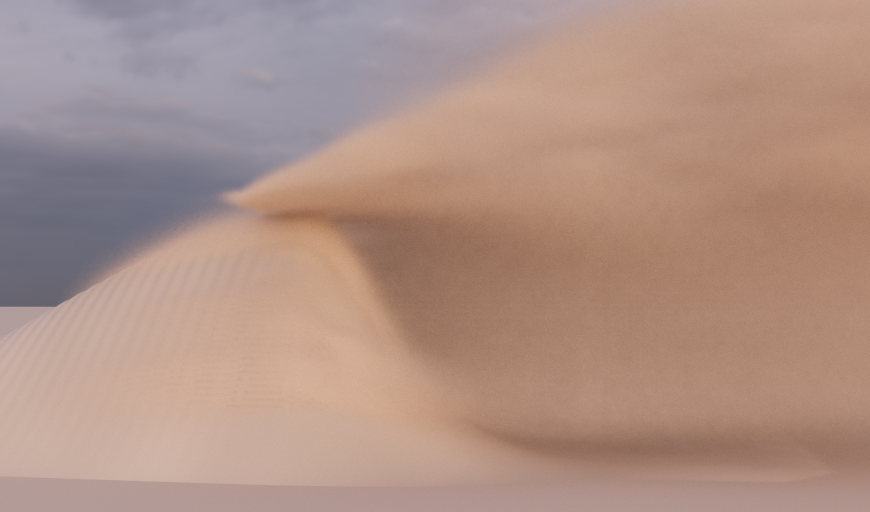}};
\draw[eqorange,line width=0.5pt] (439.54pt,-294.33pt) rectangle (451.08pt,-305.87pt);
\draw[eqgreen,line width=0.5pt] (422.10pt,-308.75pt) rectangle (433.63pt,-320.29pt);
\node[anchor=north west,inner sep=0,text=white,font=\sffamily\fontsize{6.5}{7}\selectfont] at (386.45pt,-281.80pt) {8.5e-04};
\node[anchor=north east,inner sep=0,text=white,font=\sffamily\fontsize{6.5}{7}\selectfont] at (508.50pt,-281.80pt) {1{,}420 spp};
\node[anchor=south west,inner sep=0,text=white,font=\sffamily\fontsize{6.5}{7}\selectfont] at (386.45pt,-354.12pt) {$\times$41.5};
\node[anchor=north west,inner sep=0] at (384.75pt,-356.02pt) {\includegraphics[width=62.02pt,height=62.02pt]{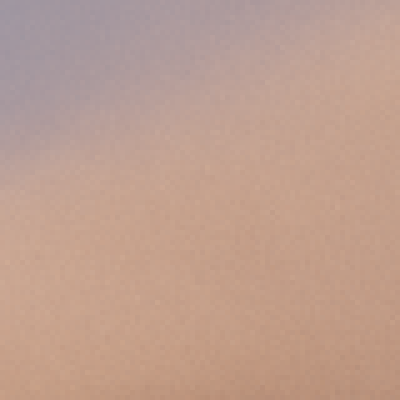}};
\draw[eqorange,line width=0.79pt] (385.15pt,-356.42pt) rectangle (446.38pt,-417.65pt);
\node[anchor=north west,inner sep=0,text=white,font=\sffamily\fontsize{6.5}{7}\selectfont] at (386.45pt,-356.32pt) {7.2e-04};
\node[anchor=south west,inner sep=0,text=white,font=\sffamily\fontsize{6.5}{7}\selectfont] at (386.45pt,-416.85pt) {$\times$111.2};
\node[anchor=north west,inner sep=0] at (448.18pt,-356.02pt) {\includegraphics[width=62.02pt,height=62.02pt]{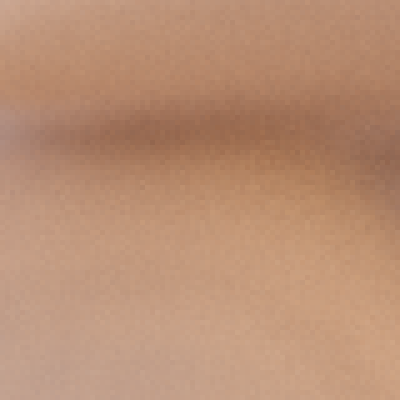}};
\draw[eqgreen,line width=0.79pt] (448.57pt,-356.42pt) rectangle (509.80pt,-417.65pt);
\node[anchor=north west,inner sep=0,text=white,font=\sffamily\fontsize{6.5}{7}\selectfont] at (449.88pt,-356.32pt) {0.001};
\node[anchor=south west,inner sep=0,text=white,font=\sffamily\fontsize{6.5}{7}\selectfont] at (449.88pt,-416.85pt) {$\times$59.1};
\node[anchor=north west,inner sep=0] at (0.00pt,-422.25pt) {\includegraphics[width=125.45pt,height=73.83pt]{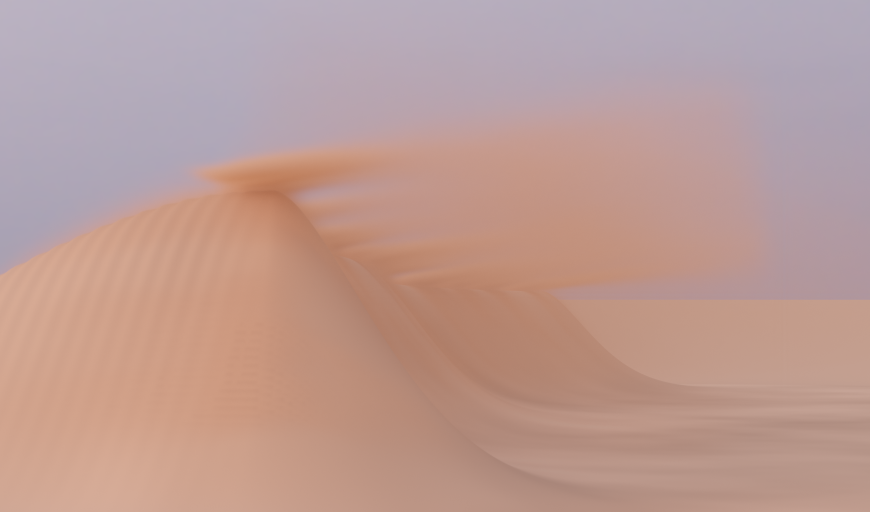}};
\draw[eqorange,line width=0.5pt] (98.34pt,-446.19pt) rectangle (109.87pt,-457.72pt);
\draw[eqgreen,line width=0.5pt] (34.61pt,-446.47pt) rectangle (46.14pt,-458.01pt);
\node[anchor=north west,inner sep=0,text=white,font=\sffamily\fontsize{6.5}{7}\selectfont] at (1.70pt,-422.55pt) {relMSE};
\node[anchor=south west,inner sep=0,text=white,font=\sffamily\fontsize{6.5}{7}\selectfont] at (1.70pt,-494.88pt) {Error reduction};
\node[anchor=south west,inner sep=0,text=white,font=\sffamily\fontsize{6.95}{7}\selectfont] at (1.70pt,-487.57pt) {Dune dusk, 30 s};
\node[anchor=north west,inner sep=0] at (0.00pt,-496.77pt) {\includegraphics[width=62.02pt,height=62.02pt]{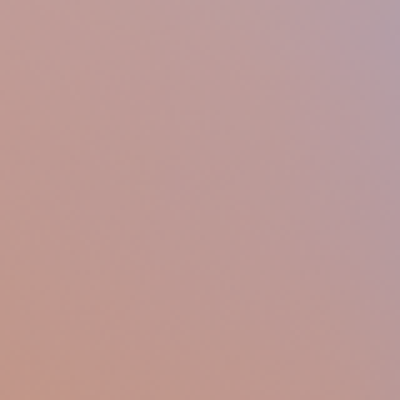}};
\draw[eqorange,line width=0.79pt] (0.40pt,-497.17pt) rectangle (61.62pt,-558.40pt);
\node[anchor=north west,inner sep=0] at (63.42pt,-496.77pt) {\includegraphics[width=62.02pt,height=62.02pt]{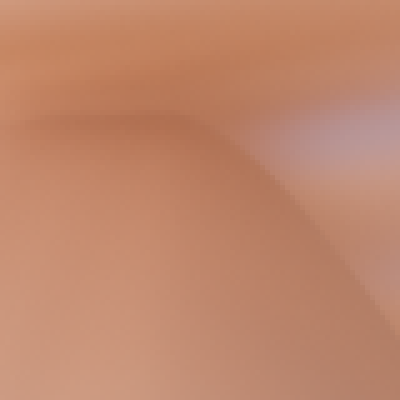}};
\draw[eqgreen,line width=0.79pt] (63.82pt,-497.17pt) rectangle (125.05pt,-558.40pt);
\node[anchor=north west,inner sep=0] at (128.25pt,-422.25pt) {\includegraphics[width=125.45pt,height=73.83pt]{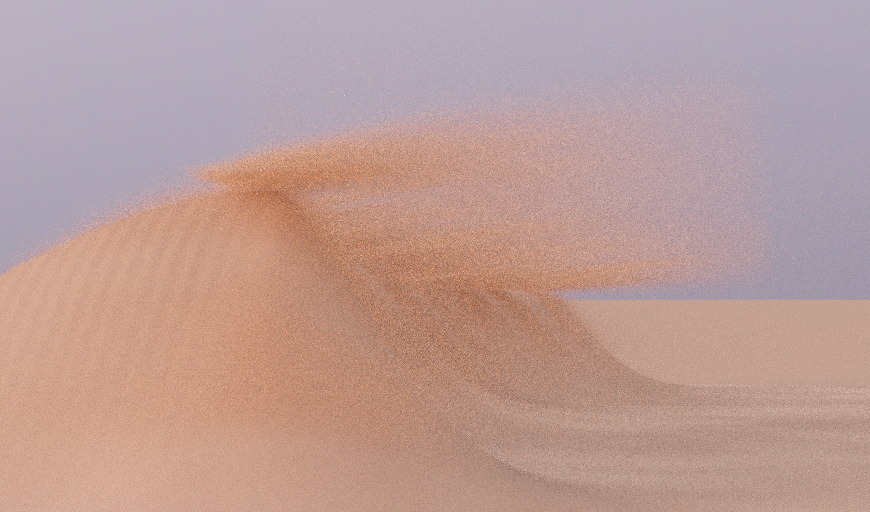}};
\draw[eqorange,line width=0.5pt] (226.59pt,-446.19pt) rectangle (238.12pt,-457.72pt);
\draw[eqgreen,line width=0.5pt] (162.86pt,-446.47pt) rectangle (174.39pt,-458.01pt);
\node[anchor=north west,inner sep=0,text=white,font=\sffamily\fontsize{6.5}{7}\selectfont] at (129.95pt,-422.55pt) {0.024};
\node[anchor=north east,inner sep=0,text=white,font=\sffamily\fontsize{6.5}{7}\selectfont] at (252.00pt,-422.55pt) {167 spp};
\node[anchor=south west,inner sep=0,text=white,font=\sffamily\fontsize{6.5}{7}\selectfont] at (129.95pt,-494.88pt) {$\times$1.0};
\node[anchor=north west,inner sep=0] at (128.25pt,-496.77pt) {\includegraphics[width=62.02pt,height=62.02pt]{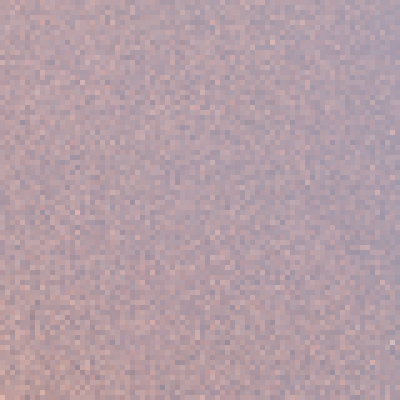}};
\draw[eqorange,line width=0.79pt] (128.65pt,-497.17pt) rectangle (189.88pt,-558.40pt);
\node[anchor=north west,inner sep=0,text=white,font=\sffamily\fontsize{6.5}{7}\selectfont] at (129.95pt,-497.07pt) {0.067};
\node[anchor=south west,inner sep=0,text=white,font=\sffamily\fontsize{6.5}{7}\selectfont] at (129.95pt,-557.60pt) {$\times$1.0};
\node[anchor=north west,inner sep=0] at (191.68pt,-496.77pt) {\includegraphics[width=62.02pt,height=62.02pt]{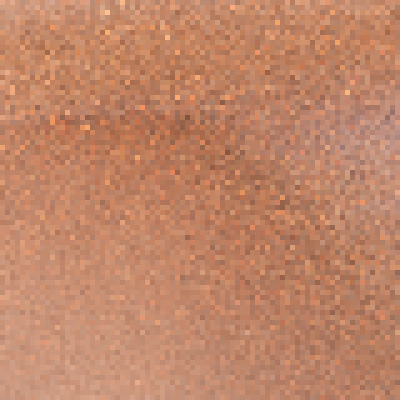}};
\draw[eqgreen,line width=0.79pt] (192.08pt,-497.17pt) rectangle (253.30pt,-558.40pt);
\node[anchor=north west,inner sep=0,text=white,font=\sffamily\fontsize{6.5}{7}\selectfont] at (193.38pt,-497.07pt) {0.047};
\node[anchor=south west,inner sep=0,text=white,font=\sffamily\fontsize{6.5}{7}\selectfont] at (193.38pt,-557.60pt) {$\times$1.0};
\node[anchor=north west,inner sep=0] at (256.50pt,-422.25pt) {\includegraphics[width=125.45pt,height=73.83pt]{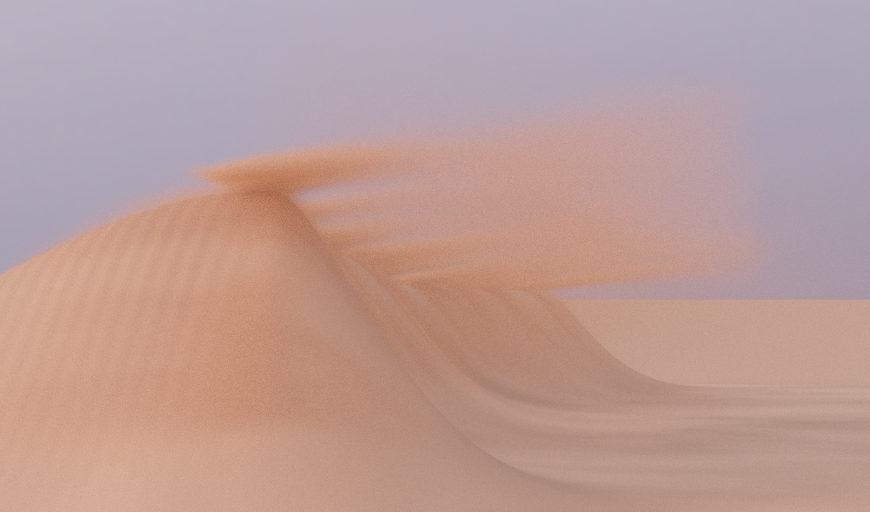}};
\draw[eqorange,line width=0.5pt] (354.84pt,-446.19pt) rectangle (366.37pt,-457.72pt);
\draw[eqgreen,line width=0.5pt] (291.11pt,-446.47pt) rectangle (302.64pt,-458.01pt);
\node[anchor=north west,inner sep=0,text=white,font=\sffamily\fontsize{6.5}{7}\selectfont] at (258.20pt,-422.55pt) {0.006};
\node[anchor=north east,inner sep=0,text=white,font=\sffamily\fontsize{6.5}{7}\selectfont] at (380.25pt,-422.55pt) {169 spp};
\node[anchor=south west,inner sep=0,text=white,font=\sffamily\fontsize{6.5}{7}\selectfont] at (258.20pt,-494.88pt) {$\times$4.1};
\node[anchor=north west,inner sep=0] at (256.50pt,-496.77pt) {\includegraphics[width=62.02pt,height=62.02pt]{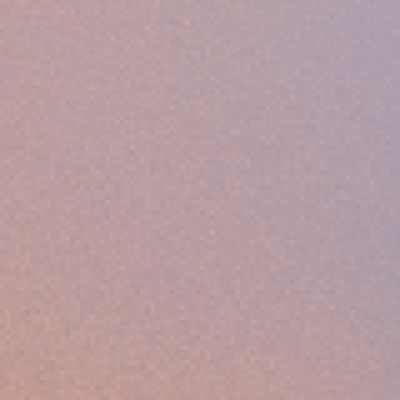}};
\draw[eqorange,line width=0.79pt] (256.90pt,-497.17pt) rectangle (318.12pt,-558.40pt);
\node[anchor=north west,inner sep=0,text=white,font=\sffamily\fontsize{6.5}{7}\selectfont] at (258.20pt,-497.07pt) {0.027};
\node[anchor=south west,inner sep=0,text=white,font=\sffamily\fontsize{6.5}{7}\selectfont] at (258.20pt,-557.60pt) {$\times$2.5};
\node[anchor=north west,inner sep=0] at (319.93pt,-496.77pt) {\includegraphics[width=62.02pt,height=62.02pt]{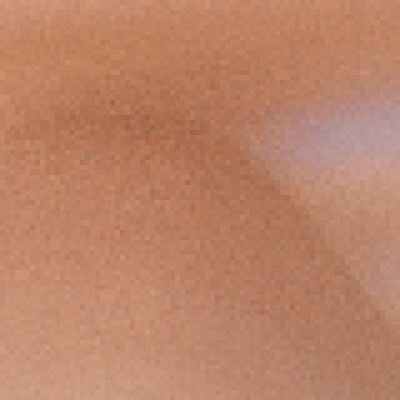}};
\draw[eqgreen,line width=0.79pt] (320.32pt,-497.17pt) rectangle (381.55pt,-558.40pt);
\node[anchor=north west,inner sep=0,text=white,font=\sffamily\fontsize{6.5}{7}\selectfont] at (321.62pt,-497.07pt) {0.012};
\node[anchor=south west,inner sep=0,text=white,font=\sffamily\fontsize{6.5}{7}\selectfont] at (321.62pt,-557.60pt) {$\times$4.1};
\node[anchor=north west,inner sep=0] at (384.75pt,-422.25pt) {\includegraphics[width=125.45pt,height=73.83pt]{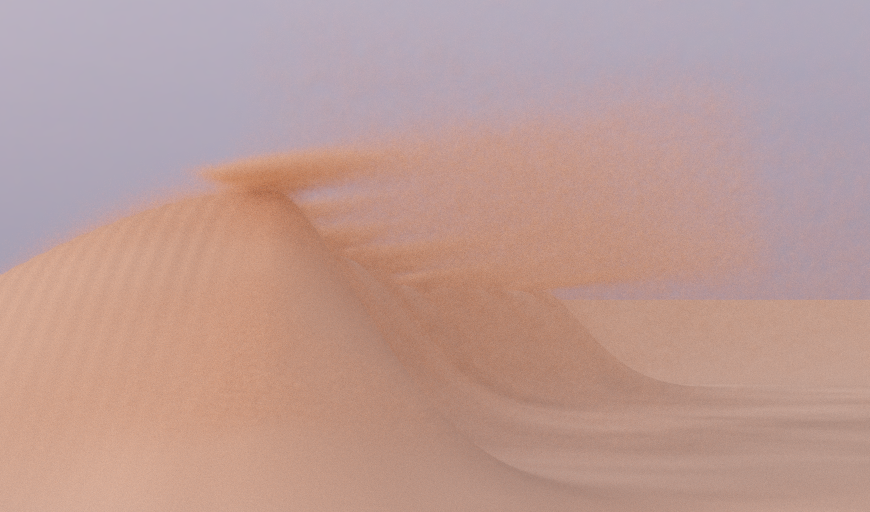}};
\draw[eqorange,line width=0.5pt] (483.09pt,-446.19pt) rectangle (494.62pt,-457.72pt);
\draw[eqgreen,line width=0.5pt] (419.36pt,-446.47pt) rectangle (430.89pt,-458.01pt);
\node[anchor=north west,inner sep=0,text=white,font=\sffamily\fontsize{6.5}{7}\selectfont] at (386.45pt,-422.55pt) {0.003};
\node[anchor=north east,inner sep=0,text=white,font=\sffamily\fontsize{6.5}{7}\selectfont] at (508.50pt,-422.55pt) {125 spp};
\node[anchor=south west,inner sep=0,text=white,font=\sffamily\fontsize{6.5}{7}\selectfont] at (386.45pt,-494.88pt) {$\times$9.1};
\node[anchor=north west,inner sep=0] at (384.75pt,-496.77pt) {\includegraphics[width=62.02pt,height=62.02pt]{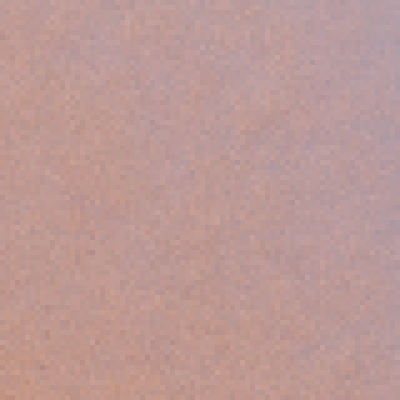}};
\draw[eqorange,line width=0.79pt] (385.15pt,-497.17pt) rectangle (446.38pt,-558.40pt);
\node[anchor=north west,inner sep=0,text=white,font=\sffamily\fontsize{6.5}{7}\selectfont] at (386.45pt,-497.07pt) {0.004};
\node[anchor=south west,inner sep=0,text=white,font=\sffamily\fontsize{6.5}{7}\selectfont] at (386.45pt,-557.60pt) {$\times$17.4};
\node[anchor=north west,inner sep=0] at (448.18pt,-496.77pt) {\includegraphics[width=62.02pt,height=62.02pt]{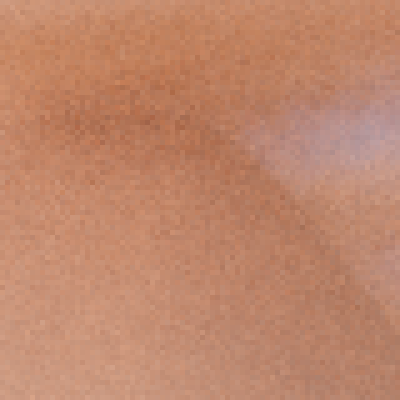}};
\draw[eqgreen,line width=0.79pt] (448.57pt,-497.17pt) rectangle (509.80pt,-558.40pt);
\node[anchor=north west,inner sep=0,text=white,font=\sffamily\fontsize{6.5}{7}\selectfont] at (449.88pt,-497.07pt) {0.006};
\node[anchor=south west,inner sep=0,text=white,font=\sffamily\fontsize{6.5}{7}\selectfont] at (449.88pt,-557.60pt) {$\times$7.8};
\end{tikzpicture}

%% file: gen/fig_eq_1.tex
\definecolor{eqorange}{rgb}{1.0,0.43137,0.0}\definecolor{eqgreen}{rgb}{0.0,0.78432,0.39217}
\begin{tikzpicture}[x=1pt,y=1pt]
\node[anchor=south,inner sep=0,text={rgb,255:red,20;green,20;blue,20},font=\sffamily\fontsize{6.95}{8}\selectfont] at (62.73pt,1.0pt) {Reference};
\node[anchor=south,inner sep=0,text={rgb,255:red,20;green,20;blue,20},font=\sffamily\fontsize{6.95}{8}\selectfont] at (190.97pt,1.0pt) {[Huang et al.]};
\node[anchor=south,inner sep=0,text={rgb,255:red,20;green,20;blue,20},font=\sffamily\fontsize{6.95}{8}\selectfont] at (319.23pt,1.0pt) {[Chen et al.]};
\node[anchor=south,inner sep=0,text={rgb,255:red,20;green,20;blue,20},font=\sffamily\fontsize{6.95}{8}\selectfont] at (447.48pt,1.0pt) {ReCache};
\node[anchor=north west,inner sep=0] at (0.00pt,0.00pt) {\includegraphics[width=125.45pt,height=73.83pt]{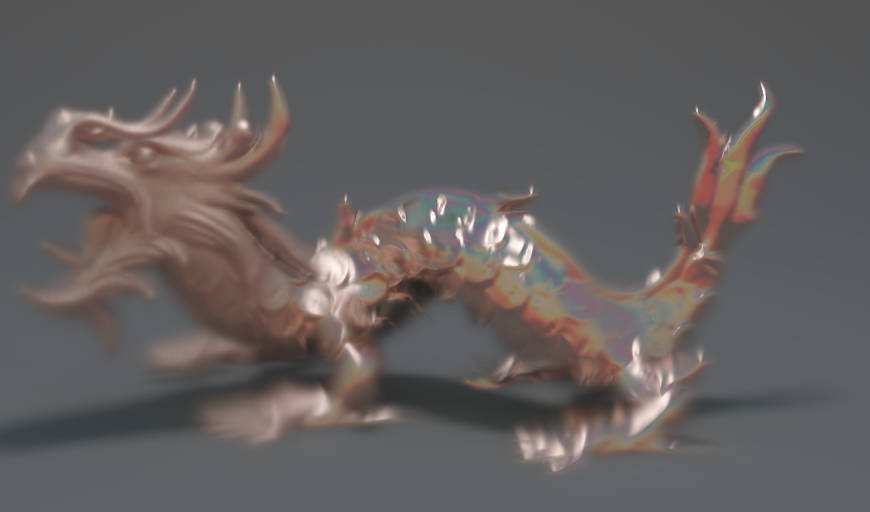}};
\draw[eqorange,line width=0.5pt] (35.47pt,-52.20pt) rectangle (47.01pt,-63.73pt);
\draw[eqgreen,line width=0.5pt] (42.54pt,-34.75pt) rectangle (54.07pt,-46.28pt);
\node[anchor=north west,inner sep=0,text=white,font=\sffamily\fontsize{6.5}{7}\selectfont] at (1.70pt,-0.30pt) {relMSE};
\node[anchor=south west,inner sep=0,text=white,font=\sffamily\fontsize{6.5}{7}\selectfont] at (1.70pt,-72.62pt) {Error reduction};
\node[anchor=south west,inner sep=0,text=white,font=\sffamily\fontsize{6.95}{7}\selectfont] at (1.70pt,-65.33pt) {Dragon, 30 s};
\node[anchor=north west,inner sep=0] at (0.00pt,-74.53pt) {\includegraphics[width=62.02pt,height=62.02pt]{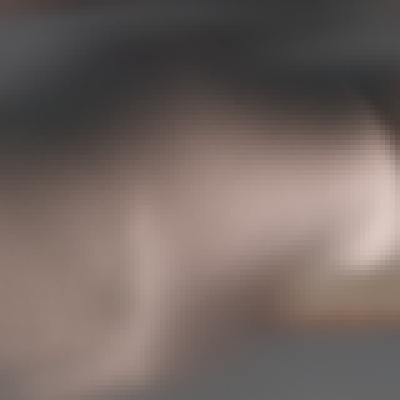}};
\draw[eqorange,line width=0.79pt] (0.40pt,-74.93pt) rectangle (61.62pt,-136.15pt);
\node[anchor=north west,inner sep=0] at (63.42pt,-74.53pt) {\includegraphics[width=62.02pt,height=62.02pt]{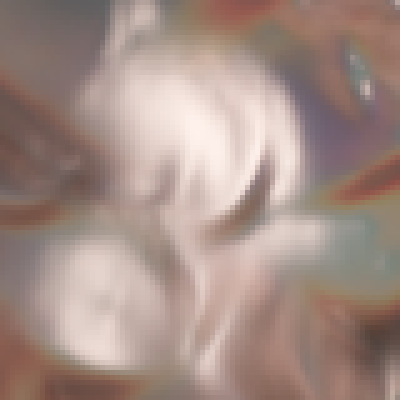}};
\draw[eqgreen,line width=0.79pt] (63.82pt,-74.93pt) rectangle (125.05pt,-136.15pt);
\node[anchor=north west,inner sep=0] at (128.25pt,0.00pt) {\includegraphics[width=125.45pt,height=73.83pt]{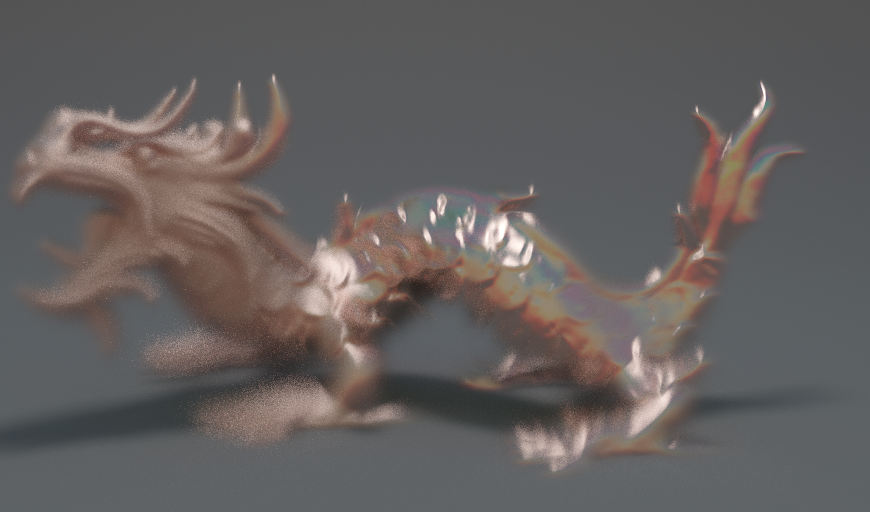}};
\draw[eqorange,line width=0.5pt] (163.72pt,-52.20pt) rectangle (175.26pt,-63.73pt);
\draw[eqgreen,line width=0.5pt] (170.79pt,-34.75pt) rectangle (182.32pt,-46.28pt);
\node[anchor=north west,inner sep=0,text=white,font=\sffamily\fontsize{6.5}{7}\selectfont] at (129.95pt,-0.30pt) {0.013};
\node[anchor=north east,inner sep=0,text=white,font=\sffamily\fontsize{6.5}{7}\selectfont] at (252.00pt,-0.30pt) {2{,}344 spp};
\node[anchor=south west,inner sep=0,text=white,font=\sffamily\fontsize{6.5}{7}\selectfont] at (129.95pt,-72.62pt) {$\times$1.0};
\node[anchor=north west,inner sep=0] at (128.25pt,-74.53pt) {\includegraphics[width=62.02pt,height=62.02pt]{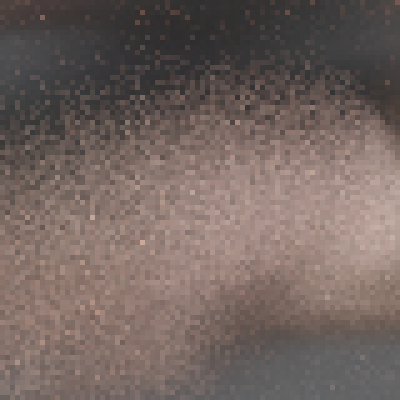}};
\draw[eqorange,line width=0.79pt] (128.65pt,-74.93pt) rectangle (189.88pt,-136.15pt);
\node[anchor=north west,inner sep=0,text=white,font=\sffamily\fontsize{6.5}{7}\selectfont] at (129.95pt,-74.83pt) {0.168};
\node[anchor=south west,inner sep=0,text=white,font=\sffamily\fontsize{6.5}{7}\selectfont] at (129.95pt,-135.35pt) {$\times$1.0};
\node[anchor=north west,inner sep=0] at (191.68pt,-74.53pt) {\includegraphics[width=62.02pt,height=62.02pt]{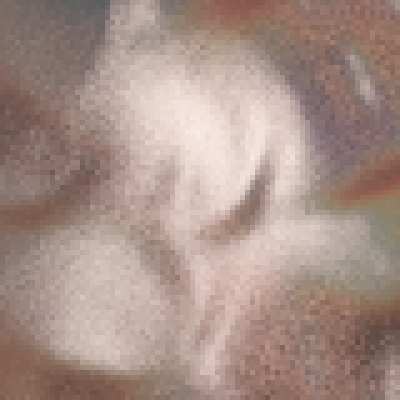}};
\draw[eqgreen,line width=0.79pt] (192.08pt,-74.93pt) rectangle (253.30pt,-136.15pt);
\node[anchor=north west,inner sep=0,text=white,font=\sffamily\fontsize{6.5}{7}\selectfont] at (193.38pt,-74.83pt) {0.063};
\node[anchor=south west,inner sep=0,text=white,font=\sffamily\fontsize{6.5}{7}\selectfont] at (193.38pt,-135.35pt) {$\times$1.0};
\node[anchor=north west,inner sep=0] at (256.50pt,0.00pt) {\includegraphics[width=125.45pt,height=73.83pt]{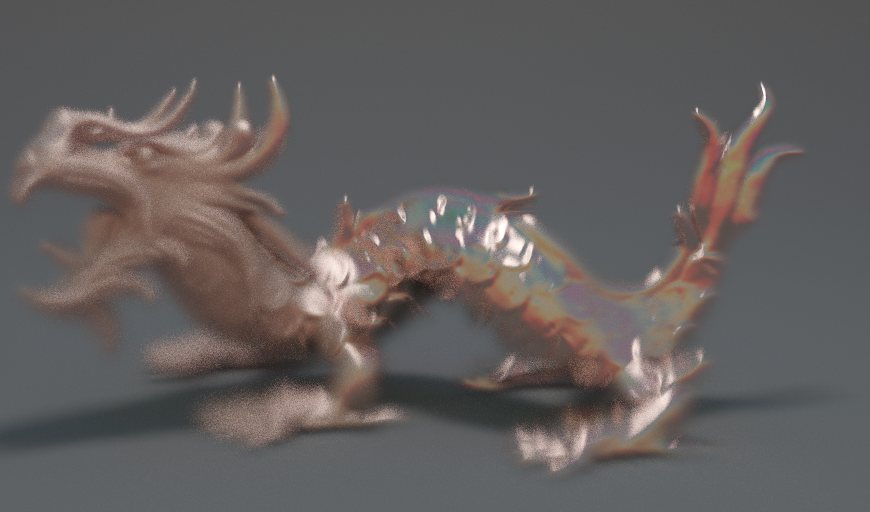}};
\draw[eqorange,line width=0.5pt] (291.97pt,-52.20pt) rectangle (303.51pt,-63.73pt);
\draw[eqgreen,line width=0.5pt] (299.04pt,-34.75pt) rectangle (310.57pt,-46.28pt);
\node[anchor=north west,inner sep=0,text=white,font=\sffamily\fontsize{6.5}{7}\selectfont] at (258.20pt,-0.30pt) {0.010};
\node[anchor=north east,inner sep=0,text=white,font=\sffamily\fontsize{6.5}{7}\selectfont] at (380.25pt,-0.30pt) {1{,}243 spp};
\node[anchor=south west,inner sep=0,text=white,font=\sffamily\fontsize{6.5}{7}\selectfont] at (258.20pt,-72.62pt) {$\times$1.3};
\node[anchor=north west,inner sep=0] at (256.50pt,-74.53pt) {\includegraphics[width=62.02pt,height=62.02pt]{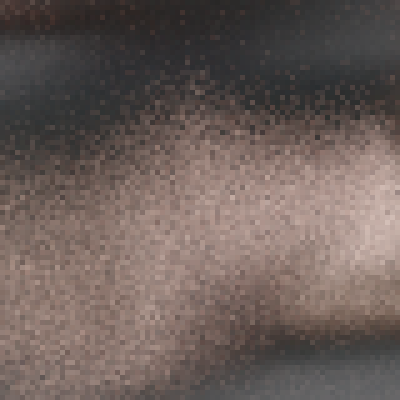}};
\draw[eqorange,line width=0.79pt] (256.90pt,-74.93pt) rectangle (318.12pt,-136.15pt);
\node[anchor=north west,inner sep=0,text=white,font=\sffamily\fontsize{6.5}{7}\selectfont] at (258.20pt,-74.83pt) {0.070};
\node[anchor=south west,inner sep=0,text=white,font=\sffamily\fontsize{6.5}{7}\selectfont] at (258.20pt,-135.35pt) {$\times$2.4};
\node[anchor=north west,inner sep=0] at (319.93pt,-74.53pt) {\includegraphics[width=62.02pt,height=62.02pt]{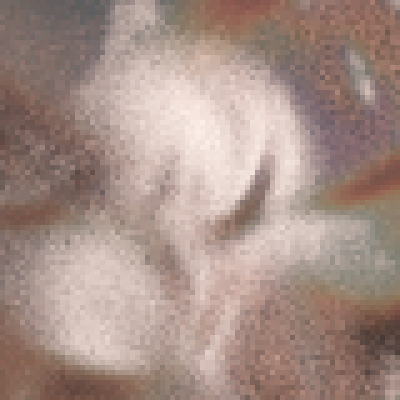}};
\draw[eqgreen,line width=0.79pt] (320.32pt,-74.93pt) rectangle (381.55pt,-136.15pt);
\node[anchor=north west,inner sep=0,text=white,font=\sffamily\fontsize{6.5}{7}\selectfont] at (321.62pt,-74.83pt) {0.044};
\node[anchor=south west,inner sep=0,text=white,font=\sffamily\fontsize{6.5}{7}\selectfont] at (321.62pt,-135.35pt) {$\times$1.4};
\node[anchor=north west,inner sep=0] at (384.75pt,0.00pt) {\includegraphics[width=125.45pt,height=73.83pt]{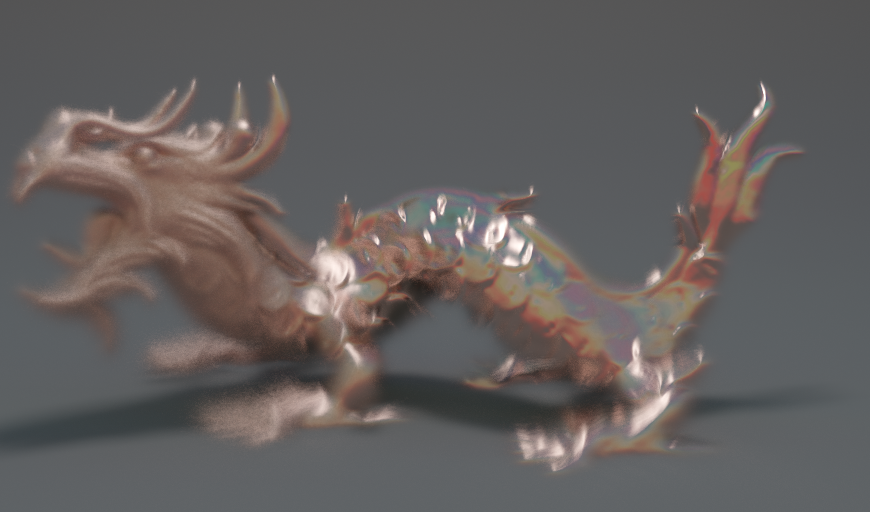}};
\draw[eqorange,line width=0.5pt] (420.22pt,-52.20pt) rectangle (431.76pt,-63.73pt);
\draw[eqgreen,line width=0.5pt] (427.29pt,-34.75pt) rectangle (438.82pt,-46.28pt);
\node[anchor=north west,inner sep=0,text=white,font=\sffamily\fontsize{6.5}{7}\selectfont] at (386.45pt,-0.30pt) {0.001};
\node[anchor=north east,inner sep=0,text=white,font=\sffamily\fontsize{6.5}{7}\selectfont] at (508.50pt,-0.30pt) {4{,}863 spp};
\node[anchor=south west,inner sep=0,text=white,font=\sffamily\fontsize{6.5}{7}\selectfont] at (386.45pt,-72.62pt) {$\times$9.6};
\node[anchor=north west,inner sep=0] at (384.75pt,-74.53pt) {\includegraphics[width=62.02pt,height=62.02pt]{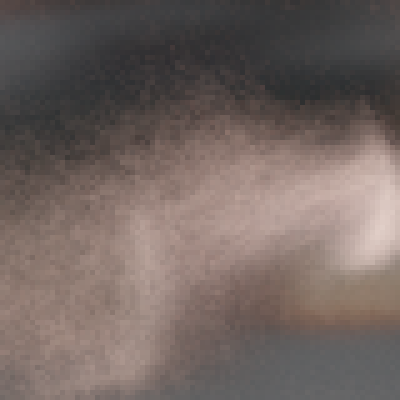}};
\draw[eqorange,line width=0.79pt] (385.15pt,-74.93pt) rectangle (446.38pt,-136.15pt);
\node[anchor=north west,inner sep=0,text=white,font=\sffamily\fontsize{6.5}{7}\selectfont] at (386.45pt,-74.83pt) {0.008};
\node[anchor=south west,inner sep=0,text=white,font=\sffamily\fontsize{6.5}{7}\selectfont] at (386.45pt,-135.35pt) {$\times$20.0};
\node[anchor=north west,inner sep=0] at (448.18pt,-74.53pt) {\includegraphics[width=62.02pt,height=62.02pt]{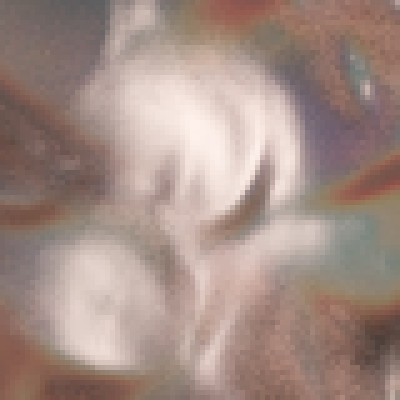}};
\draw[eqgreen,line width=0.79pt] (448.57pt,-74.93pt) rectangle (509.80pt,-136.15pt);
\node[anchor=north west,inner sep=0,text=white,font=\sffamily\fontsize{6.5}{7}\selectfont] at (449.88pt,-74.83pt) {0.004};
\node[anchor=south west,inner sep=0,text=white,font=\sffamily\fontsize{6.5}{7}\selectfont] at (449.88pt,-135.35pt) {$\times$15.8};
\node[anchor=north west,inner sep=0] at (0.00pt,-147.75pt) {\includegraphics[width=125.45pt,height=73.83pt]{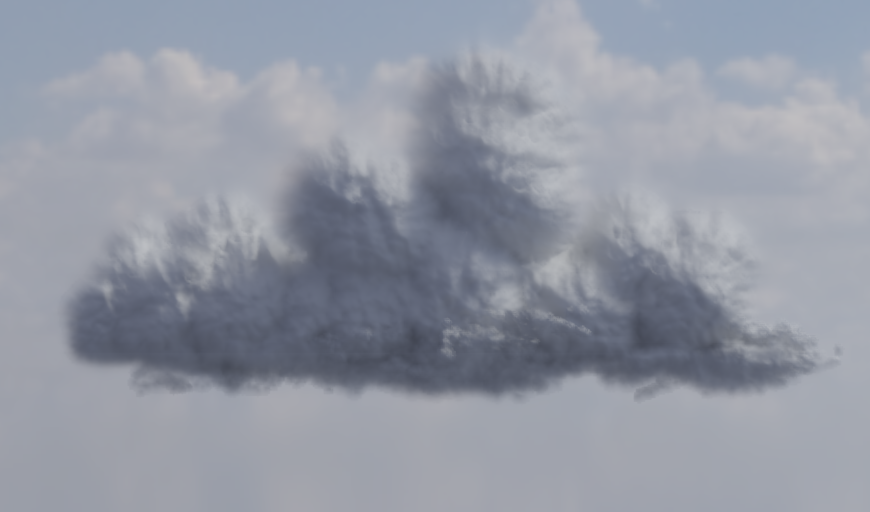}};
\draw[eqorange,line width=0.5pt] (77.86pt,-183.80pt) rectangle (89.40pt,-195.33pt);
\draw[eqgreen,line width=0.5pt] (101.94pt,-193.31pt) rectangle (113.48pt,-204.85pt);
\node[anchor=north west,inner sep=0,text=white,font=\sffamily\fontsize{6.5}{7}\selectfont] at (1.70pt,-148.05pt) {relMSE};
\node[anchor=south west,inner sep=0,text=white,font=\sffamily\fontsize{6.5}{7}\selectfont] at (1.70pt,-220.38pt) {Error reduction};
\node[anchor=south west,inner sep=0,text=white,font=\sffamily\fontsize{6.95}{7}\selectfont] at (1.70pt,-213.07pt) {Cloud, 10 s};
\node[anchor=north west,inner sep=0] at (0.00pt,-222.27pt) {\includegraphics[width=62.02pt,height=62.02pt]{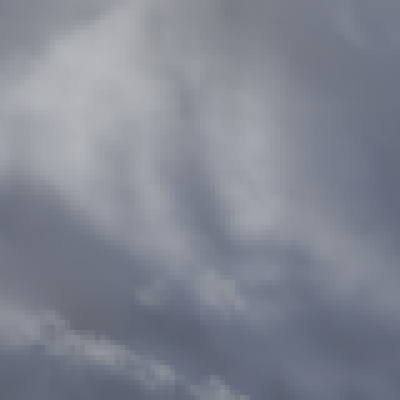}};
\draw[eqorange,line width=0.79pt] (0.40pt,-222.67pt) rectangle (61.62pt,-283.90pt);
\node[anchor=north west,inner sep=0] at (63.42pt,-222.27pt) {\includegraphics[width=62.02pt,height=62.02pt]{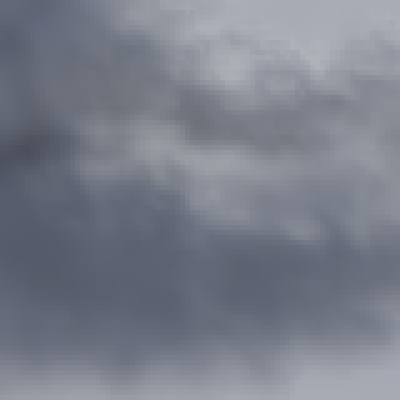}};
\draw[eqgreen,line width=0.79pt] (63.82pt,-222.67pt) rectangle (125.05pt,-283.90pt);
\node[anchor=north west,inner sep=0] at (128.25pt,-147.75pt) {\includegraphics[width=125.45pt,height=73.83pt]{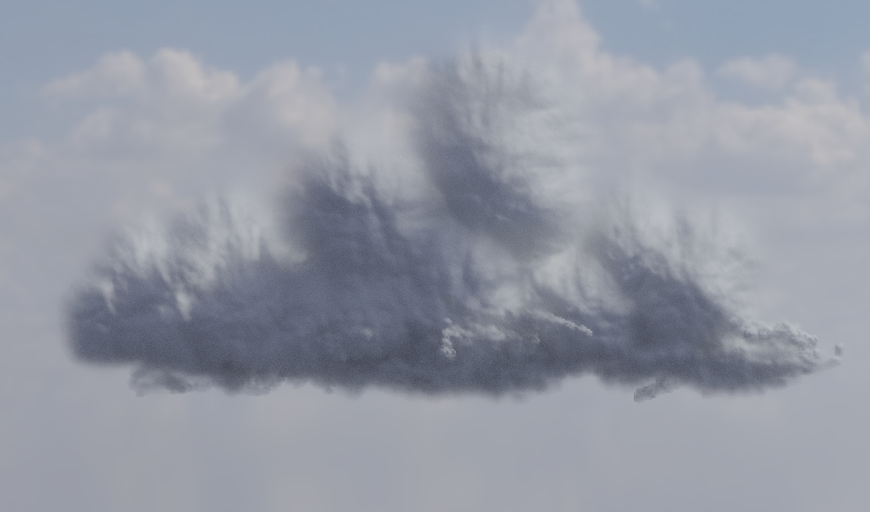}};
\draw[eqorange,line width=0.5pt] (206.11pt,-183.80pt) rectangle (217.65pt,-195.33pt);
\draw[eqgreen,line width=0.5pt] (230.19pt,-193.31pt) rectangle (241.73pt,-204.85pt);
\node[anchor=north west,inner sep=0,text=white,font=\sffamily\fontsize{6.5}{7}\selectfont] at (129.95pt,-148.05pt) {0.009};
\node[anchor=north east,inner sep=0,text=white,font=\sffamily\fontsize{6.5}{7}\selectfont] at (252.00pt,-148.05pt) {2{,}125 spp};
\node[anchor=south west,inner sep=0,text=white,font=\sffamily\fontsize{6.5}{7}\selectfont] at (129.95pt,-220.38pt) {$\times$1.0};
\node[anchor=north west,inner sep=0] at (128.25pt,-222.27pt) {\includegraphics[width=62.02pt,height=62.02pt]{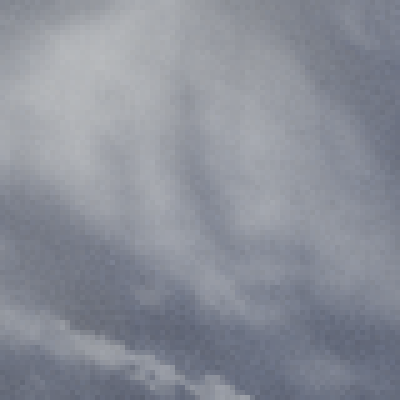}};
\draw[eqorange,line width=0.79pt] (128.65pt,-222.67pt) rectangle (189.88pt,-283.90pt);
\node[anchor=north west,inner sep=0,text=white,font=\sffamily\fontsize{6.5}{7}\selectfont] at (129.95pt,-222.57pt) {0.049};
\node[anchor=south west,inner sep=0,text=white,font=\sffamily\fontsize{6.5}{7}\selectfont] at (129.95pt,-283.10pt) {$\times$1.0};
\node[anchor=north west,inner sep=0] at (191.68pt,-222.27pt) {\includegraphics[width=62.02pt,height=62.02pt]{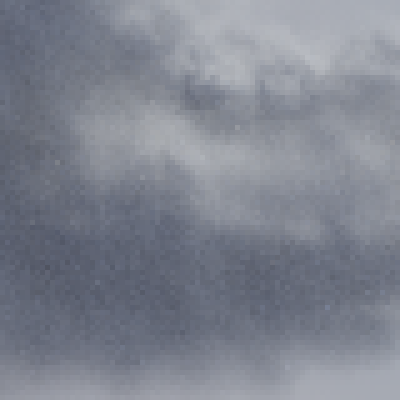}};
\draw[eqgreen,line width=0.79pt] (192.08pt,-222.67pt) rectangle (253.30pt,-283.90pt);
\node[anchor=north west,inner sep=0,text=white,font=\sffamily\fontsize{6.5}{7}\selectfont] at (193.38pt,-222.57pt) {0.040};
\node[anchor=south west,inner sep=0,text=white,font=\sffamily\fontsize{6.5}{7}\selectfont] at (193.38pt,-283.10pt) {$\times$1.0};
\node[anchor=north west,inner sep=0] at (256.50pt,-147.75pt) {\includegraphics[width=125.45pt,height=73.83pt]{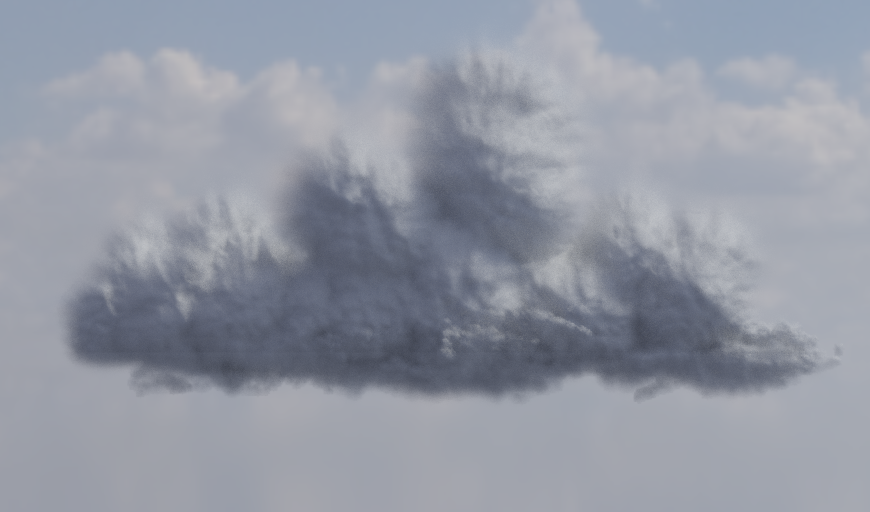}};
\draw[eqorange,line width=0.5pt] (334.36pt,-183.80pt) rectangle (345.90pt,-195.33pt);
\draw[eqgreen,line width=0.5pt] (358.44pt,-193.31pt) rectangle (369.98pt,-204.85pt);
\node[anchor=north west,inner sep=0,text=white,font=\sffamily\fontsize{6.5}{7}\selectfont] at (258.20pt,-148.05pt) {9.4e-04};
\node[anchor=north east,inner sep=0,text=white,font=\sffamily\fontsize{6.5}{7}\selectfont] at (380.25pt,-148.05pt) {350 spp};
\node[anchor=south west,inner sep=0,text=white,font=\sffamily\fontsize{6.5}{7}\selectfont] at (258.20pt,-220.38pt) {$\times$9.7};
\node[anchor=north west,inner sep=0] at (256.50pt,-222.27pt) {\includegraphics[width=62.02pt,height=62.02pt]{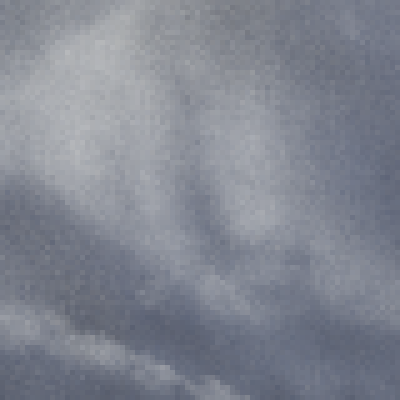}};
\draw[eqorange,line width=0.79pt] (256.90pt,-222.67pt) rectangle (318.12pt,-283.90pt);
\node[anchor=north west,inner sep=0,text=white,font=\sffamily\fontsize{6.5}{7}\selectfont] at (258.20pt,-222.57pt) {0.006};
\node[anchor=south west,inner sep=0,text=white,font=\sffamily\fontsize{6.5}{7}\selectfont] at (258.20pt,-283.10pt) {$\times$8.1};
\node[anchor=north west,inner sep=0] at (319.93pt,-222.27pt) {\includegraphics[width=62.02pt,height=62.02pt]{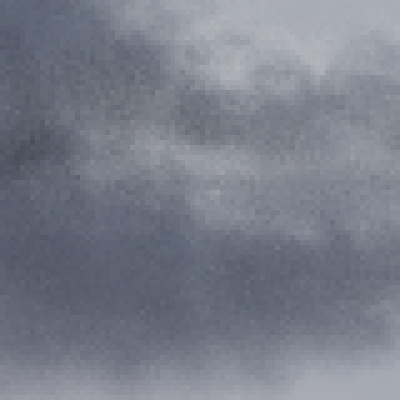}};
\draw[eqgreen,line width=0.79pt] (320.32pt,-222.67pt) rectangle (381.55pt,-283.90pt);
\node[anchor=north west,inner sep=0,text=white,font=\sffamily\fontsize{6.5}{7}\selectfont] at (321.62pt,-222.57pt) {0.004};
\node[anchor=south west,inner sep=0,text=white,font=\sffamily\fontsize{6.5}{7}\selectfont] at (321.62pt,-283.10pt) {$\times$9.2};
\node[anchor=north west,inner sep=0] at (384.75pt,-147.75pt) {\includegraphics[width=125.45pt,height=73.83pt]{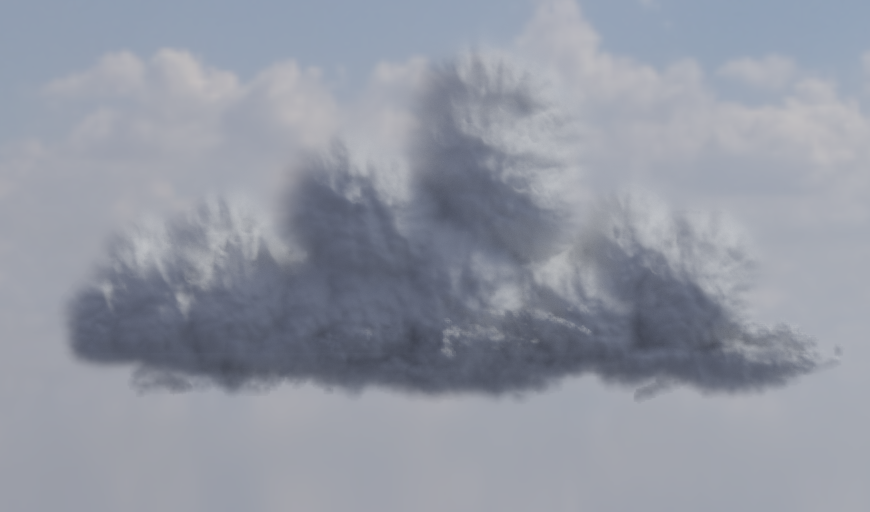}};
\draw[eqorange,line width=0.5pt] (462.61pt,-183.80pt) rectangle (474.15pt,-195.33pt);
\draw[eqgreen,line width=0.5pt] (486.69pt,-193.31pt) rectangle (498.23pt,-204.85pt);
\node[anchor=north west,inner sep=0,text=white,font=\sffamily\fontsize{6.5}{7}\selectfont] at (386.45pt,-148.05pt) {1.0e-04};
\node[anchor=north east,inner sep=0,text=white,font=\sffamily\fontsize{6.5}{7}\selectfont] at (508.50pt,-148.05pt) {2{,}548 spp};
\node[anchor=south west,inner sep=0,text=white,font=\sffamily\fontsize{6.5}{7}\selectfont] at (386.45pt,-220.38pt) {$\times$86.9};
\node[anchor=north west,inner sep=0] at (384.75pt,-222.27pt) {\includegraphics[width=62.02pt,height=62.02pt]{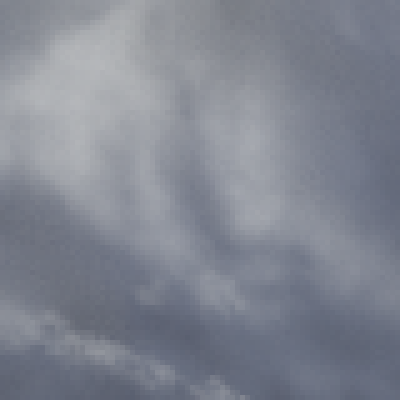}};
\draw[eqorange,line width=0.79pt] (385.15pt,-222.67pt) rectangle (446.38pt,-283.90pt);
\node[anchor=north west,inner sep=0,text=white,font=\sffamily\fontsize{6.5}{7}\selectfont] at (386.45pt,-222.57pt) {4.0e-04};
\node[anchor=south west,inner sep=0,text=white,font=\sffamily\fontsize{6.5}{7}\selectfont] at (386.45pt,-283.10pt) {$\times$122.1};
\node[anchor=north west,inner sep=0] at (448.18pt,-222.27pt) {\includegraphics[width=62.02pt,height=62.02pt]{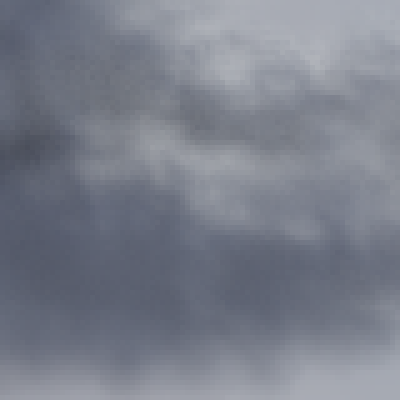}};
\draw[eqgreen,line width=0.79pt] (448.57pt,-222.67pt) rectangle (509.80pt,-283.90pt);
\node[anchor=north west,inner sep=0,text=white,font=\sffamily\fontsize{6.5}{7}\selectfont] at (449.88pt,-222.57pt) {3.5e-04};
\node[anchor=south west,inner sep=0,text=white,font=\sffamily\fontsize{6.5}{7}\selectfont] at (449.88pt,-283.10pt) {$\times$115.3};
\node[anchor=north west,inner sep=0] at (0.00pt,-295.50pt) {\includegraphics[width=125.45pt,height=73.83pt]{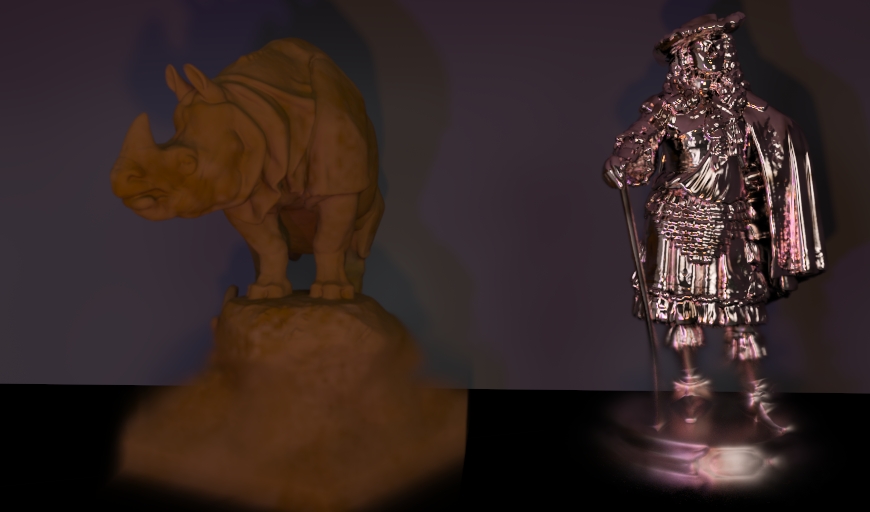}};
\draw[eqorange,line width=0.5pt] (22.35pt,-303.00pt) rectangle (33.88pt,-314.53pt);
\draw[eqgreen,line width=0.5pt] (103.67pt,-323.33pt) rectangle (115.21pt,-334.86pt);
\node[anchor=north west,inner sep=0,text=white,font=\sffamily\fontsize{6.5}{7}\selectfont] at (1.70pt,-295.80pt) {relMSE};
\node[anchor=south west,inner sep=0,text=white,font=\sffamily\fontsize{6.5}{7}\selectfont] at (1.70pt,-368.12pt) {Error reduction};
\node[anchor=south west,inner sep=0,text=white,font=\sffamily\fontsize{6.95}{7}\selectfont] at (1.70pt,-360.82pt) {Statue, 10 s};
\node[anchor=north west,inner sep=0] at (0.00pt,-370.02pt) {\includegraphics[width=62.02pt,height=62.02pt]{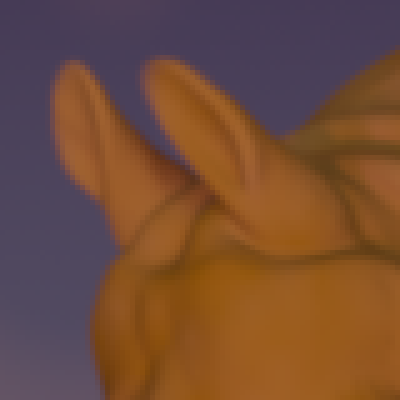}};
\draw[eqorange,line width=0.79pt] (0.40pt,-370.42pt) rectangle (61.62pt,-431.65pt);
\node[anchor=north west,inner sep=0] at (63.42pt,-370.02pt) {\includegraphics[width=62.02pt,height=62.02pt]{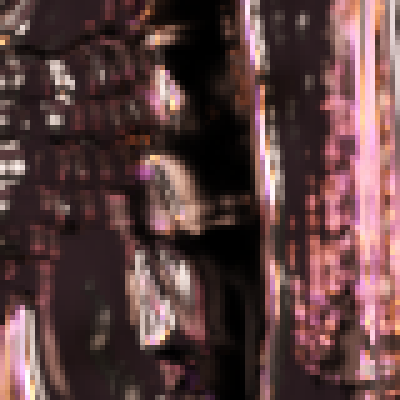}};
\draw[eqgreen,line width=0.79pt] (63.82pt,-370.42pt) rectangle (125.05pt,-431.65pt);
\node[anchor=north west,inner sep=0] at (128.25pt,-295.50pt) {\includegraphics[width=125.45pt,height=73.83pt]{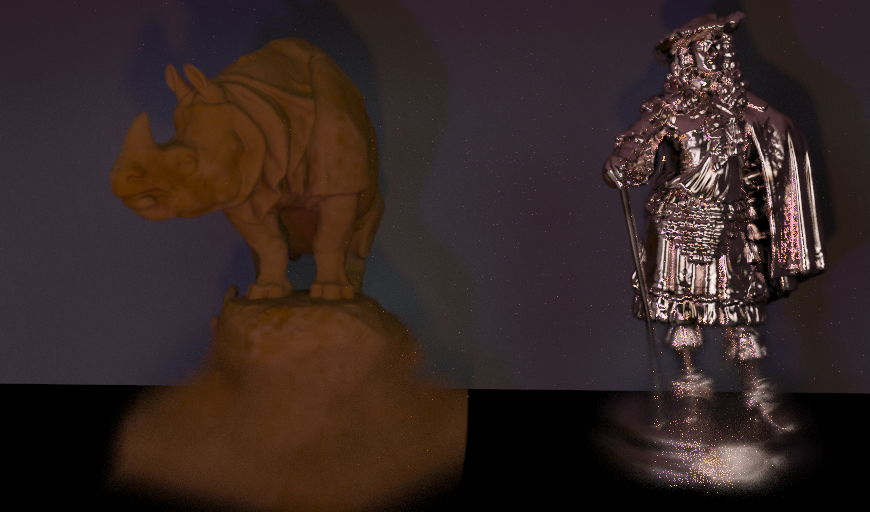}};
\draw[eqorange,line width=0.5pt] (150.60pt,-303.00pt) rectangle (162.13pt,-314.53pt);
\draw[eqgreen,line width=0.5pt] (231.92pt,-323.33pt) rectangle (243.46pt,-334.86pt);
\node[anchor=north west,inner sep=0,text=white,font=\sffamily\fontsize{6.5}{7}\selectfont] at (129.95pt,-295.80pt) {0.168};
\node[anchor=north east,inner sep=0,text=white,font=\sffamily\fontsize{6.5}{7}\selectfont] at (252.00pt,-295.80pt) {250 spp};
\node[anchor=south west,inner sep=0,text=white,font=\sffamily\fontsize{6.5}{7}\selectfont] at (129.95pt,-368.12pt) {$\times$1.0};
\node[anchor=north west,inner sep=0] at (128.25pt,-370.02pt) {\includegraphics[width=62.02pt,height=62.02pt]{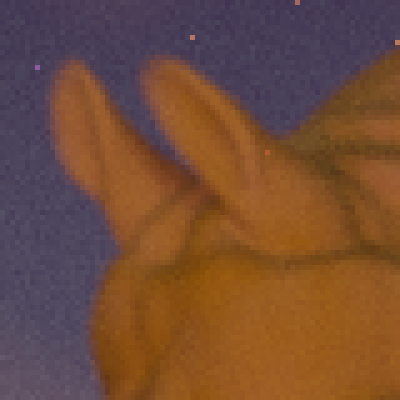}};
\draw[eqorange,line width=0.79pt] (128.65pt,-370.42pt) rectangle (189.88pt,-431.65pt);
\node[anchor=north west,inner sep=0,text=white,font=\sffamily\fontsize{6.5}{7}\selectfont] at (129.95pt,-370.32pt) {0.005};
\node[anchor=south west,inner sep=0,text=white,font=\sffamily\fontsize{6.5}{7}\selectfont] at (129.95pt,-430.85pt) {$\times$1.0};
\node[anchor=north west,inner sep=0] at (191.68pt,-370.02pt) {\includegraphics[width=62.02pt,height=62.02pt]{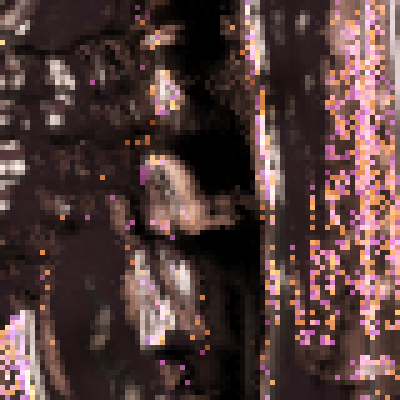}};
\draw[eqgreen,line width=0.79pt] (192.08pt,-370.42pt) rectangle (253.30pt,-431.65pt);
\node[anchor=north west,inner sep=0,text=white,font=\sffamily\fontsize{6.5}{7}\selectfont] at (193.38pt,-370.32pt) {0.941};
\node[anchor=south west,inner sep=0,text=white,font=\sffamily\fontsize{6.5}{7}\selectfont] at (193.38pt,-430.85pt) {$\times$1.0};
\node[anchor=north west,inner sep=0] at (256.50pt,-295.50pt) {\includegraphics[width=125.45pt,height=73.83pt]{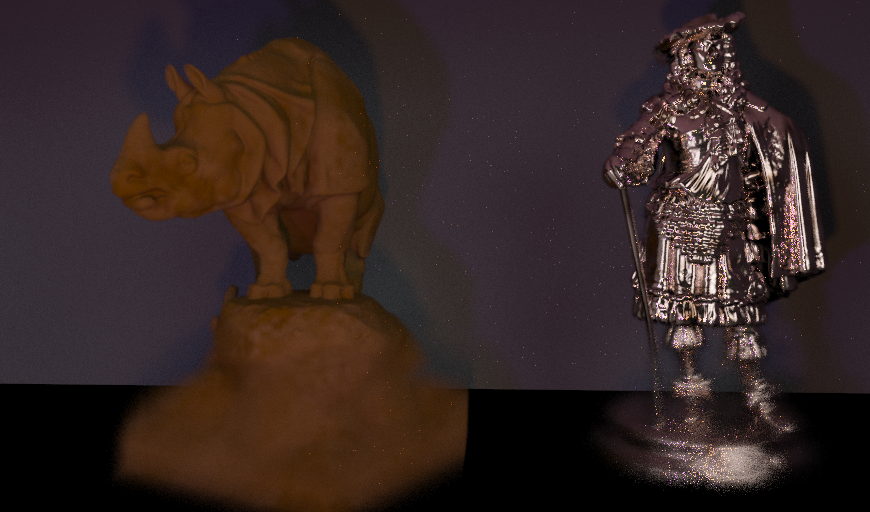}};
\draw[eqorange,line width=0.5pt] (278.85pt,-303.00pt) rectangle (290.38pt,-314.53pt);
\draw[eqgreen,line width=0.5pt] (360.17pt,-323.33pt) rectangle (371.71pt,-334.86pt);
\node[anchor=north west,inner sep=0,text=white,font=\sffamily\fontsize{6.5}{7}\selectfont] at (258.20pt,-295.80pt) {0.174};
\node[anchor=north east,inner sep=0,text=white,font=\sffamily\fontsize{6.5}{7}\selectfont] at (380.25pt,-295.80pt) {130 spp};
\node[anchor=south west,inner sep=0,text=white,font=\sffamily\fontsize{6.5}{7}\selectfont] at (258.20pt,-368.12pt) {$\times$1.0};
\node[anchor=north west,inner sep=0] at (256.50pt,-370.02pt) {\includegraphics[width=62.02pt,height=62.02pt]{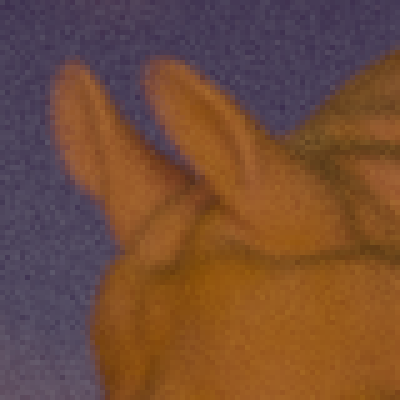}};
\draw[eqorange,line width=0.79pt] (256.90pt,-370.42pt) rectangle (318.12pt,-431.65pt);
\node[anchor=north west,inner sep=0,text=white,font=\sffamily\fontsize{6.5}{7}\selectfont] at (258.20pt,-370.32pt) {0.003};
\node[anchor=south west,inner sep=0,text=white,font=\sffamily\fontsize{6.5}{7}\selectfont] at (258.20pt,-430.85pt) {$\times$1.7};
\node[anchor=north west,inner sep=0] at (319.93pt,-370.02pt) {\includegraphics[width=62.02pt,height=62.02pt]{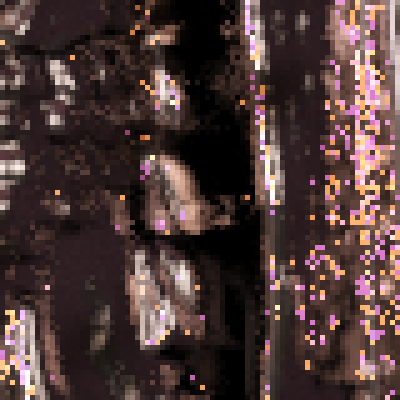}};
\draw[eqgreen,line width=0.79pt] (320.32pt,-370.42pt) rectangle (381.55pt,-431.65pt);
\node[anchor=north west,inner sep=0,text=white,font=\sffamily\fontsize{6.5}{7}\selectfont] at (321.62pt,-370.32pt) {1.094};
\node[anchor=south west,inner sep=0,text=white,font=\sffamily\fontsize{6.5}{7}\selectfont] at (321.62pt,-430.85pt) {$\times$0.9};
\node[anchor=north west,inner sep=0] at (384.75pt,-295.50pt) {\includegraphics[width=125.45pt,height=73.83pt]{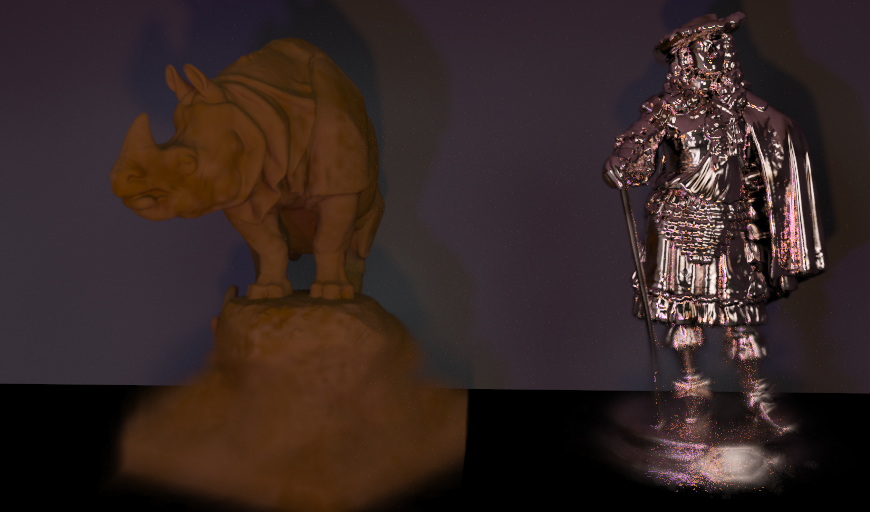}};
\draw[eqorange,line width=0.5pt] (407.10pt,-303.00pt) rectangle (418.63pt,-314.53pt);
\draw[eqgreen,line width=0.5pt] (488.42pt,-323.33pt) rectangle (499.96pt,-334.86pt);
\node[anchor=north west,inner sep=0,text=white,font=\sffamily\fontsize{6.5}{7}\selectfont] at (386.45pt,-295.80pt) {0.022};
\node[anchor=north east,inner sep=0,text=white,font=\sffamily\fontsize{6.5}{7}\selectfont] at (508.50pt,-295.80pt) {1{,}170 spp};
\node[anchor=south west,inner sep=0,text=white,font=\sffamily\fontsize{6.5}{7}\selectfont] at (386.45pt,-368.12pt) {$\times$7.6};
\node[anchor=north west,inner sep=0] at (384.75pt,-370.02pt) {\includegraphics[width=62.02pt,height=62.02pt]{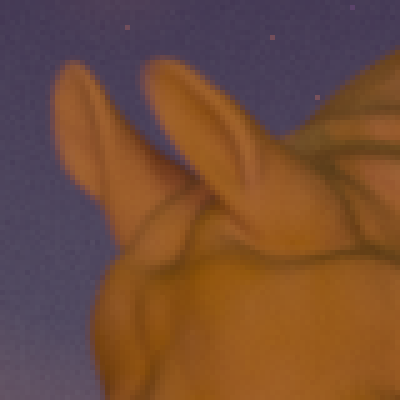}};
\draw[eqorange,line width=0.79pt] (385.15pt,-370.42pt) rectangle (446.38pt,-431.65pt);
\node[anchor=north west,inner sep=0,text=white,font=\sffamily\fontsize{6.5}{7}\selectfont] at (386.45pt,-370.32pt) {3.5e-04};
\node[anchor=south west,inner sep=0,text=white,font=\sffamily\fontsize{6.5}{7}\selectfont] at (386.45pt,-430.85pt) {$\times$13.2};
\node[anchor=north west,inner sep=0] at (448.18pt,-370.02pt) {\includegraphics[width=62.02pt,height=62.02pt]{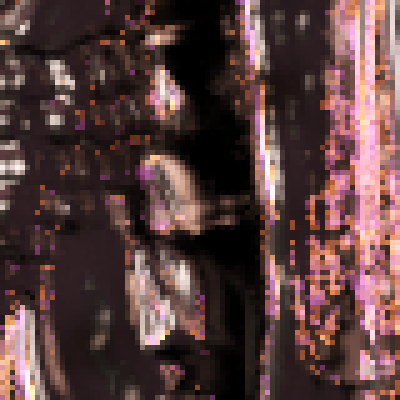}};
\draw[eqgreen,line width=0.79pt] (448.57pt,-370.42pt) rectangle (509.80pt,-431.65pt);
\node[anchor=north west,inner sep=0,text=white,font=\sffamily\fontsize{6.5}{7}\selectfont] at (449.88pt,-370.32pt) {0.137};
\node[anchor=south west,inner sep=0,text=white,font=\sffamily\fontsize{6.5}{7}\selectfont] at (449.88pt,-430.85pt) {$\times$6.9};
\node[anchor=north west,inner sep=0] at (0.00pt,-443.25pt) {\includegraphics[width=125.45pt,height=73.83pt]{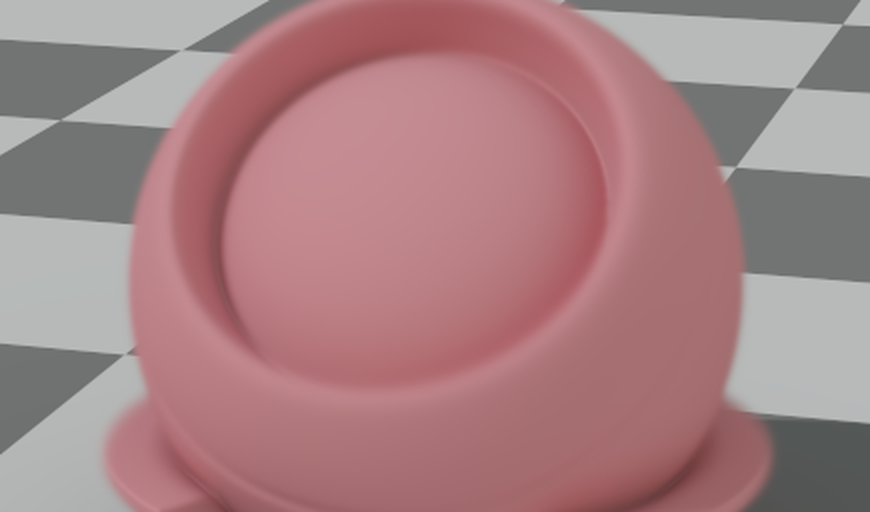}};
\draw[eqorange,line width=0.5pt] (95.74pt,-491.12pt) rectangle (107.28pt,-502.66pt);
\draw[eqgreen,line width=0.5pt] (32.01pt,-453.92pt) rectangle (43.55pt,-465.46pt);
\node[anchor=north west,inner sep=0,text=white,font=\sffamily\fontsize{6.5}{7}\selectfont] at (1.70pt,-443.55pt) {relMSE};
\node[anchor=south west,inner sep=0,text=white,font=\sffamily\fontsize{6.5}{7}\selectfont] at (1.70pt,-515.88pt) {Error reduction};
\node[anchor=south west,inner sep=0,text=white,font=\sffamily\fontsize{6.95}{7}\selectfont] at (1.70pt,-508.58pt) {Knob, 10 s};
\node[anchor=north west,inner sep=0] at (0.00pt,-517.78pt) {\includegraphics[width=62.02pt,height=62.02pt]{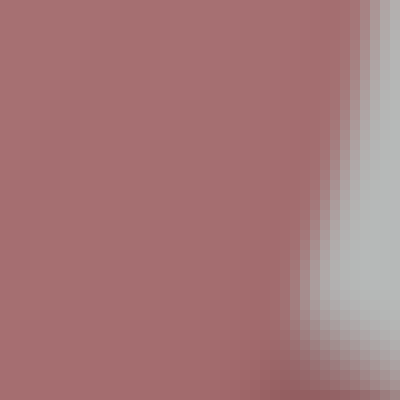}};
\draw[eqorange,line width=0.79pt] (0.40pt,-518.18pt) rectangle (61.62pt,-579.40pt);
\node[anchor=north west,inner sep=0] at (63.42pt,-517.78pt) {\includegraphics[width=62.02pt,height=62.02pt]{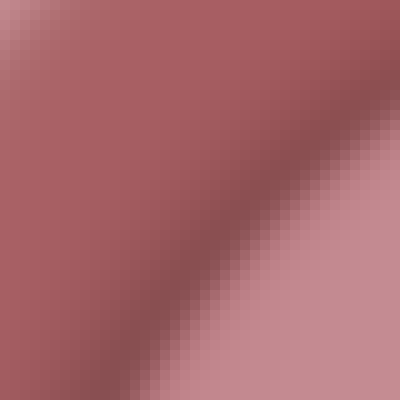}};
\draw[eqgreen,line width=0.79pt] (63.82pt,-518.18pt) rectangle (125.05pt,-579.40pt);
\node[anchor=north west,inner sep=0] at (128.25pt,-443.25pt) {\includegraphics[width=125.45pt,height=73.83pt]{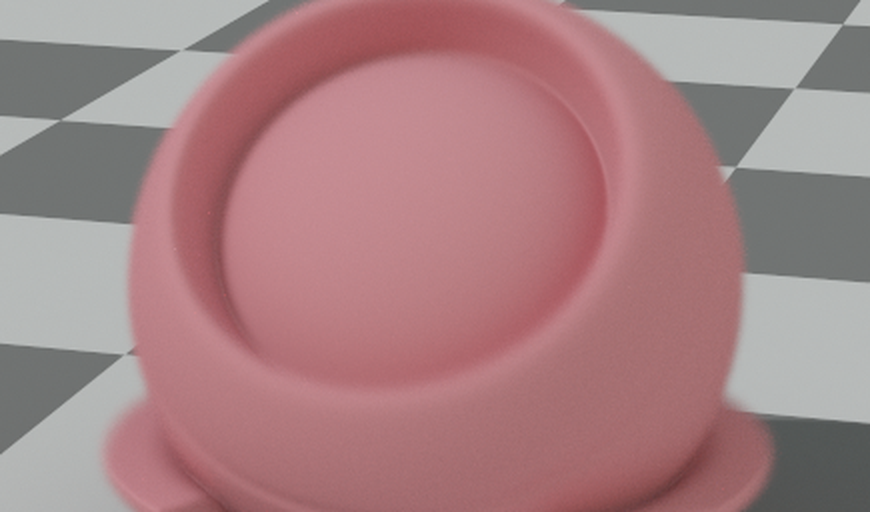}};
\draw[eqorange,line width=0.5pt] (223.99pt,-491.12pt) rectangle (235.53pt,-502.66pt);
\draw[eqgreen,line width=0.5pt] (160.26pt,-453.92pt) rectangle (171.80pt,-465.46pt);
\node[anchor=north west,inner sep=0,text=white,font=\sffamily\fontsize{6.5}{7}\selectfont] at (129.95pt,-443.55pt) {6.7e-04};
\node[anchor=north east,inner sep=0,text=white,font=\sffamily\fontsize{6.5}{7}\selectfont] at (252.00pt,-443.55pt) {796 spp};
\node[anchor=south west,inner sep=0,text=white,font=\sffamily\fontsize{6.5}{7}\selectfont] at (129.95pt,-515.88pt) {$\times$1.0};
\node[anchor=north west,inner sep=0] at (128.25pt,-517.78pt) {\includegraphics[width=62.02pt,height=62.02pt]{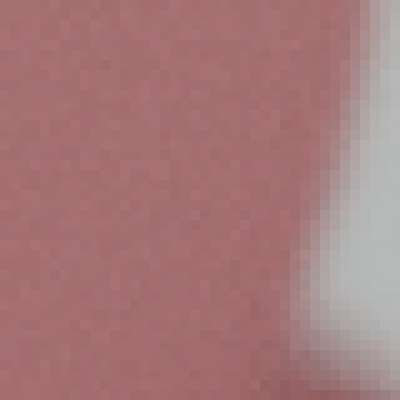}};
\draw[eqorange,line width=0.79pt] (128.65pt,-518.18pt) rectangle (189.88pt,-579.40pt);
\node[anchor=north west,inner sep=0,text=white,font=\sffamily\fontsize{6.5}{7}\selectfont] at (129.95pt,-518.08pt) {0.001};
\node[anchor=south west,inner sep=0,text=white,font=\sffamily\fontsize{6.5}{7}\selectfont] at (129.95pt,-578.60pt) {$\times$1.0};
\node[anchor=north west,inner sep=0] at (191.68pt,-517.78pt) {\includegraphics[width=62.02pt,height=62.02pt]{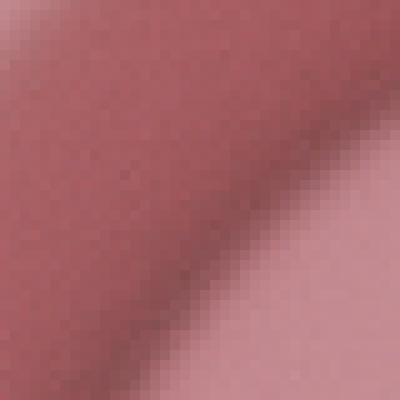}};
\draw[eqgreen,line width=0.79pt] (192.08pt,-518.18pt) rectangle (253.30pt,-579.40pt);
\node[anchor=north west,inner sep=0,text=white,font=\sffamily\fontsize{6.5}{7}\selectfont] at (193.38pt,-518.08pt) {0.002};
\node[anchor=south west,inner sep=0,text=white,font=\sffamily\fontsize{6.5}{7}\selectfont] at (193.38pt,-578.60pt) {$\times$1.0};
\node[anchor=north west,inner sep=0] at (256.50pt,-443.25pt) {\includegraphics[width=125.45pt,height=73.83pt]{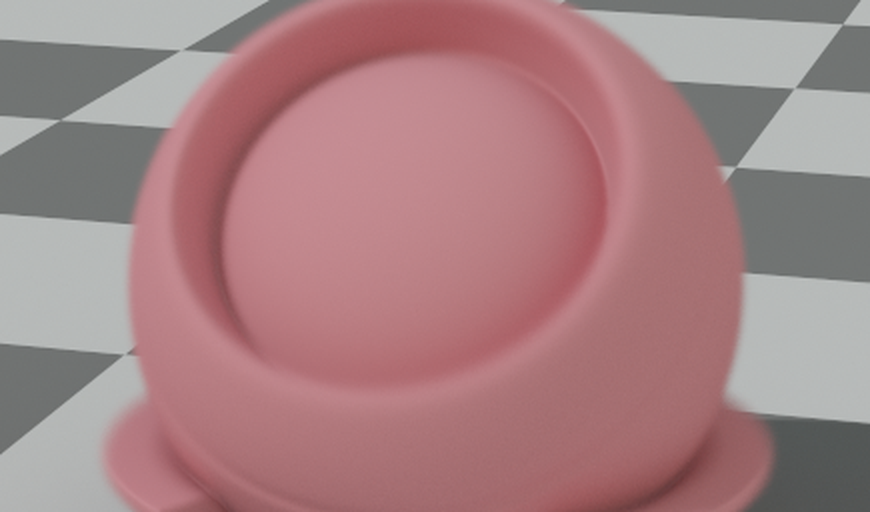}};
\draw[eqorange,line width=0.5pt] (352.24pt,-491.12pt) rectangle (363.78pt,-502.66pt);
\draw[eqgreen,line width=0.5pt] (288.51pt,-453.92pt) rectangle (300.05pt,-465.46pt);
\node[anchor=north west,inner sep=0,text=white,font=\sffamily\fontsize{6.5}{7}\selectfont] at (258.20pt,-443.55pt) {2.6e-04};
\node[anchor=north east,inner sep=0,text=white,font=\sffamily\fontsize{6.5}{7}\selectfont] at (380.25pt,-443.55pt) {981 spp};
\node[anchor=south west,inner sep=0,text=white,font=\sffamily\fontsize{6.5}{7}\selectfont] at (258.20pt,-515.88pt) {$\times$2.5};
\node[anchor=north west,inner sep=0] at (256.50pt,-517.78pt) {\includegraphics[width=62.02pt,height=62.02pt]{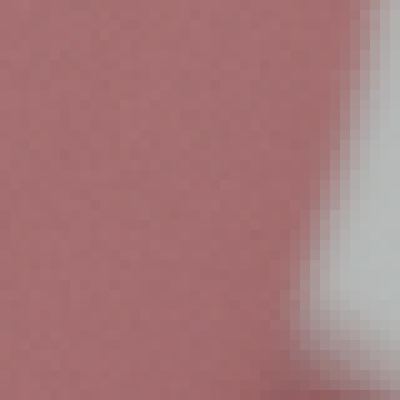}};
\draw[eqorange,line width=0.79pt] (256.90pt,-518.18pt) rectangle (318.12pt,-579.40pt);
\node[anchor=north west,inner sep=0,text=white,font=\sffamily\fontsize{6.5}{7}\selectfont] at (258.20pt,-518.08pt) {5.9e-04};
\node[anchor=south west,inner sep=0,text=white,font=\sffamily\fontsize{6.5}{7}\selectfont] at (258.20pt,-578.60pt) {$\times$2.2};
\node[anchor=north west,inner sep=0] at (319.93pt,-517.78pt) {\includegraphics[width=62.02pt,height=62.02pt]{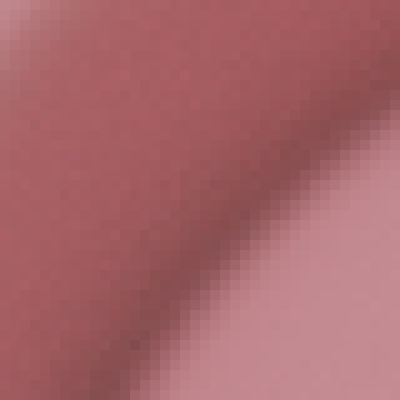}};
\draw[eqgreen,line width=0.79pt] (320.32pt,-518.18pt) rectangle (381.55pt,-579.40pt);
\node[anchor=north west,inner sep=0,text=white,font=\sffamily\fontsize{6.5}{7}\selectfont] at (321.62pt,-518.08pt) {5.9e-04};
\node[anchor=south west,inner sep=0,text=white,font=\sffamily\fontsize{6.5}{7}\selectfont] at (321.62pt,-578.60pt) {$\times$2.8};
\node[anchor=north west,inner sep=0] at (384.75pt,-443.25pt) {\includegraphics[width=125.45pt,height=73.83pt]{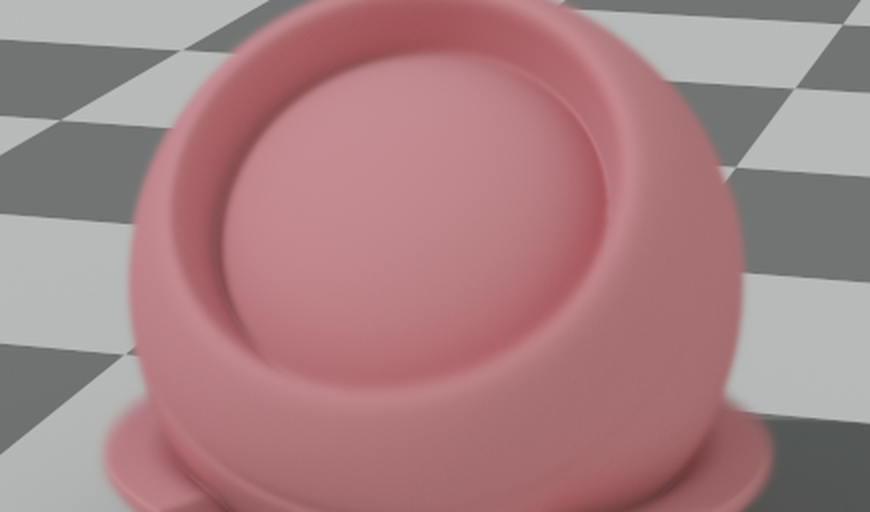}};
\draw[eqorange,line width=0.5pt] (480.49pt,-491.12pt) rectangle (492.03pt,-502.66pt);
\draw[eqgreen,line width=0.5pt] (416.76pt,-453.92pt) rectangle (428.30pt,-465.46pt);
\node[anchor=north west,inner sep=0,text=white,font=\sffamily\fontsize{6.5}{7}\selectfont] at (386.45pt,-443.55pt) {7.2e-05};
\node[anchor=north east,inner sep=0,text=white,font=\sffamily\fontsize{6.5}{7}\selectfont] at (508.50pt,-443.55pt) {3{,}024 spp};
\node[anchor=south west,inner sep=0,text=white,font=\sffamily\fontsize{6.5}{7}\selectfont] at (386.45pt,-515.88pt) {$\times$9.3};
\node[anchor=north west,inner sep=0] at (384.75pt,-517.78pt) {\includegraphics[width=62.02pt,height=62.02pt]{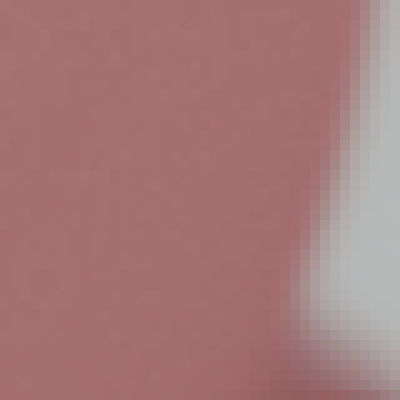}};
\draw[eqorange,line width=0.79pt] (385.15pt,-518.18pt) rectangle (446.38pt,-579.40pt);
\node[anchor=north west,inner sep=0,text=white,font=\sffamily\fontsize{6.5}{7}\selectfont] at (386.45pt,-518.08pt) {1.4e-04};
\node[anchor=south west,inner sep=0,text=white,font=\sffamily\fontsize{6.5}{7}\selectfont] at (386.45pt,-578.60pt) {$\times$9.5};
\node[anchor=north west,inner sep=0] at (448.18pt,-517.78pt) {\includegraphics[width=62.02pt,height=62.02pt]{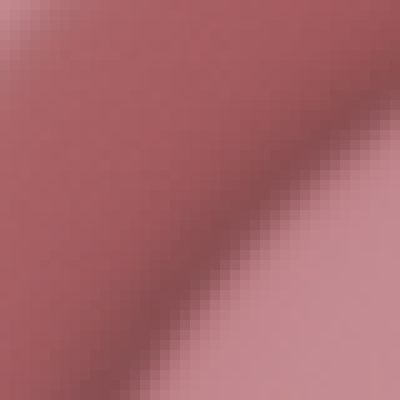}};
\draw[eqgreen,line width=0.79pt] (448.57pt,-518.18pt) rectangle (509.80pt,-579.40pt);
\node[anchor=north west,inner sep=0,text=white,font=\sffamily\fontsize{6.5}{7}\selectfont] at (449.88pt,-518.08pt) {1.4e-04};
\node[anchor=south west,inner sep=0,text=white,font=\sffamily\fontsize{6.5}{7}\selectfont] at (449.88pt,-578.60pt) {$\times$12.0};
\end{tikzpicture}